\documentclass[journal,onecolumn]{IEEEtran}

\usepackage[T1]{fontenc}
\usepackage[utf8]{inputenc}

\usepackage{amsmath,amssymb,amsthm,mathtools}
\usepackage{bm}
\usepackage{braket}

\usepackage{graphicx}
\usepackage{booktabs}
\usepackage{array}
\usepackage{multirow}

\usepackage{cite}
\usepackage{xcolor}
\usepackage[normalem]{ulem}
\usepackage{microtype}

\usepackage[
    colorlinks=true,
    linkcolor=blue,
    citecolor=blue,
    urlcolor=blue
]{hyperref}

\usepackage[nameinlink,capitalise,noabbrev]{cleveref}

\newtheorem{theorem}{Theorem}
\newtheorem{proposition}[theorem]{Proposition}
\newtheorem{lemma}[theorem]{Lemma}
\newtheorem{corollary}[theorem]{Corollary}

\theoremstyle{definition}

\theoremstyle{remark}

\theoremstyle{plain}
\newtheorem{result}[theorem]{Result}

\newcommand{\Tr}{\operatorname{Tr}}
\newcommand{\End}{\operatorname{End}}
\newcommand{\rank}{\operatorname{rank}}

\newcommand{\SU}{\mathrm{SU}}
\newcommand{\U}{\mathrm{U}}

\newcommand{\Fopt}{F_{\mathrm{opt}}}

\newcommand{\Fwrap}{F_{\mathrm{wrap}}}

\title{Optimal quantum circuits\\
for multi-copy unitary complex conjugation}

\author{
Rashi Adhikari,
Marco T\'ulio Quintino,
and Micha{\l} Studzi\'nski
\thanks{
R. Adhikari and M. Studzi{\'n}ski are with International Centre for Theory of Quantum Technologies,
University of Gda\'nsk, Gda\'nsk, Poland.
Email: rashi.adhikari@phdstud.ug.edu.pl, michal.studzinski@ug.edu.pl.
}%
\thanks{
M. T. Quintino is with Sorbonne Universit\'e, CNRS, LIP6, F-75005 Paris, France, and with JFLI, CNRS, National Institute of Informatics, University of Tokyo, Tokyo, Japan.
Email: marco.quintino@lip6.fr.
}%
\thanks{
R.A.\ and M.S.\ are supported by the National Science Centre, Poland, Grant Sonata BIS 14 No.~2024/54/E/ST2/00316.
M.S.\ also acknowledges support from the PHC Polonium project No.~BPN/BFR/2024/1/00026/U/00001 for a research stay at the Laboratoire d'informatique de Sorbonne Universit\'e (LIP6), Sorbonne Universit\'e--CNRS, during which discussions contributing to this work took place. The project is co-financed by the Polish National Agency for Academic Exchange.
M.~T.~Quintino acknowledges funding from the Agence nationale de la recherche (ANR) through its JCJC programme (ANR-25-CE47-6396-01-HOQO-KS) and from the French government through the France~2030 project QuanTEdu-France (ANR-22-CMAS-0001), managed by the ANR.
}
}

\usepackage{tikz}
\usetikzlibrary{arrows.meta,positioning,calc,decorations.pathreplacing,fit}
\usepackage{placeins}
\usepackage{longtable}
\newcommand{\Hil}{\mathcal H}
\newcommand{\Id}{\mathbb I}
\newcommand{\C}{\mathbb C}

\newcommand{\diag}{\operatorname{diag}}

\allowdisplaybreaks[2]
\hypersetup{colorlinks=true,allcolors=blue!60!black}

\begin{document}
\maketitle

\begin{abstract}
How well can one convert $k$ calls to an arbitrary $d$-dimensional unitary $U$ into $\ell$ parallel uses of its complex conjugate $\overline U$, and how does the answer depend on the figure of merit?
We show that a deterministic parallel circuit can perform this conversion exactly if and only if $k\ge\ell(d-1)$. The same threshold holds even if we allow a worst-case normalised diamond error $\varepsilon<1/d$.
However, with global channel fidelity, which determines the average fidelity over pure states of the joint input, the number of conjugate uses per call can be arbitrarily large. For fixed $d$, the optimal fidelity tends to one uniformly in $U$ as $k\to\infty$ if and only if $\ell=o(k^2)$.
Using methods from group representation theory, we show that the entire channel fidelity of an optimal circuit can be carried by a coherent component coupling matching input and output symmetry sectors.
We also reduce the computation of the optimal fidelity for arbitrary $d,k,\ell$ to a convex programme with one scalar variable per output symmetry sector. This reduction allows us to derive explicit upper and lower bounds and to compute and certify exact fidelities in several cases. We also characterise optimal cloning of an unknown qubit unitary, using one call to approximate any number of parallel uses of the same unitary. For $1\to3$ conjugation of qubit unitaries, we prove that a qutrit memory is necessary and sufficient for optimality, even with unrestricted classical storage.
\end{abstract}

\begin{IEEEkeywords}
Quantum combs, quantum memory, Schur--Weyl duality, unitary cloning, unitary conjugation.
\end{IEEEkeywords}

\section{The problem of unitary conjugation in a multicopy regime}
\label{sec:introduction}
\label{sec:primal_sdp}

In Ref.~\cite{MiyazakiSoedaMurao2019}, Miyazaki, Soeda, and Murao presented a quantum circuit that converts $k=d-1$ parallel calls to an arbitrary $d$-dimensional unitary $U$ into a single use of its complex conjugate $\overline U$. This is the minimum number of calls required for exact conjugation, even for a probabilistic circuit with nonzero success probability~\cite{QuintinoEtAl2019}. Later, Ebler et al.~\cite{EblerEtAlComplexConjugation} showed that, for $1\le k\le d-1$, the optimal channel fidelity for a single use of $\overline U$ is $(k+1)/[d(d-k)]$ and that a memoryless circuit attains it.
Related questions concern unitary inversion~\cite{QuintinoEtAl2019Inversion,YoshidaSoedaMurao2023,MoEtAl2025Comb}, query complexity~\cite{OdakeYoshidaMurao2025}, and transformations of unknown isometries~\cite{YoshidaSoedaMurao2025Isometries,YoshidaMurao2026}.
Apart from work on unitary cloning~\cite{Chiribella2008UnitaryCloning,ChiribellaYangHuang2015}, research on higher-order transformations of unknown unitaries has largely focused on converting several calls to $U$ into a single use of $f(U)$ for a fixed target function $f$.

If we want $\ell$ parallel uses of $\overline U$, how many calls to $U$ do we need for an exact implementation?
Running the circuit of Ref.~\cite{MiyazakiSoedaMurao2019} independently on each target implements the transformation $U^{\otimes k}\mapsto\overline U^{\otimes\ell}$ deterministically and exactly with $k=\ell(d-1)$ calls. Can we use fewer calls by processing the targets jointly? How does the answer change if we allow a small error?
These questions are a starting point for understanding higher-order quantum computing in the asymptotic regime, where we ask how fast $\ell$ can grow with $k$ at a given accuracy.

The benefits of conjugate queries in quantum information processing have also been studied. Tang, Wright, and Zhandry~\cite{TangWrightZhandry2025} showed that access to conjugate queries can give an exponential advantage in testing whether a quantum state is real. Here $U$ prepares an $n$-qubit pure state, possibly using an ancilla that is then discarded. With a constant number of calls to $U$ and $\overline U$, a swap test distinguishes a state that is real up to a global phase from one whose squared overlap with its conjugate is below $1/10$. With access to $U$ and $U^\dagger$ alone, the number of queries required in the worst case grows exponentially with $n$. Earlier work established a similar advantage for copies of a state and its conjugate~\cite{HaugBhartiKoh2025,SommaEtAl2025}.

\begin{figure}[!htbp]
\centering
\resizebox{0.92\linewidth}{!}{%
\begin{tikzpicture}[line width=.65pt,
 gate/.style={draw,fill=blue!5,minimum width=1.05cm,minimum height=1.65cm},
 query/.style={draw,fill=blue!9,minimum width=1.4cm,minimum height=.65cm}]
\node[gate] (enc) at (1.5,.5) {$\mathcal E$};
\node[query] (qry) at (4,1) {$U^{\otimes k}$};
\node[gate] (dec) at (6.5,.5) {$\mathcal D$};
\draw (0,.5) node[left] {$P$} -- (enc.west);
\draw (2.025,1) -- node[above] {$I$} (qry.west);
\draw (qry.east) -- node[above] {$O$} (5.975,1);
\draw (2.025,0) -- node[below] {$M$} (5.975,0);
\draw (dec.east) -- (8,.5) node[right] {$F$};
\node at (9.05,.5) {\Large $\approx$};
\node[query,minimum width=1.7cm,minimum height=1cm]
  (target) at (11.55,.5) {$\overline U^{\otimes\ell}$};
\draw (10,.5) node[left] {$P$} -- (target.west);
\draw (target.east) -- (13.1,.5) node[right] {$F$};
\end{tikzpicture}}
\caption{A deterministic parallel circuit for multi-copy conjugation.
The encoder $\mathcal E$ and decoder $\mathcal D$ use $k$ parallel
calls of $U$ and a memory system $M$ to approximate $\ell$ copies of
$\overline U$, comparing the joint implemented channel $\mathcal C_U$ with $\mathcal T_U$.}
\label{fig:parallel-memory-circuit}
\end{figure}
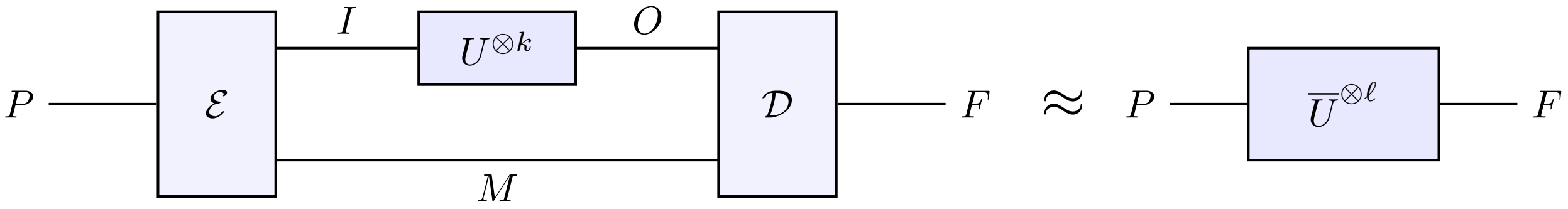

In this paper, we study how well $k$ calls to an arbitrary $d$-dimensional unitary $U$ can simulate $\ell$ parallel uses of its complex conjugate $\overline U$.
As illustrated in Fig.~\ref{fig:parallel-memory-circuit}, we seek a quantum circuit that approximates the transformation $U^{\otimes k}\mapsto\overline U^{\otimes\ell}$.
We show that the number of calls needed for a good approximation depends strongly on whether we use global channel fidelity or worst-case normalised diamond error as our figure of merit.

Let $d\ge2$ and $k,\ell\ge1$ be integers, and put $D=d^\ell$ and $N=k+\ell$. We write $\mathcal U(\rho)=U\rho U^\dagger$ for the unknown unitary channel with $U\in\SU(d)$, and set the joint target unitary and channel to be
\begin{equation}
 T_U=\overline U^{\otimes\ell},\qquad
 \mathcal T_U(\rho)=T_U\rho T_U^\dagger,
 \qquad D=d^\ell,\quad N=k+\ell,
 \label{eq:front-target-channel}
\end{equation}
where complex conjugation and transposition are taken in a fixed computational basis. Labelling the target input and output spaces by $P$ and $F$ and the query input and output spaces by $I$ and $O$, we have
\begin{equation}
 \Hil_P\simeq\Hil_F\simeq(\C^d)^{\otimes\ell},\qquad
 \Hil_I\simeq\Hil_O\simeq(\C^d)^{\otimes k}.
 \label{eq:front-system-spaces}
\end{equation}
A deterministic parallel circuit with a finite-dimensional memory $\Hil_M$ consists of an encoder channel $\mathcal E:\End(\Hil_P)\to\End(\Hil_I\otimes\Hil_M)$ and a decoder channel $\mathcal D:\End(\Hil_O\otimes\Hil_M)\to\End(\Hil_F)$, both independent of $U$. They define a deterministic superchannel $\mathfrak S$ acting on $\mathcal Q:\End(\Hil_I)\to\End(\Hil_O)$ via
\begin{equation}
 \mathfrak S[\mathcal Q]
 =\mathcal D\circ(\mathcal Q\otimes\operatorname{id}_M)\circ\mathcal E,\qquad
 \mathcal C_U=\mathfrak S[\mathcal U^{\otimes k}],
 \label{eq:front-encoder-decoder}
\end{equation}
as depicted in Fig.~\ref{fig:parallel-memory-circuit}.

Bisio et al.~\cite[Proposition~4, Eq.~(26)]{Bisio2014Processing} showed that, with unrestricted memory, parallel quantum circuits attain the optimal Haar-averaged channel fidelity whenever the target map $U\mapsto f(U)$ is a group homomorphism.\footnote{A map $f$ between unitary groups is a homomorphism if $f(UV)=f(U)f(V)$ for all $U,V$ in its domain. Since $\overline{UV}=\overline U\,\overline V$, both complex conjugation and our target map $U\mapsto\overline U^{\otimes\ell}$ have this property.}
Quintino and Ebler~\cite[Appendix~A.2, Lemma~2]{QuintinoEbler2022} later gave a detailed proof. The same argument applies to the worst-case normalised diamond error considered here.
Given an adaptive circuit with output channel $\mathcal C_U$, average $\mathcal T_V^{-1}\circ\mathcal C_{VUW}\circ\mathcal T_W^{-1}$ over independent Haar-random $V,W\in\SU(d)$.
Since $T_{VUW}=T_VT_UT_W$, this averaging preserves the Haar-averaged channel fidelity. By convexity and unitary invariance of the diamond norm, it cannot increase the worst-case diamond error.
The construction in both proofs gives a single parallel circuit that implements the averaged channel for every $U$.

We use input-first, unnormalised Choi operators~\cite{Choi1975,Watrous2018}:
\begin{equation}
 |T\rangle\rangle_{PF}\mathrel{\coloneqq}\sum_x|x\rangle_P\otimes T|x\rangle_F,
 \qquad
 J_{\mathcal C}\mathrel{\coloneqq}\sum_{x,y}|x\rangle\langle y|_P\otimes
 \mathcal C(|x\rangle\langle y|)_F,
 \label{eq:second-choi-convention}
\end{equation}
so that $\mathcal C(\rho)=\Tr_P[(\rho^T\otimes I_F)J_{\mathcal C}]$, complete positivity reads $J_{\mathcal C}\succeq0$, and trace preservation reads $\Tr_FJ_{\mathcal C}=I_P$ (with $\Tr J_{\mathcal C}=D$). The global channel fidelity~\cite[Eq.~(15)]{Raginsky2001ChannelFidelity} at fixed $U$, its Haar average over $\SU(d)$, and its worst-case value are
\begin{align}
 F_{\mathrm{ch}}(\mathcal C_U,T_U)
 &\mathrel{\coloneqq}D^{-2}\langle\langle T_U|J_{\mathcal C_U}|T_U\rangle\rangle,\qquad
 F(\mathcal E,\mathcal D)\mathrel{\coloneqq}\int_{\SU(d)}
 F_{\mathrm{ch}}(\mathcal C_U,T_U)\,dU,
 \label{eq:second-R1-1}\\
 F_{\mathrm{wc}}(\mathcal E,\mathcal D)
 &\mathrel{\coloneqq}\min_{U\in\SU(d)}F_{\mathrm{ch}}(\mathcal C_U,T_U).
 \label{eq:front-worst-case-fidelity}
\end{align}
Because $U\mapsto T_U=\overline{U}^{\otimes\ell}$ is a group homomorphism ($T_{UV}=T_UT_V$), covariant averaging yields a parallel circuit whose fidelity is independent of $U$ and satisfies $F_{\mathrm{wc}}(\mathcal E,\mathcal D)=F(\mathcal E,\mathcal D)$~\cite[Theorem~1]{QuintinoEbler2022}.
This averaging turns any Haar-optimal circuit into a covariant one that has the same fidelity for every unitary $U$ and is optimal both on average and in the worst case.

We write $\Fopt(d,k,\ell)$ for this common optimum over deterministic circuits with arbitrary finite-dimensional memory. It suffices to optimise over parallel circuits~\cite{Bisio2014Processing,QuintinoEbler2022}. For each fixed $U$, the global channel fidelity also determines the average fidelity over pure states of the joint input~\cite[Eq.~(3)]{Nielsen2002AverageFidelity},
\begin{equation}
 \int d\psi\,
 \langle\psi|T_U^\dagger
 \mathcal C_U(|\psi\rangle\langle\psi|)T_U|\psi\rangle
 =\frac{D F_{\mathrm{ch}}(\mathcal C_U,T_U)+1}{D+1},
 \qquad D=d^\ell.
 \label{eq:discussion-average-input-fidelity}
\end{equation}
Here $d\psi$ is Haar measure on the full joint $D$-dimensional input space,
including states entangled among the $\ell$ targets.

We also quantify approximation by the normalised diamond distance~\cite{Watrous2018}:
\begin{equation}
 \begin{aligned}
 \varepsilon_{\mathrm{ch}}(\mathcal C_U,\mathcal T_U)
 &:=\frac12\|\mathcal C_U-\mathcal T_U\|_\diamond\\
 &=\frac12\max_{\substack{\rho_{PR}\succeq0\\\Tr\rho_{PR}=1}}
 \left\|\bigl[(\mathcal C_U-\mathcal T_U)\otimes\operatorname{id}_R\bigr](\rho_{PR})\right\|_1.
 \end{aligned}
 \label{eq:diamond-channel-error}
\end{equation}
Here $\|X\|_1=\Tr\sqrt{X^\dagger X}$, and a reference system $\Hil_R\simeq\Hil_P$ of dimension $D=d^\ell$ suffices. Thus $0\le\varepsilon_{\mathrm{ch}}\le1$, and this error bounds the output trace distance for every joint input of the $\ell$ targets, including inputs entangled with a reference.
The Haar-averaged and worst-case errors are
\begin{align}
 \varepsilon(\mathcal E,\mathcal D)
 &:=\int_{\SU(d)}\varepsilon_{\mathrm{ch}}(\mathcal C_U,\mathcal T_U)\,dU,
 \label{eq:diamond-average-error}\\
 \varepsilon_{\mathrm{wc}}(\mathcal E,\mathcal D)
 &:=\max_{U\in\SU(d)}\varepsilon_{\mathrm{ch}}(\mathcal C_U,\mathcal T_U).
 \label{eq:diamond-worst-case-error}
\end{align}
Optimising over deterministic parallel circuits with arbitrary finite-dimensional memory gives
\begin{equation}
 \varepsilon_{\mathrm{opt}}(d,k,\ell)
 :=\min_{\mathcal E,\mathcal D}\varepsilon_{\mathrm{wc}}(\mathcal E,\mathcal D)
 =\min_{\mathcal E,\mathcal D}\varepsilon(\mathcal E,\mathcal D).
 \label{eq:diamond-optimal-error}
\end{equation}
The minima agree because averaging $\mathcal T_V^{-1}\circ\mathcal C_{VU}$ over Haar-distributed $V$ gives an admissible parallel circuit with error independent of $U$ and no greater than the original Haar-averaged error, by convexity and unitary invariance of the diamond norm.

The corresponding worst-case fidelity criterion is the
\emph{stabilized fidelity}
\begin{equation}
 F_{\mathrm{stab}}(\mathcal C_U,T_U)
 :=\min_{\substack{|\Psi\rangle\in\Hil_P\otimes\Hil_R\\
                   \langle\Psi|\Psi\rangle=1}}
 \langle\Psi|(T_U^\dagger\otimes I_R)
 (\mathcal C_U\otimes\operatorname{id}_R)(|\Psi\rangle\langle\Psi|)
 (T_U\otimes I_R)|\Psi\rangle,
\end{equation}
which minimises
the output fidelity over all joint pure states of the input and
a reference of dimension $D=d^\ell$~\cite[Sec.~IV.C]{GilchristLangfordNielsen2005}.

In Choi coordinates, $\mathfrak S$ induces a completely positive map $\widehat{\mathfrak S}:\End(\Hil_I\otimes\Hil_O)\to\End(\Hil_P\otimes\Hil_F)$ via $\widehat{\mathfrak S}(J_{\mathcal Q})=J_{\mathfrak S[\mathcal Q]}$. We write its unnormalised Choi operator as $S=J_{\widehat{\mathfrak S}}\succeq0$, with the tensor factors reordered as $IPOF$. Within the paired registers, $I=I_1\cdots I_k$ precedes $P=P_1\cdots P_\ell$ on $IP$, and $O=O_1\cdots O_k$ precedes $F=F_1\cdots F_\ell$ on $OF$. Thus, with this ordering understood,
\begin{equation}
 \widehat{\mathfrak S}(J_{\mathcal Q})=J_{\mathfrak S[\mathcal Q]},\qquad
 S=\sum_{a,b}(|a\rangle\langle b|)_{IO}\otimes
 \widehat{\mathfrak S}(|a\rangle\langle b|)_{PF}.
 \label{eq:superchannel-choi-operator}
\end{equation}
By the link product~\cite{Chiribella2009}, the implemented channel has Choi operator
\begin{equation}
 J_{\mathcal C_U}=S*J_{\mathcal U^{\otimes k}}
 :=\Tr_{IO}\left[
 S\bigl((J_{\mathcal U^{\otimes k}})^T_{IO}\otimes I_{PF}\bigr)\right].
 \label{eq:front-link-contraction}
\end{equation}
Defining the positive performance operator~\cite{ChiribellaEbler2016,QuintinoEbler2022}
\begin{equation}
 \Omega=D^{-2}\int_{\SU(d)} J_{\mathcal T_U}^{PF}
 \otimes(J_{\mathcal U^{\otimes k}}^{IO})^T\,dU,
 \label{eq:second-R1-3}
\end{equation}
linearity gives $F(\mathcal E,\mathcal D)=\Tr(\Omega S)$. Let $A_{IP}$ be the Choi operator of $\Tr_M\circ\mathcal E$, ordered on $IP$. The quantum comb theorem~\cite[Theorems~3 and~5]{Chiribella2009} states that $(S,A_{IP})$ describes a deterministic encoder--decoder circuit with finite memory if and only if $S\succeq0$, $\Tr_FS=A_{IP}\otimes I_O$, and $\Tr_IA_{IP}=I_P$. These conditions imply $A_{IP}=d^{-k}\Tr_{OF}S\succeq0$. The optimal deterministic parallel fidelity is therefore given by the semidefinite programme
\begin{equation}
 \begin{aligned}
 F_{\mathrm{opt}}(d,k,\ell)=\max_{S,A}\quad&\Tr(\Omega S),\\
 S\succeq0,\quad A_{IP}\succeq0,\qquad
 &\Tr_FS=A_{IP}\otimes I_O,\qquad \Tr_IA_{IP}=I_P,
 \end{aligned}
 \label{eq:primal-full}
\end{equation}
with $\Tr A_{IP}=D$ and $\Tr S=d^kD$, and satisfies $F_{\mathrm{opt}}(d,k,\ell)=\max_{\mathcal E,\mathcal D}F(\mathcal E,\mathcal D)=\max_{\mathcal E,\mathcal D}F_{\mathrm{wc}}(\mathcal E,\mathcal D)$. Strict primal feasibility and compactness guarantee strong duality and attainment of both primal and dual optima (Appendix~\ref{app:physical-dual}).

\section{Main results}

\subsection{Small diamond error for \texorpdfstring{$\ell$}{l} conjugate unitaries requires \texorpdfstring{$k\ge\ell(d-1)$}{k >= l(d-1)} queries}

\begin{result}[Query cost of approximate unitary conjugation]
\label{thm:diamond-error-gap}
Let $d\ge2$, $k,\ell\ge1$, and $0\le\varepsilon<1/d$.
Every deterministic parallel circuit that approximates
$\overline U^{\otimes\ell}$ from $k$ calls of an unknown
$U\in\SU(d)$ with worst-case normalised diamond error at most
$\varepsilon$ requires
\begin{equation}
 k\ge\ell(d-1).
 \label{eq:diamond-main-query-threshold}
\end{equation}
The same bound holds for Haar-averaged diamond error and with
arbitrary finite-dimensional memory.
\end{result}

Universal complex conjugation therefore remains hard to approximate
in diamond norm: at these errors, approximation saves no queries
over exact implementation. For an $n$-qubit unitary, $d=2^n$, this
means $k\ge\ell(2^n-1)$ whenever $\varepsilon<2^{-n}$, an exponential
query cost in $n$. Section~\ref{subsec:diamond-norm-approximation}
gives the proof and a stronger bound showing exponential query cost
even at any fixed error tolerance $\varepsilon<1$.

For exact conjugation ($\varepsilon=0$), applying the antisymmetric encoding
of Miyazaki, Soeda, and Murao~\cite{MiyazakiSoedaMurao2019} independently to each
target gives $\lfloor k/(d-1)\rfloor$ parallel uses of $\overline U$ from $k$ calls
to $U$. To see why this is optimal, consider diagonal $U$.
Under the encoding $|j\rangle\mapsto|j\rangle^{\otimes\ell}$,
an exact $\ell$-target conjugator implements $U^{-\ell}$. The subgroup theorem of
Odake, Yoshida, and Murao~\cite[Supplemental Material, Theorem~S1]{OdakeYoshidaMurao2025}
then gives the matching lower bound of $\ell(d-1)$ calls (Section~\ref{subsec:exact_parallel_threshold}).

The same threshold of $\ell(d-1)$ calls holds if we require the stabilized fidelity to exceed $1-1/d$, either for every $U$ or only on Haar average over $U$ (see Eq.~\eqref{eq:stabilized-fidelity-phase-bound} and the averaging argument below it). We return to this point after Result~\ref{res:fidelity-query-rate}.

The reality test of Ref.~\cite{TangWrightZhandry2025} uses $\overline U$ to prepare a conjugate state. Result~\ref{thm:diamond-error-gap} gives the cost of supplying $\ell$ parallel conjugate queries that work on arbitrary joint inputs. For $\ell=1$, a linear lower bound in $d$ at fixed error already follows from the fidelity bound of Ebler et al.~\cite{EblerEtAlComplexConjugation}, as noted by Chen, Yu, and Zhang~\cite[Sec.~1.4]{ChenYuZhang2026}.

\subsection{Channel fidelity approximations of multicopy unitary conjugation are asymptotically easy}

\begin{result}[{Optimal asymptotic output rate in channel fidelity}]
\label{res:fidelity-query-rate}
Fix $d\ge2$ and let $\ell=\ell(k)\ge1$. As $k\to\infty$, the optimal global channel fidelity satisfies
\begin{equation}
 \Fopt(d,k,\ell)\longrightarrow 1
 \quad\Longleftrightarrow\quad \ell=o(k^2).
 \label{eq:fidelity-main-scaling}
\end{equation}
In particular, for any fixed $d\ge2$ and target channel fidelity $0\le F<1$, the ratio $\ell/k$ of output conjugate queries to calls to $U$ can exceed any prescribed value for all sufficiently large $k$.
In this regime there are deterministic parallel circuits whose fidelity tends to one uniformly in $U\in\SU(d)$.
\end{result}

Chiribella, Yang, and Huang~\cite{ChiribellaYangHuang2015} showed that
an unknown unitary gate can be replicated at nearly quadratic rates. At fixed
$d$, one can first produce $\lfloor k/(d-1)\rfloor$ exact calls to $\overline U$
and then apply their replication protocol to those calls, as in
Eq.~\eqref{eq:conjugation-from-cloning}.

For example, $\ell=\lfloor k^{3/2}\rfloor$ gives an unbounded number of conjugate uses per call while the joint fidelity tends to one. At a fixed desired fidelity $0\le F<1$, Eq.~\eqref{eq:fidelity-quadratic-output-choice} even allows $\ell$ to be proportional to $k^2$. In particular, for any $R>0$ and all sufficiently large $k$, one can achieve
\begin{equation}
 \ell\ge Rk,
 \qquad
 F_{\mathrm{ch}}(\mathcal C_U,T_U)\ge F
 \quad\text{for every }U\in\SU(d).
 \label{eq:fidelity-main-output-rate}
\end{equation}

The contrast with Result~\ref{thm:diamond-error-gap} comes from
averaging over input states. High channel
fidelity can therefore tolerate poor performance on subspaces of
negligible relative dimension. The diamond norm must control every
input, including exceptional states and inputs entangled with a
reference. This average over inputs is distinct from averaging
over $U$: Result~\ref{res:fidelity-query-rate} already holds for
every $U$.

The corresponding worst-case fidelity criterion is the
\emph{stabilized fidelity} $F_{\mathrm{stab}}$.
It obeys an analogous hardness result: requiring
$F_{\mathrm{stab}}>1-1/d$ for every $U$ forces
$k\ge\ell(d-1)$, as shown in
Section~\ref{subsec:diamond-norm-approximation}.
The same bound holds for Haar-averaged stabilized fidelity. Here we first minimise over joint input and reference states for each $U$, then average over $U$.
Thus complex conjugation is asymptotically easy when performance
is averaged over inputs, but remains hard when high accuracy is
required for every input.

We can also define a distance between channels by averaging the trace distance between their outputs. For a fixed $U$ and a reference $R\simeq P$ of dimension $D=d^\ell$, set
\begin{equation}
 \varepsilon'(\mathcal C_U,\mathcal T_U)
 :=\frac12\int d\psi\,
 \left\|\bigl[(\mathcal C_U-\mathcal T_U)\otimes\operatorname{id}_R\bigr](\psi_{PR})\right\|_1,
\end{equation}
where $d\psi$ is the normalised Haar measure on pure states $\psi_{PR}=|\psi\rangle\langle\psi|$ of $P\otimes R$.
This is the average output trace distance of Gilchrist, Langford, and Nielsen~\cite[Sec.~IV.B]{GilchristLangfordNielsen2005} applied to the channels with the reference left idle. For two equally likely channels and a known random input, the optimal probability of distinguishing them averages to $(1+\varepsilon')/2$.
Rosenthal et al.~\cite[Theorem~1.3]{RosenthalEtAl2026ChannelTesting} showed that, for this reference dimension, $\varepsilon'$ is within dimension-independent constant factors of the trace distance between the normalised Choi states.

Let $F_U=F_{\mathrm{ch}}(\mathcal C_U,T_U)$. For each input, if $p$ is the overlap of the simulated output with the pure ideal output, their trace distance lies between $1-p$ and $\sqrt{1-p}$. Tensoring both channels with $\operatorname{id}_R$ leaves $F_U$ unchanged. Averaging these bounds, using Eq.~\eqref{eq:discussion-average-input-fidelity} in dimension $D^2$ and the concavity of the square root, gives
\begin{equation}
 \frac{D^2}{D^2+1}(1-F_U)
 \ \le\ \varepsilon'(\mathcal C_U,\mathcal T_U)
 \ \le\ \sqrt{\frac{D^2}{D^2+1}(1-F_U)}.
\end{equation}
By Result~\ref{res:fidelity-query-rate}, at fixed $d\ge2$ a sequence of deterministic $k$-query circuits can achieve $\varepsilon'\to0$ uniformly in $U$ as $k\to\infty$ if and only if $\ell=o(k^2)$.
Thus global channel fidelity and $\varepsilon'$ allow superlinear output rates when performance is assessed on average over inputs. The diamond distance and stabilized fidelity test the worst joint input and require $k\ge\ell(d-1)$ at the accuracies stated above.

\subsection{Coherent reduction, convex formulations, and sparse optimal allocations.}

\begin{result}
\label{res:coherent-circuit}
Without loss in performance, we can restrict our search to combs $S$ that can be written as
\begin{align}
    S = G + C
\end{align}
where
\begin{align}
    G := \sum_{\lambda,j,j'}G^\lambda_{jj'}
 (E^\lambda_{jj'})_{IP}\otimes(E^\lambda_{jj'})_{OF}
\end{align}
$G,C\leq S$, and $G$ and $C$ have orthogonal support. Each coefficient block $G^\lambda$ can be chosen to have rank at
most one. The coherent part $G$ carries the entire global channel
fidelity of $S$: $\Tr(\Omega S)=\Tr(\Omega G)$, or equivalently
$\Tr(\Omega C)=0$, where $\Omega$ is the performance operator in
Eq.~\eqref{eq:second-R1-3}.
Moreover, finding the optimal fidelity reduces to solving a convex programme with just one scalar variable per symmetry sector of the $\ell$ targets.
\end{result}

Bisio et al.~\cite[Proposition~5]{Bisio2014Processing} gave a scalar optimisation and an attaining processor for general transformations of group representations, including this one. Here we identify the coefficients of a covariantly averaged circuit that preserve its fidelity and show how to complete them to a deterministic circuit. Appendix~\ref{app:bisio-allocation} relates the two formulations.

Here $\lambda$ labels the joint symmetry sectors of the $k$ query and $\ell$ target qudits, and $E^\lambda_{jj'}$ are the matrix units defined in Section~\ref{sec:schur_weyl_notation}. 

The remaining optimisation has two equivalent scalar forms: a concave maximisation over probability weights on the coupled symmetry sectors, and a convex minimisation with one positive variable per target symmetry sector (Theorem~\ref{thm:simplex-reciprocal}). Feasible points of the latter give upper bounds on $\Fopt(d,k,\ell)$ and allow us to certify the optimality of explicit circuits.

Moreover, an optimum needs no more active coupled sectors than there are target sectors, independently of $k$. One sector therefore suffices for $\ell=1$, recovering $\Fopt(d,k,1)=(k+1)/[d(d-k)]$ for $1\le k\le d-1$~\cite{EblerEtAlComplexConjugation}. At most two sectors suffice for $\ell=2$ and three for $\ell=3$. This restriction makes exact multi-target evaluations possible, including $\Fopt(4,2,2)=49/304$ and $\Fopt(4,3,3)=(89+4\sqrt{85})/1024$ (Section~\ref{sec:explicit_primal_constructions}).

\subsection[Explicit simulation circuits and one-query unitary cloning]{Explicit simulation circuits and one-query unitary cloning}

We also construct a deterministic encoder--decoder circuit without solving the optimisation, adapting the gate-superreplication protocol of Ref.~\cite{ChiribellaYangHuang2015}. It implements $\overline U^{\otimes\ell}$ exactly on a symmetry subspace of the target input and outputs a fixed state on its orthogonal complement. Concentration estimates show that the retained subspace occupies almost all of the input dimension when $d$ is fixed and $\ell=o(k^2)$. The resulting finite-query bounds prove achievability in Result~\ref{res:fidelity-query-rate} (Section~\ref{subsec:schur_sector_complement_protocol} and Appendix~\ref{app:sector_complement_circuit}).

A clock-state argument~\cite{ChiribellaYangYao2013} gives a dimension-independent converse: $\Fopt(d,k,\ell)\to0$ whenever $\ell/k^2\to\infty$, even if $d$ grows with $k$. For an unknown Hamiltonian real in the computational basis, $U(t)=e^{-iHt}$ satisfies $\overline{U(t)}=U(-t)$. Our conjugation circuits therefore simulate backward time evolution on $\ell$ probes with the same approximation guarantees, without Hamiltonian tomography (Corollary~\ref{cor:real-hamiltonian-time-reversal}).

\begin{result}[One-query unitary cloning and conjugation of qubit unitaries]
\label{res:one-query-cloning}
Let $F_{\mathrm{cl}}(d,k,\ell)$ be the optimal global channel fidelity for approximating $\ell$ parallel uses of an unknown unitary gate $U\in\SU(d)$ from $k$ parallel calls to that gate. For qubit unitaries ($d=2$), unitary cloning and unitary conjugation have identical optimal fidelities, $\Fopt(2,k,\ell)=F_{\mathrm{cl}}(2,k,\ell)$ for all $k,\ell\ge1$. From a single call ($k=1$),
\begin{equation}
 F_{\mathrm{cl}}(2,1,\ell)=\Fopt(2,1,\ell)
 =\frac{4}{4^\ell}\frac{1}{\ell+1}\binom{2\ell}{\ell}
 \qquad\text{for every odd }\ell\ge1,
 \label{eq:main-results-odd-cloning}
\end{equation}
whereas for every even $\ell\ge2$, $F_{\mathrm{cl}}(2,1,\ell)=\Fopt(2,1,\ell)$ is strictly below the formula in Eq.~\eqref{eq:main-results-odd-cloning} and is given by the minimum of an explicit single-variable rational function.
\end{result}

We recover $F_{\mathrm{cl}}(2,1,2)=(2+\sqrt3)/8$~\cite{Chiribella2008UnitaryCloning} and obtain closed algebraic values for $\ell=4$ and $\ell=6$.

For general $d\ge2$, we derive an exact scalar programme for $F_{\mathrm{cl}}(d,1,\ell)$ and solve $1\to3$ unitary cloning algebraically. It also gives $F_{\mathrm{cl}}(d,1,\ell)\propto\ell^{-(d^2-1)/2}$ as $\ell\to\infty$ at fixed $d$, and $F_{\mathrm{cl}}(d,1,\ell)\sim\ell!\,d^{2-2\ell}$ as $d\to\infty$ at fixed $\ell$ (Section~\ref{sec:unitary-cloning} and Appendix~\ref{app:cloning-details}).

\subsection{Classical and quantum memory as distinct resources.}

\begin{result}[Classical and quantum memory separations]
\label{res:memory-hierarchy}
Let $r=\dim\Hil_M$ be the dimension of the quantum memory bypassing the query layer in Fig.~\ref{fig:parallel-memory-circuit}. Even with unlimited classical storage between the encoder and decoder, every deterministic parallel circuit satisfies
\begin{equation}
 F_{\mathrm{ch}}(\mathcal C_U,T_U)\le\min\{1,\,rd^{k-\ell}\}
 \qquad\text{for every }U\in\SU(d).
 \label{eq:main-results-memory-bound}
\end{equation}
Classical and quantum storage yield distinct optimal fidelities:
\begin{itemize}
\item For $(d,k,\ell)=(2,1,3)$ with free classical storage, the optimal fidelities for quantum memory dimensions $r=1,2,3$ are $1/6<3/10<5/16=\Fopt(2,1,3)$.
\item For $(d,k,\ell)=(4,2,2)$, strictly memoryless circuits achieve at most $41/256$, whereas one classical bit ($r=1$) attains $\Fopt(4,2,2)=49/304$.
\end{itemize}
\end{result}

Here $r=1$ excludes a quantum bypass but still permits classical storage; a strictly memoryless circuit retains neither. The $(2,1,3)$ example requires a qutrit of quantum memory to attain the unrestricted optimum, even when classical storage is unlimited. This differs from single-target conjugation~\cite{EblerEtAlComplexConjugation} and exact conjugation with $k\ge\ell(d-1)$~\cite{MiyazakiSoedaMurao2019}, whose optima admit memoryless implementations.

Equation~\eqref{eq:main-results-memory-bound} quantifies the limitation: without quantum memory, fidelity cannot exceed $d^{k-\ell}$ when $k<\ell$. At fixed $d$ and $k$, this bound decreases exponentially with $\ell$, whereas a polynomially decreasing fidelity is achievable. Consequently, attaining even a fixed positive fraction of the optimum requires quantum memory growing exponentially with $\ell$ (Section~\ref{sec:memory-requirements}).

\subsection[Explicit lower bounds and the advantage of coherent processing]{Explicit lower bounds and the advantage of coherent processing}

Several simpler constructions give analytical lower bounds on $\Fopt(d,k,\ell)$ and benchmarks for the full optimisation.

Restricting to the antisymmetric sector when $k+\ell\le d$, and its balanced extension otherwise, gives closed-form fidelity bounds for all $(d,k,\ell)$. These single-sector circuits attain the optimum in several multi-call regimes. For qubits with $\ell=\lfloor ck^2\rfloor$ and $c>0$, the wrapped score tends to an explicit error-function curve (Proposition~\ref{prop:critical-scaling-limit}).

For $k\ge d-1$, converting blocks of $d-1$ calls into exact calls to $\overline U$~\cite{MiyazakiSoedaMurao2019} and then applying a unitary-cloning protocol gives $\Fopt(d,k,\ell)\ge F_{\mathrm{cl}}\bigl(d,\lfloor k/(d-1)\rfloor,\ell\bigr)$ (Section~\ref{subsec:cloning-conjugation-relation}). Our joint construction also applies when $k<d-1$. It can be exact on a strictly larger input subspace than conjugation followed by the replication protocol of Ref.~\cite{ChiribellaYangHuang2015}; Section~\ref{subsec:schur_sector_complement_protocol} gives an explicit example.

One can instead store the target input, estimate $U$ from $k$ parallel calls~\cite{Kahn2007}, and apply the conjugate estimate (see also Ref.~\cite{SekatskiEtAl2025Cloning} for qubit gates). At fixed $d$, this also achieves fidelity tending to one whenever $\ell=o(k^2)$. Estimation is asymptotically optimal for one-query unitary cloning, and hence for conjugation of qubit unitaries, as $\ell\to\infty$ (Appendix~\ref{app:cloning-moments}).

The following result quantifies an advantage of coherent processing at the same numbers of queries and simulated gate uses.

\begin{result}[Advantage of coherent processing over estimation]
\label{res:coherent-estimation-advantage}
Fix $d\ge2$ and let $\ell=\lfloor k^{3/2}\rfloor$. For all sufficiently large $k$, there exists a deterministic parallel conjugation circuit whose worst-case channel fidelity satisfies
\begin{equation}
 1-F_{\mathrm{wc}}\le 2e^{-\sqrt{k}/(2d^2)}.
 \label{eq:main-results-coherent-infidelity}
\end{equation}
Every strategy that estimates $U$ from $k$ parallel calls and applies the conjugate estimate to each of the $\ell$ targets has Haar-averaged channel fidelity $F$ satisfying
\begin{equation}
 1-F\ge\frac{c_d}{k^2},
 \label{eq:main-results-estimation-infidelity}
\end{equation}
where $c_d>0$ depends only on $d$.
\end{result}

Both approaches achieve fidelity tending to one in the subquadratic regime of Result~\ref{res:fidelity-query-rate}, but coherent processing can attain much smaller errors at the same numbers of queries and simulated gate uses. Section~\ref{subsec:sector_complement_scaling} derives the bounds using concentration estimates and the unitary-estimation lower bound of Ref.~\cite{YoshidaEtAl2026UnitaryEstimation}. The analogous advantage for unitary replication was established in Ref.~\cite{ChiribellaYang2016Superreplication}.

It is interesting to contrast the advantage of coherent processing for unitary conjugation in Result~\ref{res:coherent-estimation-advantage} with what happens for unitary transposition and inversion.
For a single use of $U^T$ or $U^{-1}$, estimating $U$ from the $k$ calls and applying the transpose or inverse of the estimate already attains the optimal Haar-averaged channel fidelity among deterministic parallel circuits~\cite[Theorems~3 and~5]{QuintinoEbler2022}.
For inversion, this was already known for a single call to $U$~\cite[Sec.~9.2]{ChiribellaEbler2016}.
Estimation is also optimal for multiple inverse uses when the joint target input arrives after all calls to $U$~\cite[Sec.~IV]{BisioEtAl2010Learning}.

\section{The structure of optimal unitary conjugation circuits}
\label{sec:coherent-formulation}

Higher-order quantum operations combine calls to an unknown gate with fixed pre- and post-processing to implement a joint multi-target channel, possibly using entangled query inputs and quantum memory. Quantum supermaps and combs~\cite{Chiribella2008,Chiribella2009,TarantoEtAl2025Review} characterise deterministic circuits by complete positivity and causal trace conditions, allowing query number, memory dimension, and fidelity to be compared.

\subsection[The representation spaces and split basis]{The representation spaces and split basis}
\label{sec:schur_weyl_notation}

A partition $\lambda\vdash n$ is a nonincreasing sequence of nonnegative integers summing to $n$, identified with its Young diagram of row lengths $\lambda_i$; we write $\lambda\vdash_dn$ when $\lambda$ has at most $d$ rows (padding with trailing zeros when $d$ entries are needed), and $\mu\nearrow\lambda$ when $\lambda$ is obtained from $\mu$ by adding one box. We denote the set of partitions $\lambda\vdash_dn$ by $\operatorname{Par}_d(n)$. Under the commuting actions of $U^{\otimes n}$ ($U\in\U(d)$) and the symmetric group $V_n(\pi)$ ($\pi\in S_n$) permuting tensor factors, Schur--Weyl duality~\cite{FultonHarris1991} decomposes
\begin{equation}
 (\C^d)^{\otimes n}
 \simeq\bigoplus_{\lambda\vdash_dn}
 \mathcal U_\lambda^{(d)}\otimes\mathcal S_\lambda,
 \label{eq:schur-weyl}
\end{equation}
where $\mathcal U_\lambda^{(d)}$ (of dimension $m_\lambda=\dim\mathcal U_\lambda^{(d)}$) carries the irreducible unitary representation $U_\lambda(U)$ and $\mathcal S_\lambda$ (of dimension $f^\lambda=\dim\mathcal S_\lambda$) carries the irreducible Specht representation $\rho_\lambda(\pi)$ of $S_n$ (see Appendix~\ref{subsec:exact_group_theoretic_formula} for hook-content and hook-length formulas). Upon restriction to $\SU(d)$, two diagrams with at most $d$ rows are equivalent if and only if their row lengths differ by a constant shift (multiplication by a power of $\det U$); at fixed degree $n$, distinct partitions $\lambda\vdash_dn$ therefore remain pairwise inequivalent. Adding one tensor factor obeys the multiplicity-free branching rules
\begin{equation}
 \mathcal U_\mu^{(d)}\otimes\C^d
 \simeq\bigoplus_{\substack{\lambda\vdash_dn\\\mu\nearrow\lambda}}
 \mathcal U_\lambda^{(d)},\qquad
 \left.\mathcal S_\lambda\right|_{S_{n-1}}
 \simeq\bigoplus_{\mu:\,\mu\nearrow\lambda}\mathcal S_\mu.
 \label{eq:one-box-specht-branching}
\end{equation}

Because the causal constraints in~\eqref{eq:primal-full} trace out the entire $k$-system query block $I$ or $\ell$-system target block $F$, we work in a basis adapted to the two-block split $N=k+\ell$. For $\alpha\vdash_dk$ and $\beta\vdash_d\ell$, tensoring unitary representations and restricting $S_N$ to $S_k\times S_\ell$ yield
\begin{equation}
 \mathcal U_\alpha\otimes\mathcal U_\beta
 \simeq\bigoplus_{\lambda\vdash_dN}
 \mathcal U_\lambda\otimes\C^{c_{\alpha\beta}^\lambda},
 \qquad
 \mathcal S_\lambda\simeq\bigoplus_{\alpha,\beta}
 \mathcal S_\alpha\otimes\mathcal S_\beta
 \otimes\C^{c_{\alpha\beta}^\lambda},
 \label{eq:corr-P1}
\end{equation}
where the Littlewood--Richardson coefficient $c_{\alpha\beta}^\lambda\ge0$ counts copies of $\mathcal U_\lambda$ in $\mathcal U_\alpha\otimes\mathcal U_\beta$, so that
\begin{equation}
 f^\lambda=\sum_{\alpha,\beta}
 f^\alpha f^\beta c_{\alpha\beta}^\lambda.
 \label{eq:split-specht-dimension}
\end{equation}
Choosing real orthonormal bases for $\mathcal S_\alpha$, $\mathcal S_\beta$, and the coupling space $\C^{c_{\alpha\beta}^\lambda}$, we index the split basis of $\mathcal S_\lambda$ by the set of $f^\lambda$ composite labels
\begin{equation}
 \mathcal J_\lambda=\{j=(\alpha,u;\beta,a;r):\;
 1\le u\le f^\alpha,\quad1\le a\le f^\beta,\quad
 1\le r\le c_{\alpha\beta}^\lambda\}.
 \label{eq:corr-P3}
\end{equation}
The corresponding real physical matrix units on $(\C^d)^{\otimes N}$, extended by zero outside sector $\lambda$, satisfy
\begin{equation}
 E^\lambda_{jj'}=I_{\mathcal U_\lambda}\otimes|j\rangle\langle j'|,\qquad
 \overline{E^\lambda_{jj'}}=E^\lambda_{jj'},\qquad
 (E^\lambda_{jj'})^\dagger=E^\lambda_{j'j},\qquad
 \Tr E^\lambda_{jj'}=m_\lambda\delta_{jj'}.
 \label{eq:ipof-real-matrix-units}
\end{equation}
Every operator commuting with $U^{\otimes N}$ expands uniquely as $B=\sum_{\lambda,j,j'}B^\lambda_{jj'}E^\lambda_{jj'}$, keeping physical register actions explicit while restricting variables to the multiplicity matrices $B^\lambda$.

\subsection{An exact reduced optimisation and its simplex and reciprocal forms}
\label{subsec:coherent_lambda_block_primal}

For positive semidefinite matrices $G^\lambda\succeq0$ indexed by $\mathcal J_\lambda$, define the coherent operator and all-ones multiplicity vector by
\begin{equation}
 R(G)=\sum_{\lambda,j,j'}G^\lambda_{jj'}
 (E^\lambda_{jj'})_{IP}\otimes(E^\lambda_{jj'})_{OF},\qquad
 |1_\lambda\rangle=\sum_{j\in\mathcal J_\lambda}|j\rangle.
 \label{eq:ipof-C1}
\end{equation}
Since the $\lambda$-block of $R(G)$ is $I_{m_\lambda}\otimes I_{m_\lambda}\otimes V_\lambda G^\lambda V_\lambda^\dagger$ with $V_\lambda|j\rangle=|j,j\rangle$, we have $R(G)\succeq0$. We call $R(G)$ a coherent subcomb when it admits an auxiliary $A_{IP}$ satisfying the two trace inequalities below. These inequalities allow positive completion deficits in place of the causal equalities of~\eqref{eq:primal-full}; Section~\ref{prop:ce_covariant_completion} supplies the corresponding deterministic completion. Evaluating $\Tr[\Omega R(G)]$ via~\eqref{eq:corr-P5} gives the reduced coherent programme
\begin{equation}
 \begin{aligned}
 F_{\mathrm{coh}}(d,k,\ell)=\max_{G,A}\quad&
 D^{-2}\sum_\lambda m_\lambda
 \langle1_\lambda|G^\lambda|1_\lambda\rangle,\\
 G^\lambda\succeq0,\quad A_{IP}\succeq0,\qquad&
 \Tr_FR(G)\preceq A_{IP}\otimes I_O,\qquad
 \Tr_IA_{IP}\preceq I_P.
 \end{aligned}
 \label{eq:corr-R1}
\end{equation}

The auxiliary can be chosen covariant, with
$A_{IP}=\bigoplus_\lambda I_{\mathcal U_\lambda}\otimes A^\lambda$,
where $A^\lambda$ acts on the split multiplicity space indexed by
$\mathcal J_\lambda$ (Appendix~\ref{subsec:exact_group_theoretic_formula}).
We use this notation in the following theorem.

\begin{theorem}[Optimal deterministic parallel fidelity]
\label{thm:ce_coherent_lossless}\label{thm:coherent-optimality}
For every $d\ge2$ and $k,\ell\ge1$,
\begin{equation}
 F_{\mathrm{opt}}(d,k,\ell)=F_{\mathrm{coh}}(d,k,\ell).
 \label{eq:corr-T8}
\end{equation}
The optimum is attained. An optimal family can be chosen with
$\operatorname{rank}G^\lambda\le1$ and diagonal $A^\lambda$ in every sector, and every optimal
coherent point admits an optimal deterministic parallel completion with zero added fidelity.
\end{theorem}

The proof in Section~\ref{sec:optimality-proof} starts from the maximally entangled multiplicity support of the performance operator. The corresponding principal submatrices of a covariant comb define $G^\lambda\succeq0$ and preserve its fidelity. The remaining step is causal feasibility: the split-basis trace identities imply the first inequality in~\eqref{eq:corr-R1} with diagonal auxiliary matrices, while preserving the second trace. This gives $F_{\mathrm{opt}}\le F_{\mathrm{coh}}$; the positive completion in Section~\ref{prop:ce_covariant_completion} gives the reverse inequality. Rank-one compression and compactness complete the theorem. Appendix~\ref{app:bisio-allocation} compares the extraction with Ref.~\cite[Lemma~5]{Bisio2014Processing}.

Eliminating the auxiliary variables in~\eqref{eq:corr-R1} via the coefficient maps of Appendix~\ref{subsec:exact_group_theoretic_formula} connects the coherent SDP to a concave maximisation over the coupled-sector probability simplex and a reciprocal convex programme. For each $\lambda\vdash_dN$ and $\beta\vdash_d\ell$, define the effective query dimension and sector weight
\begin{equation}
 s_{\lambda\beta}=\sum_{\alpha\vdash_dk}m_\alpha c_{\alpha\beta}^\lambda,\qquad
 q_\lambda^\beta=\frac{(f^\beta)^2m_\beta s_{\lambda\beta}}{D^2m_\lambda}.
 \label{eq:main-q-lambda-beta}
\end{equation}

\begin{theorem}[Simplex characterisation, reciprocal convex programme, and Carath\'eodory sparsity]
\label{thm:simplex-reciprocal}
For every $d\ge2$ and $k,\ell\ge1$, the optimal fidelity $\Fopt(d,k,\ell)$ admits the following exact characterisations:
\begin{enumerate}
\item \emph{(Simplex formulation)} Let $\Delta(\operatorname{Par}_d(N))=\{\mu_\lambda\ge0:\sum_{\lambda\vdash_dN}\mu_\lambda=1\}$ be the probability simplex over coupled sectors. Then
\begin{equation}
 \sqrt{\Fopt(d,k,\ell)}
 =\max_{\mu\in\Delta(\operatorname{Par}_d(N))}
 \sum_{\beta\vdash_d\ell}
 \sqrt{\sum_{\lambda\vdash_dN}\mu_\lambda q_\lambda^\beta}.
 \label{eq:simplex-minimax}
\end{equation}
\item \emph{(Reciprocal convex programme)} The simplex characterisation has the equivalent convex reciprocal form
\begin{equation}
 \Fopt(d,k,\ell)
 =\min_{t_\beta>0}\sum_{\beta\vdash_d\ell}t_\beta
 \quad\text{subject to}\quad
 \sum_{\beta\vdash_d\ell}\frac{q_\lambda^\beta}{t_\beta}\le1
 \quad(\forall\lambda\vdash_dN),
 \label{eq:conjugation-reciprocal-t}
\end{equation}
or equivalently, in the rescaled variables $u_\beta=m_\beta(f^\beta)^2/(D^2t_\beta)$, the programme with a strictly convex objective
\begin{equation}
 \Fopt(d,k,\ell)
 =D^{-2}\min_{u_\beta>0}
 \sum_{\beta\vdash_d\ell}\frac{m_\beta(f^\beta)^2}{u_\beta}
 \quad\text{subject to}\quad
 \sum_{\beta\vdash_d\ell}s_{\lambda\beta}u_\beta\le m_\lambda
 \quad(\forall\lambda\vdash_dN).
 \label{eq:conjugation-reciprocal-u}
\end{equation}
\item \emph{(Carath\'eodory sector sparsity)} There always exists an optimal coherent point $(G^\lambda,A^\lambda)$ of~\eqref{eq:corr-R1} supported on at most $|\operatorname{Par}_d(\ell)|$ active sectors $\lambda\vdash_dN$:
\begin{equation}
 \bigl|\{\lambda\vdash_dN:\;G^\lambda\ne0\}\bigr|
 \le|\operatorname{Par}_d(\ell)|.
 \label{eq:caratheodory-bound}
\end{equation}
In particular, at most one sector is needed for $\ell=1$, at most two for $\ell=2$, and at most three for $\ell=3$, regardless of $d$ and $k$.
\end{enumerate}
\end{theorem}

Appendix~\ref{app:bisio-allocation} proves Theorem~\ref{thm:simplex-reciprocal}. Expressing the square root of the allocation objective as a Euclidean norm and applying Cauchy--Schwarz to each target-sector budget gives~\eqref{eq:simplex-minimax}. Geometrically, $\Phi(\bar q)=\sum_\beta\sqrt{\bar q^\beta}$ is maximised over $\mathcal P=\operatorname{conv}\{q_\lambda:\lambda\vdash_dN\}$, where $q_\lambda=(q_\lambda^\beta)_{\beta\vdash_d\ell}$. Positivity of every coordinate of $\bar q^*$ gives a supporting hyperplane with positive normal, an optimal reciprocal certificate, and an exposed face of dimension at most $|\operatorname{Par}_d(\ell)|-1$. This face can equal $\mathcal P$ when $\mathcal P$ lies in a lower-dimensional affine space. Carath\'eodory's theorem bounds the allocation support by $|\operatorname{Par}_d(\ell)|$ sectors; the embedding~\eqref{eq:conjugation-allocation-embedding} and completion in Section~\ref{prop:ce_covariant_completion} give a deterministic circuit. The reciprocal form~\eqref{eq:conjugation-reciprocal-u} connects directly to the one-query cloning programme of Theorem~\ref{thm:one-query-cloning}.

\subsection{From a reduced solution to a deterministic circuit}
\label{prop:ce_covariant_completion}

We use the standard completion of a probabilistic comb to a
deterministic one~\cite[Definition~4 and Theorem~9]{Chiribella2009}.
For the present two causal conditions the construction is elementary.
Let $(G,A_{IP})$ be feasible in \eqref{eq:corr-R1}, and define its
positive deficits
\begin{equation}
 X=A_{IP}\otimes I_O-\Tr_FR(G),\qquad
 Y=I_P-\Tr_IA_{IP}.
 \label{eq:article-deficits}
\end{equation}
With $\tau_I=I_I/d^k$ and $\tau_F=I_F/D$, set
\begin{equation}
 S_{\mathrm{comp}}=R(G)+X\otimes\tau_F
 +(\tau_I\otimes Y)\otimes I_O\otimes\tau_F.
 \label{eq:corr-T7}
\end{equation}
Every term is positive, and direct partial traces give
\begin{equation}
 \begin{aligned}
 \Tr_FS_{\mathrm{comp}}
 &=(A_{IP}+\tau_I\otimes Y)\otimes I_O,\\
 \Tr_I(A_{IP}+\tau_I\otimes Y)&=I_P.
 \end{aligned}
 \label{eq:ipof-K3}
\end{equation}
Thus $S_{\mathrm{comp}}$ has a deterministic encoder--decoder
realisation. Since $\Omega\succeq0$, the added operators cannot reduce
its fidelity. At an optimal coherent point, Theorem~\ref{thm:ce_coherent_lossless}
forces equality:
\begin{equation}
 S_*=R(G_*)+C_*,\qquad C_*\succeq0,\qquad
 \Tr(\Omega C_*)=0.
 \label{eq:optimal-zero-score-completion}
\end{equation}
The added operator supplies the missing causal normalisation. This
argument uses only positivity and the two trace inequalities, so it
also completes positive operators outside the coherent ansatz.
For a nonoptimal or restricted point, the added score can be strictly
positive: $G=A_{IP}=0$ completes to the completely depolarising channel,
whose fidelity is $D^{-2}$.

At every exact optimum of the unrestricted coherent programme the
second inequality is saturated. Indeed, the unitary Choi operators in
\eqref{eq:second-R1-3} give $\Tr_{OF}\Omega=D^{-2}I_{IP}$. The second
filler therefore contributes
\begin{equation}
 \Tr\!\left[\Omega\bigl((\tau_I\otimes Y)\otimes I_O
              \otimes\tau_F\bigr)\right]
 =\frac{\Tr Y}{D^3}.
\end{equation}
Both filler contributions are nonnegative, and their sum vanishes at
an optimal coherent point by \eqref{eq:optimal-zero-score-completion}.
Thus $Y\succeq0$ has zero trace, so $Y=0$ and $\Tr_IA_{IP}=I_P$.
This does not require the first deficit $X$ to vanish, and it does not
assert saturation for optimisers of a sector-restricted programme.

For the particular optimal solution constructed in Appendix~\ref{app:bisio-allocation}, the completion also has support orthogonal to $R(G_*)$. This follows from the explicit coefficients, as shown in Eq.~\eqref{eq:orthogonal-allocation-completion}.

\section{Proof of optimality}
\label{sec:optimality-proof}

The completion already gives $F_{\mathrm{coh}}\le F_{\mathrm{opt}}$.
For the reverse inequality, we first use covariance to identify the
coefficients contributing to the fidelity. We then use the split-basis
partial traces to show that these coefficients satisfy the coherent
constraints with the diagonal part of the original auxiliary.
The two steps establish score preservation and causal feasibility,
respectively.

\subsection{The physical partial traces}
\label{sec:branching_partial_traces}

The identities below adapt the standard partial-trace rules for
branching-adapted matrix units~\cite[Lemmas~7 and~9]{StudzinskiEtAlMultiPBT2022}
to our two-block decomposition; see also their use in unitary
conjugation~\cite[Sec.~IV-D1]{EblerEtAlComplexConjugation}.
The one-box branching rules in  Eq.~\eqref{eq:one-box-specht-branching}
add tensor factors one at a time. Tracing the last system reverses
the final branching step, and repeated traces give a telescoping
ratio of the initial and retained representation dimensions.
Our split basis~\eqref{eq:corr-P3} instead resolves the multiplicities
into the two block representations and their Littlewood--Richardson
coupling labels.

To see why this also permits tracing the first block $I$, we use the
coupling construction underlying~\eqref{eq:corr-P3}. In the ordering
$I_1,\ldots,I_k,P_1,\ldots,P_\ell$, the last-system trace rule does not
directly trace out $I$. We first decompose $I$ and $P$ separately into
their Schur sectors. For fixed $\lambda,\alpha,\beta$, choose isometric
intertwiners
\begin{equation}
 C_r:\mathcal U_\lambda\longrightarrow
       \mathcal U_\alpha\otimes\mathcal U_\beta,
 \qquad C_s^\dagger C_r=\delta_{rs}I_{\mathcal U_\lambda},
 \qquad 1\le r,s\le c_{\alpha\beta}^\lambda.
\end{equation}
Together with the multiplicity vectors $|u\rangle\in\mathcal S_\alpha$
and $|a\rangle\in\mathcal S_\beta$, these maps specify the split basis;
the same coupling maps are used for every $u,a$. Within a fixed
$(\alpha,\beta)$ block, the representation-space part of a matrix unit
is $C_rC_s^\dagger$, while its multiplicity part is
$|u\rangle\langle v|\otimes|a\rangle\langle b|$.

Tracing $I$ first gives $\delta_{\alpha\alpha'}\delta_{uv}$ by
orthogonality of its sectors and multiplicity vectors. The remaining
representation-space operator intertwines $\mathcal U_{\beta'}$ and
$\mathcal U_\beta$. Schur's lemma makes it zero for $\beta\ne\beta'$
and a scalar multiple of $I_{\mathcal U_\beta}$ otherwise. For
$\beta=\beta'$, its trace is
\begin{equation}
 \Tr\!\left[\Tr_{\mathcal U_\alpha}(C_rC_s^\dagger)\right]
 =\Tr(C_s^\dagger C_r)=\delta_{rs}m_\lambda,
\end{equation}
so that scalar is $\delta_{rs}m_\lambda/m_\beta$. The target
multiplicity operator $|a\rangle\langle b|$ remains. Tracing the other
block with the same coupling maps instead gives
$\delta_{ab}$ and the factor $\delta_{rs}m_\lambda/m_\alpha$.
Thus both partial traces are simple in one fixed split basis,
including when coupling multiplicities exceed one. This argument
uses the block coupling and orthogonality; the real convention is not
needed for the trace identities. By linearity, for each retained sector
$\beta$, the first identity below computes the corresponding block of
$\Tr_I A_{IP}$ for the covariant auxiliary by summing its coefficients
over $\lambda,\alpha,u,r$, with weights $m_\lambda/m_\beta$, while
retaining both target multiplicity indices $a,b$.

For $j=(\alpha,u;\beta,a;r)$ and
$j'=(\alpha',v;\beta',b;s)$ in $\mathcal J_\lambda$, the split basis
satisfies
\begin{align}
 \Tr_I(E^\lambda_{jj'})_{IP}
 &=\delta_{\alpha\alpha'}\delta_{\beta\beta'}
 \delta_{uv}\delta_{rs}\frac{m_\lambda}{m_\beta}(E^\beta_{ab})_P,
 \label{eq:corr-P6}\\
 \Tr_F(E^\lambda_{jj'})_{OF}
 &=\delta_{\alpha\alpha'}\delta_{\beta\beta'}
 \delta_{ab}\delta_{rs}\frac{m_\lambda}{m_\alpha}(E^\alpha_{uv})_O.
 \label{eq:corr-P7}
\end{align}
The Kronecker factors express orthogonality of the representation
sectors, the traced multiplicity labels, and the coupling copies.
The surviving matrix unit retains both multiplicity indices of the
untraced block: $a,b$ on $P$ and $u,v$ on $O$.

The real convention in \eqref{eq:ipof-real-matrix-units} can be seen
directly from the permutation algebra. If $\rho_\lambda$ is a real
orthogonal Specht representation in the chosen split basis, then
\begin{equation}
 E^\lambda_{jj'}=\frac{f^\lambda}{N!}
 \sum_{\pi\in S_N}[\rho_\lambda(\pi^{-1})]_{j'j}V_N(\pi),
 \label{eq:ipof-real-group-algebra}
\end{equation}
where $V_N(\pi)$ permutes the tensor factors. All coefficients and
permutation matrices are real. This fixes a common physical basis on
the paired registers without restricting the unknown unitary.

\subsection{Performance and covariance}
\label{sec:performance_operator}

The transposed query Choi operator in \eqref{eq:second-R1-3} is the
Choi operator for $\overline U^{\otimes k}$. Thus, with the paired vector
$|\Gamma\rangle=\sum_{i,p}|i,p\rangle_{IP}\otimes|i,p\rangle_{OF}$,
the performance operator is the Haar average of
$D^{-2}(I\otimes\overline U^{\otimes N})|\Gamma\rangle
\langle\Gamma|(I\otimes\overline U^{\otimes N})^\dagger$.
At fixed total degree $N$, distinct partitions remain inequivalent on
restriction to $SU(d)$.
Schur orthogonality removes inequivalent sectors and replaces each
representation Choi operator by $I_{m_\lambda}\otimes
I_{m_\lambda}/m_\lambda$. Since the paired matrix units are real,
\begin{equation}
 \Omega=D^{-2}\sum_{\lambda\vdash_dN}\frac1{m_\lambda}
 \sum_{j,j'\in\mathcal J_\lambda}
 (E^\lambda_{jj'})_{IP}\otimes(E^\lambda_{jj'})_{OF}.
 \label{eq:corr-P5}
\end{equation}
Equivalently, its multiplicity factor in the $\lambda$ block is
$|\Phi_\lambda\rangle\langle\Phi_\lambda|$, where
$|\Phi_\lambda\rangle=\sum_j|j,j\rangle$, with weight
$1/(D^2m_\lambda)$. Tracing against \eqref{eq:ipof-C1} gives exactly
the objective in \eqref{eq:corr-R1}.

Let $W_{IP}(V)=V_I^{\otimes k}\otimes V_P^{\otimes\ell}$ and
$W_{OF}(W)=W_O^{\otimes k}\otimes W_F^{\otimes\ell}$. Conjugating a
feasible comb by $W_{IP}(V)\otimes W_{OF}(W)$ preserves its causal
constraints, with auxiliary $W_{IP}(V)A_{IP}W_{IP}(V)^\dagger$.
This follows from covariance of the partial trace and invariance of
the identities on $O$ and $P$. Equation~\eqref{eq:corr-P5} shows that
the fidelity is also unchanged. Averaging independently over $V,W$
therefore permits us to assume
\begin{equation}
 S=\sum_{\lambda,\mu}\sum_{p,q\in\mathcal J_\lambda}
 \sum_{h,h'\in\mathcal J_\mu}
 X^{\lambda,\mu}_{(p,h),(q,h')}
 (E^\lambda_{pq})_{IP}\otimes(E^\mu_{hh'})_{OF},
 \quad X^{\lambda,\mu}\succeq0.
 \label{eq:full-ansatz}
\end{equation}
The auxiliary is covariant as well, since
$A_{IP}=d^{-k}\Tr_{OF}S$. Here and below, $S$ denotes the covariantly
averaged comb. This full form retains every pair of sectors and all
their multiplicity entries; no coherent ansatz has yet been imposed.

\subsection{Extraction of the coherent subcomb}
\label{subsec:coherent_extraction_from_full_covariant}

The performance operator in \eqref{eq:corr-P5} involves only matched
multiplicity labels. We therefore select the principal matrices
\begin{equation}
 G^\lambda_{jj'}=X^{\lambda,\lambda}_{(j,j),(j',j')},
 \qquad G^\lambda\succeq0.
 \label{eq:article-extracted-G}
\end{equation}
Their coherent operator is positive, and direct evaluation gives
\begin{equation}
 \Tr[\Omega R(G)]=\Tr(\Omega S).
\end{equation}
It remains to prove the causal inequalities. This requires the split
basis: preservation of the score alone does not imply feasibility.

Write $A_{IP}=\sum_{\lambda,p,q}A^\lambda_{pq}E^\lambda_{pq}$.
By \eqref{eq:corr-P7}, the $(\lambda,\alpha)$ block of
$\Tr_FS=A_{IP}\otimes I_O$ reads
\begin{equation}
 A^\lambda_{pq}\delta_{uv}
 =\sum_{\mu,\gamma,b,s}\frac{m_\mu}{m_\alpha}
 X^{\lambda,\mu}_{
 (p,(\alpha,u;\gamma,b;s)),
 (q,(\alpha,v;\gamma,b;s))}.
 \label{eq:direct-causal-coefficients}
\end{equation}
Here the sum includes every $\gamma\vdash_d\ell$,
$1\le b\le f^\gamma$, and
$1\le s\le c_{\alpha\gamma}^\mu$.
Fix $\lambda,\alpha,\beta,a,r$ and put
$j_u=(\alpha,u;\beta,a;r)$. With $p=j_u$ and $q=j_v$,
each summand on the right of
\eqref{eq:direct-causal-coefficients}, viewed as a matrix in $u,v$,
is a positive principal submatrix of $X^{\lambda,\mu}$.
Keeping only $(\mu,\gamma,b,s)=(\lambda,\beta,a,r)$ gives
\begin{equation}
 \frac{m_\lambda}{m_\alpha}
 [G^\lambda_{j_uj_v}]_{u,v}
 \preceq \diag_u A^\lambda_{j_uj_u}.
 \label{eq:direct-coherent-block-bound}
\end{equation}
The diagonal on the right follows from $\delta_{uv}$ in the
causal identity.

Define the positive auxiliary
\begin{equation}
 \widehat A_{IP}
 =\sum_{\lambda,j}A^\lambda_{jj}E^\lambda_{jj},
 \qquad \widehat A^\lambda=\diag A^\lambda.
\end{equation}
By \eqref{eq:corr-P7}, the nonzero blocks of $\Tr_FR(G)$
in sector $(\lambda,\alpha)$ act on
$\operatorname{span}\{|j_u\rangle\otimes|u\rangle\}_u$,
one for each $(\beta,a,r)$, and have the matrices on the left
of \eqref{eq:direct-coherent-block-bound}.
These subspaces are mutually orthogonal. The restriction of
$\widehat A^\lambda\otimes I_{f^\alpha}$ to each of them is
the corresponding diagonal on the right; it is also positive on
their orthogonal complement. Thus the block inequalities assemble to
\begin{equation}
 \Tr_FR(G)\preceq\widehat A_{IP}\otimes I_O.
 \label{eq:article-positive-extraction}
\end{equation}
For the other trace, \eqref{eq:corr-P6} gives
\begin{equation}
 \Tr_I\widehat A_{IP}
 =\sum_{\beta,a}\left[
 \sum_{\lambda,\alpha,u,r}\frac{m_\lambda}{m_\beta}
 A^\lambda_{(\alpha,u;\beta,a;r),(\alpha,u;\beta,a;r)}
 \right]E^\beta_{aa}=I_P.
\end{equation}
Each bracket is a diagonal multiplicity entry of
$\Tr_IA_{IP}=I_P$, hence equals one.
Consequently $(G,\widehat A_{IP})$ is feasible with exactly the
Haar fidelity of the original circuit. This proves
$F_{\mathrm{opt}}\le F_{\mathrm{coh}}$; completion in
\eqref{eq:corr-T7} gives the reverse inequality.
The argument establishes domination after the partial trace and
does not require $R(G)\preceq S$.

\subsection{Rank-one coefficients and attainment}
\label{subsec:sectorwise_rank_one_reduction}

It remains to establish the structural assertion in
Theorem~\ref{thm:ce_coherent_lossless}. For a feasible $G^\lambda$ put
$q_\lambda=\langle1_\lambda|G^\lambda|1_\lambda\rangle$. If
$q_\lambda>0$, define
\begin{equation}
 g^\lambda=\frac{G^\lambda|1_\lambda\rangle}{\sqrt{q_\lambda}},
 \qquad \widehat G^\lambda=|g^\lambda\rangle\langle g^\lambda|;
 \label{eq:corr-K1}
\end{equation}
otherwise set $\widehat G^\lambda=0$. With
$z=(G^\lambda)^{1/2}|1_\lambda\rangle$, this is
$(G^\lambda)^{1/2}P_z(G^\lambda)^{1/2}$, where $P_z$ projects onto
$z$. Therefore $0\preceq\widehat G^\lambda\preceq G^\lambda$, while
$\langle1_\lambda|\widehat G^\lambda|1_\lambda\rangle=q_\lambda$.
The embedding $R$ and the partial trace preserve positive order, so
this replacement preserves feasibility and the objective.

Finally, feasibility implies
\begin{equation}
 \Tr A_{IP}\le D,\qquad
 \sum_\lambda m_\lambda^2\Tr G^\lambda=\Tr R(G)\le d^kD.
\end{equation}
The reduced feasible set is closed and bounded, and hence its optimum
is attained. Applying \eqref{eq:corr-K1} to an optimiser gives the
rank-one assertion. Appendix~\ref{subsec:exact_group_theoretic_formula}
shows that the direct compression argument also replaces the auxiliary
of any feasible coherent point by its diagonal part without changing
$G$. Together these arguments complete the proof. The physical dual used in the numerical comparisons
is derived in Appendix~\ref{app:physical-dual}.

\section{Exact and approximate multi-copy transformations}
\label{sec:explicit_primal_constructions}

We first recover the known single-target optimum, then study
single-sector coherent subcombs: the antisymmetric column and its
balanced extension, called the wrapped diagram. We also construct a
circuit from complementary Young diagrams with explicit fidelity
and memory bounds. These constructions benchmark the optimum but
need not attain it at every parameter choice.

We prove the exact threshold $k=(d-1)\ell$ and derive finite error
bounds. Section~\ref{subsec:sector_complement_scaling} compares
estimate-and-apply strategies, and
Section~\ref{subsec:cloning-conjugation-relation} gives further bounds
by composing exact conjugation with cloning.

\subsection{Recovery of the single-target optimum}
\label{subsec:k_to_one_product_recovery}

We recover the optimal $k\to1$ conjugation fidelity established in
Ref.~\cite[Theorem~1]{EblerEtAlComplexConjugation}. Setting $\ell=1$
gives $D=d$, a single target diagram $\beta=(1)$, and
$m_{(1)}=d$, $f^{(1)}=1$. The one-box branching rule in Eq.~\eqref{eq:one-box-specht-branching} gives
$c_{\alpha,(1)}^\lambda=1$ when $\alpha\nearrow\lambda$ and zero
otherwise. Consequently, the exact scalar form of our reduced
programme in Appendix~\ref{app:bisio-allocation},
Eqs.~\eqref{eq:conjugation-scalar-coefficients}--\eqref{eq:conjugation-scalar-allocation},
has a single normalisation condition:
\begin{equation}
 \begin{aligned}
 \Fopt(d,k,1)
 &=\max_{\substack{p_\lambda^{(1)}\ge0\\
                  \sum_\lambda p_\lambda^{(1)}=1}}
   \sum_{\lambda\vdash_d(k+1)}p_\lambda^{(1)}
   \frac{\sum_{\alpha:\,\alpha\nearrow\lambda}m_\alpha}
        {d\,m_\lambda}\\
 &=\frac1d\max_{\lambda\vdash_d(k+1)}
   \frac{\sum_{\alpha:\,\alpha\nearrow\lambda}m_\alpha}
        {m_\lambda}.
 \end{aligned}
\end{equation}
Thus the optimisation reduces to choosing one sector. This is the
same dimension ratio appearing in
Ref.~\cite[Lemma~3, Eq.~(122)]{EblerEtAlComplexConjugation}.

For $1\le k\le d-1$, its maximum follows directly from the
dimension formulae in
Appendix~\ref{subsec:exact_group_theoretic_formula}. If removing
the box $(i,j)$ from $\lambda$ gives $\alpha$, the hook-content
formula gives
\begin{equation}
 \frac{m_\alpha}{m_\lambda}
 =\frac{(k+1)f^\alpha}{f^\lambda(d+j-i)}.
\end{equation}
Since $i\le k+1$ and $j\ge1$, every denominator obeys
$d+j-i\ge d-k>0$. Together with
$\sum_{\alpha:\,\alpha\nearrow\lambda}f^\alpha=f^\lambda$,
this yields
\begin{equation}
 \frac{\sum_{\alpha:\,\alpha\nearrow\lambda}m_\alpha}
      {d\,m_\lambda}
 \le\frac{k+1}{d(d-k)}.
\end{equation}
The column $\lambda=(1^{k+1})$ attains equality: its only
predecessor is $(1^k)$, and its dimension ratio is
$\binom dk/[d\binom d{k+1}]$. This recovers the antisymmetric
maximiser of Ref.~\cite[Theorem~3]{EblerEtAlComplexConjugation}.

Attainment is also explicit in the coherent variables. The column
has $f^{(1^{k+1})}=1$, and the construction in
Appendix~\ref{app:column-check} specialises to
\begin{equation}
 G^{(1^{k+1})}
 =\left[\frac{d\binom dk}{\binom d{k+1}^{2}}\right],
 \qquad G^\lambda=0\quad(\lambda\ne(1^{k+1})).
\end{equation}
Its retained score equals the upper bound. For $\ell=1$, the
replacement branch of the encoder is absent, no classical flag
is needed, and the decoder's completion adds zero fidelity.
The resulting encoder and decoder therefore use no bypass memory;
their comb factorises across $IP\,|\,OF$. The explicit channel
maps and their normalisation are given in
Appendix~\ref{app:column-check}. This proves existence of an
optimal product comb, without asserting that every optimum has
that form.

At $k=d-1$ the fidelity is one, recovering the exact conjugator
of Ref.~\cite{MiyazakiSoedaMurao2019}. For larger $k$, the same
circuit can ignore surplus calls. Hence
\begin{equation}
 F_{\mathrm{opt}}(d,k,1)=
 \begin{cases}
 \dfrac{k+1}{d(d-k)},&1\le k\le d-1,\\[4pt]
 1,&k\ge d-1.
 \end{cases}
 \label{eq:k1_exact_optimal_fidelity}
\end{equation}

\subsection{Single-sector optimality and two-target constructions}
\label{sec:numerical-results}\label{app:previous_numerics}

For multiple targets ($\ell\ge2$), we derive a single-sector optimality
criterion and use it to evaluate and certify two-target constructions.

When $N=k+\ell\le d$, the antisymmetric column $\lambda=(1^N)$ has $f^{(1^N)}=1$, so its coherent matrix $G^{(1^N)}$ is a single scalar. As shown in Appendix~\ref{app:column-check}, the partial-trace constraints fix its maximal subcomb score $F_\wedge$ and the fidelity of its canonical completion~\eqref{eq:corr-T7}:
\begin{equation}
 F_\wedge=\frac{\binom dk\binom d\ell}{d^{2\ell}\binom d{k+\ell}},\qquad
 F(\mathcal E,\mathcal D)=F_\wedge+\frac{d^\ell-\binom d\ell}{d^{3\ell}},
 \label{eq:antisym-main-fidelity}
\end{equation}
realised using at most one classical bit of memory. The column
$(1^N)$ is absent when $N>d$. To define its balanced extension for
all $N$, write $N=k+\ell=sd+b$ with
$s=\lfloor(k+\ell)/d\rfloor$ and $0\le b<d$, and set
\begin{equation}
\lambda_{\mathrm{wrap}}(N,d)
=((s+1)^b,s^{d-b}),
\label{eq:wasb_wrapped_shape}
\end{equation}
which consists of $s$ full columns of height $d$ and one remainder
column of height $b$. For $N\le d$ it is the column $(1^N)$. Restricting~\eqref{eq:corr-R1} to $G^\lambda=0$ for
$\lambda\ne\lambda_{\mathrm{wrap}}$ gives its optimal coherent
subcomb score, obtained from~\eqref{eq:simplex-minimax} at the
vertex $\mu=\mathbf e_{\lambda_{\mathrm{wrap}}}$:
\begin{equation}
 \Fwrap(d,k,\ell)=\left(\sum_{\beta\vdash_d\ell}\sqrt{q_{\lambda_{\mathrm{wrap}}}^\beta}\right)^2.
 \label{eq:fwrap-closed}
\end{equation}
A deterministic completion attains at least this score and may add
fidelity, as the column example above shows. We use $\Fwrap$ for
the coherent score throughout.

Theorem~\ref{thm:simplex-reciprocal} yields a necessary and sufficient analytical criterion for when a single sector $\lambda_*$ achieves the global optimum $\Fopt(d,k,\ell)$.

\begin{proposition}[Exact one-sector optimality criterion]
\label{prop:one-sector-criterion}
For any sector $\lambda\vdash_dN$, let $F_\lambda=(\sum_{\beta\vdash_d\ell}\sqrt{q_\lambda^\beta})^2$ be its single-sector coherent score.
\begin{enumerate}
\item If $s_{\lambda_*\beta_0}=0$ for some $\beta_0\vdash_d\ell$, then $\lambda_*$ is never globally optimal ($\Fopt(d,k,\ell)>F_{\lambda_*}$).
\item A sector $\lambda_*\vdash_dN$ with $s_{\lambda_*\beta}>0$ for all $\beta\vdash_d\ell$ is globally optimal ($\Fopt(d,k,\ell)=F_{\lambda_*}$) if and only if
\begin{equation}
 \sum_{\beta\vdash_d\ell}\frac{q_\lambda^\beta}{\sqrt{q_{\lambda_*}^\beta}}
 \le\sum_{\beta\vdash_d\ell}\sqrt{q_{\lambda_*}^\beta}
 \qquad(\forall\lambda\vdash_dN).
 \label{eq:one-sector-criterion}
\end{equation}
When~\eqref{eq:one-sector-criterion} holds, global optimality is certified in the reciprocal dual~\eqref{eq:conjugation-reciprocal-t} by $t_\beta^*=\sqrt{F_{\lambda_*}\,q_{\lambda_*}^\beta}$.
\end{enumerate}
\end{proposition}

\begin{proof}
Define the concave objective $\tilde\Phi(\mu)=\sum_{\beta\vdash_d\ell}\sqrt{\sum_\lambda\mu_\lambda q_\lambda^\beta}$ on $\Delta(\operatorname{Par}_d(N))$. If $q_{\lambda_*}^{\beta_0}=0$, choose any $\lambda$ with $q_\lambda^{\beta_0}>0$; along $\mu(\varepsilon)=(1-\varepsilon)\mathbf e_{\lambda_*}+\varepsilon\mathbf e_\lambda$, the term $\sqrt{\varepsilon q_\lambda^{\beta_0}}$ has derivative $+\infty$ at $\varepsilon=0^+$, so $\tilde\Phi(\mu(\varepsilon))>\tilde\Phi(\mathbf e_{\lambda_*})$ for small $\varepsilon>0$. When $q_{\lambda_*}^\beta>0$ for all $\beta$, $\tilde\Phi$ is differentiable at $\mathbf e_{\lambda_*}$, and concavity implies that $\mathbf e_{\lambda_*}$ maximises $\tilde\Phi$ over $\Delta(\operatorname{Par}_d(N))$ if and only if the directional derivative $\frac{d}{d\varepsilon}\tilde\Phi((1-\varepsilon)\mathbf e_{\lambda_*}+\varepsilon\mathbf e_\lambda)\big|_{\varepsilon=0^+}=\frac12\sum_\beta(q_\lambda^\beta-q_{\lambda_*}^\beta)/\sqrt{q_{\lambda_*}^\beta}\le0$ for every $\lambda\vdash_dN$, which is~\eqref{eq:one-sector-criterion}. Substituting $t_\beta^*=\sqrt{F_{\lambda_*}\,q_{\lambda_*}^\beta}$ into~\eqref{eq:conjugation-reciprocal-t} gives $\sum_\beta t_\beta^*=F_{\lambda_*}$ and $\sum_\beta q_\lambda^\beta/t_\beta^*\le1$ directly from~\eqref{eq:one-sector-criterion}.
\end{proof}

Proposition~\ref{prop:one-sector-criterion} shows that the coherent
score of the antisymmetric column $(1^N)$ ($N\le d$) is strictly
below the global optimum for $\ell\ge2$. Indeed,
$c_{\alpha\beta}^{(1^N)}=0$ for every $\beta\ne(1^\ell)$, and hence
$s_{(1^N),\beta}=0$ for all $\beta\ne(1^\ell)$, so part~1 applies.

The wrapped sector $\lambda_{\mathrm{wrap}}(N,d)$ also has a direct
relation to the complementary-diagram circuit constructed in
Section~\ref{subsec:schur_sector_complement_protocol}. To state it,
put $s=\lfloor(k+\ell)/d\rfloor$ and define
$\mathcal B_s=\{\beta\vdash_d\ell:\beta_1\le s\}$, with total
weight $p_s(d,\ell)=D^{-1}\sum_{\beta\in\mathcal B_s}m_\beta f^\beta$.
These are the retained target sectors and their weight in
Eqs.~\eqref{eq:ssc_choice_of_s}--\eqref{eq:ssc_allowed_weight} below.

\begin{proposition}[Relation between wrapped sectors and complementary diagrams]
\label{prop:frobenius-unification}
For every $\lambda\vdash_dN$ and $\beta\vdash_d\ell$,
\begin{equation}
 s_{\lambda\beta}=\sum_{\alpha\vdash_dk}m_\alpha c_{\alpha\beta}^\lambda
 \le m_\lambda m_\beta,
 \qquad\text{with equality if and only if}\quad \lambda_d\ge\beta_1.
 \label{eq:frobenius-saturation}
\end{equation}
Consequently, for $\lambda_{\mathrm{wrap}}(N,d)=((s+1)^b,s^{d-b})$ with $s=\lfloor(k+\ell)/d\rfloor$ and $b=N-sd$, we have $\sqrt{q_{\lambda_{\mathrm{wrap}}}^\beta}=f^\beta m_\beta/D$ for every $\beta\in\mathcal B_s$ and $s_{\lambda_{\mathrm{wrap}}\beta}=0$ for every $\beta$ with $\beta_1\ge s+2$, so that
\begin{equation}
 \sqrt{\Fwrap(d,k,\ell)}
 =p_s(d,\ell)+\sum_{\substack{\beta\vdash_d\ell\\\beta_1=s+1}}
 \sqrt{q_{\lambda_{\mathrm{wrap}}}^\beta}
 \ge p_s(d,\ell),
 \label{eq:fwrap-vs-ps}
\end{equation}
with equality $\Fwrap(d,k,\ell)=p_s(d,\ell)^2$ whenever $d\mid(k+\ell)$ ($b=0$).
\end{proposition}

\begin{proof}
Let $\mathcal U_\beta^*$ denote the dual rational representation of $\mathrm{GL}(d)$; on $\U(d)$ it is equivalent to the complex-conjugate representation. Frobenius reciprocity identifies $c_{\alpha\beta}^\lambda$ with the multiplicity of the polynomial representation $\mathcal U_\alpha$ in $\mathcal U_\lambda\otimes\mathcal U_\beta^*$. Hence $s_{\lambda\beta}$ is the sum of the dimensions of its polynomial constituents, and is at most the total dimension $m_\lambda m_\beta$.

Every weight coordinate of $\mathcal U_\lambda$ is at least $\lambda_d$, and every weight coordinate of $\mathcal U_\beta$ is at most $\beta_1$. Thus the last component of every constituent highest weight is at least $\lambda_d-\beta_1$. The tensor product also contains the constituent with highest weight
\begin{equation}
 (\lambda_1-\beta_d,\lambda_2-\beta_{d-1},\ldots,
   \lambda_d-\beta_1).
\end{equation}
This weight is dominant and its last component attains the lower bound. Therefore every constituent is polynomial if and only if $\lambda_d\ge\beta_1$. Their total degree is $N-\ell=k$, so the polynomial constituents are precisely those indexed by $\alpha\vdash_dk$. This proves the equality criterion in~\eqref{eq:frobenius-saturation}.

For $\lambda_{\mathrm{wrap}}=((s+1)^b,s^{d-b})$, every $\beta\in\mathcal B_s$ obeys $\beta_1\le s\le\lambda_d$ and therefore gives $\sqrt{q_{\lambda_{\mathrm{wrap}}}^\beta}=f^\beta m_\beta/D$. On the other hand, $\beta_1>\lambda_1$ implies $c_{\alpha\beta}^{\lambda_{\mathrm{wrap}}}=0$ by diagram containment. Since $\lambda_1\le s+1$, summing over the retained and boundary target sectors gives~\eqref{eq:fwrap-vs-ps}. When $b=0$, $\lambda_1=\lambda_d=s$, and the boundary contribution vanishes.
\end{proof}

We now combine Theorem~\ref{thm:simplex-reciprocal} with
Propositions~\ref{prop:one-sector-criterion} and~\ref{prop:frobenius-unification}
to evaluate two-target constructions and give finite tests of their
global optimality.

\begin{theorem}[Two-target constructions and certificates of optimality]
\label{thm:two-target-exact}
Let $d\ge2$ and $\ell=2$. The two target sectors are $(2)$ and $(1,1)$, with dimensions $d(d+1)/2$ and $d(d-1)/2$ and multiplicities one.
\begin{enumerate}
\item For $d-1\le k\le2(d-1)$, the wrapped sector is $\lambda_{\mathrm{wrap}}=(2^{k-d+2},1^{2d-k-2})$, with coordinates
\begin{equation}
 q_{\lambda_{\mathrm{wrap}}}^{(1,1)}
 =\left(\frac{d-1}{2d}\right)^2,\qquad
 q_{\lambda_{\mathrm{wrap}}}^{(2)}
 =\left(\frac{d+1}{2d}\right)^2\frac{2(k-d+2)}{d(2d-k)}.
 \label{eq:two-target-wrapped-coords}
\end{equation}
Its achievable fidelity is
\begin{equation}
 \Fwrap(d,k,2)
 =\frac{1}{4d^2}\left(d-1+(d+1)\sqrt{\frac{2(k-d+2)}{d(2d-k)}}\right)^2
 \le\Fopt(d,k,2).
 \label{eq:two-target-universal-wrapped}
\end{equation}
Equality holds precisely when this sector satisfies~\eqref{eq:one-sector-criterion}; in particular, it holds at $k=2(d-1)$, where the fidelity is one.
\item At most two sectors are needed for any $d,k$. For $1\le k\le d-2$, the column $\lambda_2=(1^{k+2})$ has
\begin{equation}
 q_{\lambda_2}^{(2)}=0,\qquad
 q_{\lambda_2}^{(1,1)}=
 \frac{(d-1)\binom dk}{2d^3\binom d{k+2}}.
\end{equation}
Choose a second sector $\lambda_1$ and write, locally,
$a=q_{\lambda_1}^{(2)}>0$, $b=q_{\lambda_2}^{(1,1)}$, and
$\Delta=b-q_{\lambda_1}^{(1,1)}>0$. If
$ab\le\Delta(a+\Delta)$, the best mixture on this segment has
\begin{equation}
 \mu_{\lambda_1}=\frac{ab}{\Delta(a+\Delta)},\qquad
 F=b+\frac{ab}{\Delta},\qquad
 t_{(2)}=\frac{ab}{\Delta},\quad t_{(1,1)}=b.
 \label{eq:two-target-two-sector}
\end{equation}
It is globally optimal whenever the displayed $t$ satisfies
$\sum_\beta q_\lambda^\beta/t_\beta\le1$ for every coupled sector.
If $ab>\Delta(a+\Delta)$, the best point on the segment is instead
$\mu_{\lambda_1}=1$, with score
$(\sqrt a+\sqrt{b-\Delta})^2$.
\item Finite certificates give, in particular,
\begin{equation}
 \Fopt(4,2,2)=\frac{49}{304},\qquad
 \Fopt(5,3,2)=\frac{152}{875},\qquad
 \Fopt(6,4,2)=\frac{635}{3456}.
 \label{eq:two-target-k-d-minus-2}
\end{equation}
The active pairs in these three cases consist of the balanced two-column sector and the column sector.
\end{enumerate}
\end{theorem}

\begin{proof}
Put $b=k-d+2\in\{1,\ldots,d\}$ for item~1. The wrapped diagram is $(2^b,1^{d-b})$. Its antisymmetric target coordinate saturates~\eqref{eq:frobenius-saturation}. For the symmetric target $(2)$, the Pieri rule permits one horizontal two-strip predecessor, namely
$\alpha=(2^{b-1},1^{d-b})$. The hook-content formula gives
$m_\alpha/m_{\lambda_{\mathrm{wrap}}}=(d+1)b/(2d-k)$, which proves both coordinates in~\eqref{eq:two-target-wrapped-coords}. Squaring the sum of their square roots gives~\eqref{eq:two-target-universal-wrapped}, and Proposition~\ref{prop:one-sector-criterion} gives the asserted optimality test.

The support bound in item~2 follows from Theorem~\ref{thm:simplex-reciprocal}. The column coordinate follows directly from~\eqref{eq:antisym-main-fidelity} with $\ell=2$. On the indicated segment the square root of the score is
$\sqrt{a\mu}+\sqrt{b-\Delta\mu}$, for $0\le\mu\le1$. Its stationary point is $ab/[\Delta(a+\Delta)]$. Concavity gives this point when it lies in the interval and otherwise gives the endpoint $\mu=1$. In the stationary case the two displayed dual coordinates sum to the achieved score and saturate the inequalities for $\lambda_1,\lambda_2$. Checking the remaining inequalities therefore certifies global optimality.

The first two cases in item~3 are certified in Appendix~\ref{app:exact-numerical-benchmarks}. For $(6,4,2)$, the coordinates of $(2,2,2)$ and $(1^6)$ are respectively $(7/720,1/144)$ and $(0,25/144)$. Equation~\eqref{eq:two-target-two-sector} gives $\mu_{(2,2,2)}=175/3048$ and
$t=(35/3456,25/144)$. The two active inequalities are saturated. Direct substitution of the other nine partitions of six gives a largest remaining row ratio $61/63<1$, proving the third value. In particular, the first finite certificate gives
\begin{equation}
 \Fopt(4,2,2)=\frac{49}{304}\simeq0.16118,
 \label{eq:exact-benchmark-422}
\end{equation}
and the single-sector certificate in the same appendix gives
\begin{equation}
 \Fwrap(4,3,2)=\Fopt(4,3,2)=\frac{23+6\sqrt{10}}{128}\simeq0.32792.
 \label{eq:exact-benchmark-432}
\end{equation}
\end{proof}

The general sector classification for the constructions in
Eqs.~\eqref{eq:two-target-wrapped-coords}--\eqref{eq:two-target-two-sector}
remains open; Section~\ref{subsec:open-sector-selection} states the
corresponding questions.

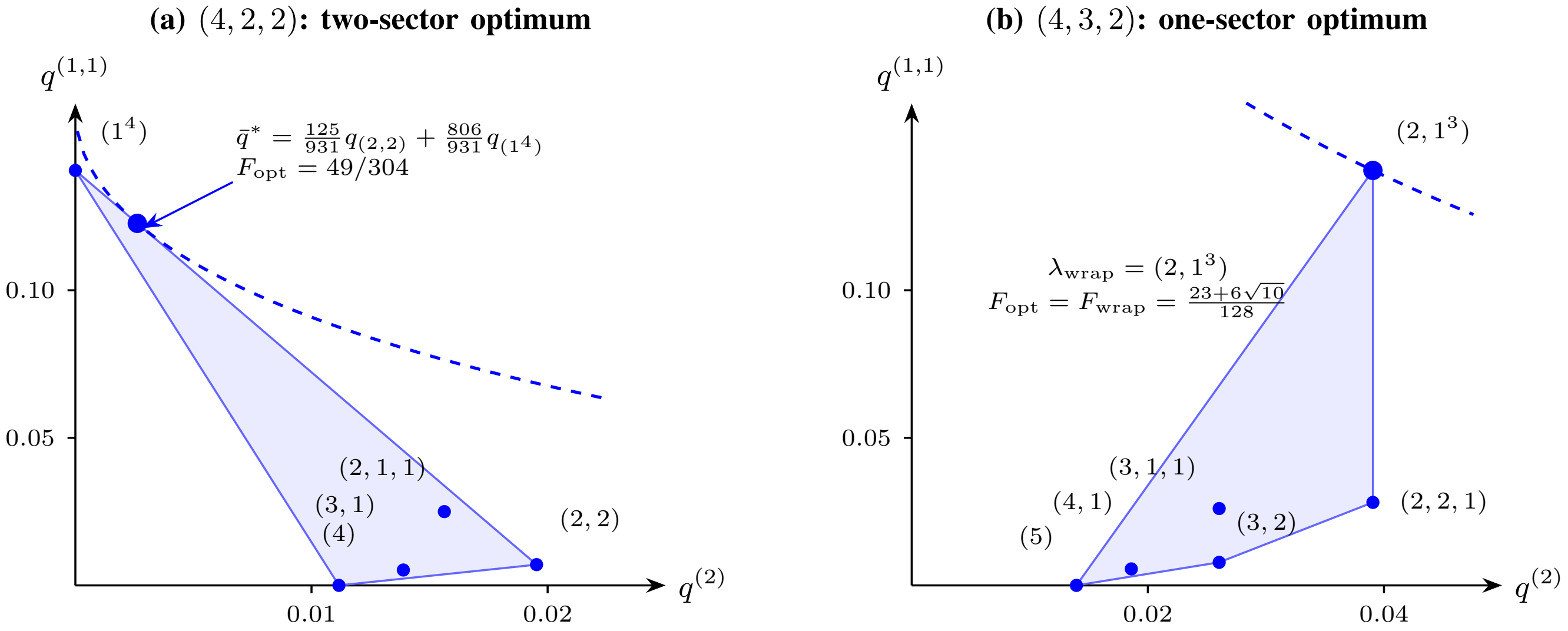
\begin{figure}[!htbp]

\centering
\resizebox{0.98\linewidth}{!}{%
\begin{tikzpicture}[font=\small,line width=.6pt]
\begin{scope}[xshift=0cm]
\node[font=\bfseries\small,anchor=south] at (3,5.45) {(a) $(4,2,2)$: two-sector optimum};
\draw[-Stealth] (0,0)--(6,0) node[right] {$q^{(2)}$};
\draw[-Stealth] (0,0)--(0,4.9) node[above] {$q^{(1,1)}$};
\fill[blue!8] (0.0000000000,4.2187500000)--(2.6785714286,0.0000000000)--(4.6875000000,0.2109375000)--cycle;
\draw[blue!60] (0.0000000000,4.2187500000)--(2.6785714286,0.0000000000)--(4.6875000000,0.2109375000)--cycle;
\draw (2.4000000000,0.0000000000)--(2.4000000000,-0.0800000000) node[below,font=\scriptsize] {$0.01$};
\draw (4.8000000000,0.0000000000)--(4.8000000000,-0.0800000000) node[below,font=\scriptsize] {$0.02$};
\draw (0.0000000000,1.5000000000)--(-0.0800000000,1.5000000000) node[left,font=\scriptsize] {$0.05$};
\draw (0.0000000000,3.0000000000)--(-0.0800000000,3.0000000000) node[left,font=\scriptsize] {$0.10$};
\draw[blue,dashed,line width=.9pt] (0.0200000000,4.6181280139)--(0.0880000000,4.3852637464)--(0.1560000000,4.2408837813)--(0.2240000000,4.1276058395)--(0.2920000000,4.0317960842)--(0.3600000000,3.9475768333)--(0.4280000000,3.8717738242)--(0.4960000000,3.8024416039)--(0.5640000000,3.7382855821)--(0.6320000000,3.6783927001)--(0.7000000000,3.6220904179)--(0.7680000000,3.5688663783)--(0.8360000000,3.5183195950)--(0.9040000000,3.4701292464)--(0.9720000000,3.4240338861)--(1.0400000000,3.3798171104)--(1.1080000000,3.3372973893)--(1.1760000000,3.2963206718)--(1.2440000000,3.2567548929)--(1.3120000000,3.2184858156)--(1.3800000000,3.1814138342)--(1.4480000000,3.1454514769)--(1.5160000000,3.1105214327)--(1.5840000000,3.0765549716)--(1.6520000000,3.0434906677)--(1.7200000000,3.0112733566)--(1.7880000000,2.9798532767)--(1.8560000000,2.9491853562)--(1.9240000000,2.9192286165)--(1.9920000000,2.8899456701)--(2.0600000000,2.8613022949)--(2.1280000000,2.8332670713)--(2.1960000000,2.8058110709)--(2.2640000000,2.7789075884)--(2.3320000000,2.7525319098)--(2.4000000000,2.7266611101)--(2.4680000000,2.7012738777)--(2.5360000000,2.6763503591)--(2.6040000000,2.6518720234)--(2.6720000000,2.6278215418)--(2.7400000000,2.6041826817)--(2.8080000000,2.5809402114)--(2.8760000000,2.5580798161)--(2.9440000000,2.5355880225)--(3.0120000000,2.5134521309)--(3.0800000000,2.4916601545)--(3.1480000000,2.4702007648)--(3.2160000000,2.4490632417)--(3.2840000000,2.4282374290)--(3.3520000000,2.4077136937)--(3.4200000000,2.3874828889)--(3.4880000000,2.3675363202)--(3.5560000000,2.3478657149)--(3.6240000000,2.3284631941)--(3.6920000000,2.3093212469)--(3.7600000000,2.2904327063)--(3.8280000000,2.2717907285)--(3.8960000000,2.2533887719)--(3.9640000000,2.2352205793)--(4.0320000000,2.2172801608)--(4.1000000000,2.1995617777)--(4.1680000000,2.1820599288)--(4.2360000000,2.1647693360)--(4.3040000000,2.1476849323)--(4.3720000000,2.1308018501)--(4.4400000000,2.1141154104)--(4.5080000000,2.0976211126)--(4.5760000000,2.0813146252)--(4.6440000000,2.0651917772)--(4.7120000000,2.0492485494)--(4.7800000000,2.0334810676)--(4.8480000000,2.0178855944)--(4.9160000000,2.0024585232)--(4.9840000000,1.9871963720)--(5.0520000000,1.9720957766)--(5.1200000000,1.9571534861)--(5.1880000000,1.9423663571)--(5.2560000000,1.9277313486)--(5.3240000000,1.9132455180)--(5.3920000000,1.8989060163);
\fill[blue] (2.6785714286,0.0000000000) circle(1.9pt);
\node[font=\scriptsize,anchor=south] at (2.6785714286,0.2600000000) {$(4)$};
\fill[blue] (3.3333333333,0.1562500000) circle(1.9pt);
\node[font=\scriptsize,anchor=south east] at (3.1833333333,0.5562500000) {$(3,1)$};
\fill[blue] (4.6875000000,0.2109375000) circle(1.9pt);
\node[font=\scriptsize,anchor=south west] at (4.7875000000,0.4109375000) {$(2,2)$};
\fill[blue] (3.7500000000,0.7500000000) circle(1.9pt);
\node[font=\scriptsize,anchor=south east] at (3.7000000000,0.9300000000) {$(2,1,1)$};
\fill[blue] (0.0000000000,4.2187500000) circle(1.9pt);
\node[font=\scriptsize,anchor=south west] at (0.1200000000,4.3487500000) {$(1^4)$};
\fill[blue] (0.6293635875,3.6806441327) circle(2.8pt);
\end{scope}
\node[font=\scriptsize,align=left] at (3.2,4.4) {$\bar q^*=\frac{125}{931}q_{(2,2)}+\frac{806}{931}q_{(1^4)}$\\$\Fopt=49/304$};
\draw[-Stealth,blue] (1.6,4.1)--(0.6793635875,3.6306441327);
\begin{scope}[xshift=8.5cm]
\node[font=\bfseries\small,anchor=south] at (3,5.45) {(b) $(4,3,2)$: one-sector optimum};
\draw[-Stealth] (0,0)--(6,0) node[right] {$q^{(2)}$};
\draw[-Stealth] (0,0)--(0,4.9) node[above] {$q^{(1,1)}$};
\fill[blue!8] (1.6741071429,0.0000000000)--(3.1250000000,0.2343750000)--(4.6875000000,0.8437500000)--(4.6875000000,4.2187500000)--cycle;
\draw[blue!60] (1.6741071429,0.0000000000)--(3.1250000000,0.2343750000)--(4.6875000000,0.8437500000)--(4.6875000000,4.2187500000)--cycle;
\draw (2.4000000000,0.0000000000)--(2.4000000000,-0.0800000000) node[below,font=\scriptsize] {$0.02$};
\draw (4.8000000000,0.0000000000)--(4.8000000000,-0.0800000000) node[below,font=\scriptsize] {$0.04$};
\draw (0.0000000000,1.5000000000)--(-0.0800000000,1.5000000000) node[left,font=\scriptsize] {$0.05$};
\draw (0.0000000000,3.0000000000)--(-0.0800000000,3.0000000000) node[left,font=\scriptsize] {$0.10$};
\draw[blue,dashed,line width=.9pt] (3.4000000000,4.9041736799)--(3.4300000000,4.8862146972)--(3.4600000000,4.8683668098)--(3.4900000000,4.8506285760)--(3.5200000000,4.8329985849)--(3.5500000000,4.8154754555)--(3.5800000000,4.7980578362)--(3.6100000000,4.7807444034)--(3.6400000000,4.7635338611)--(3.6700000000,4.7464249399)--(3.7000000000,4.7294163962)--(3.7300000000,4.7125070117)--(3.7600000000,4.6956955924)--(3.7900000000,4.6789809683)--(3.8200000000,4.6623619923)--(3.8500000000,4.6458375398)--(3.8800000000,4.6294065082)--(3.9100000000,4.6130678160)--(3.9400000000,4.5968204024)--(3.9700000000,4.5806632270)--(4.0000000000,4.5645952689)--(4.0300000000,4.5486155261)--(4.0600000000,4.5327230154)--(4.0900000000,4.5169167718)--(4.1200000000,4.5011958478)--(4.1500000000,4.4855593132)--(4.1800000000,4.4700062547)--(4.2100000000,4.4545357750)--(4.2400000000,4.4391469931)--(4.2700000000,4.4238390435)--(4.3000000000,4.4086110758)--(4.3300000000,4.3934622543)--(4.3600000000,4.3783917580)--(4.3900000000,4.3633987798)--(4.4200000000,4.3484825265)--(4.4500000000,4.3336422182)--(4.4800000000,4.3188770883)--(4.5100000000,4.3041863828)--(4.5400000000,4.2895693604)--(4.5700000000,4.2750252920)--(4.6000000000,4.2605534603)--(4.6300000000,4.2461531598)--(4.6600000000,4.2318236965)--(4.6900000000,4.2175643873)--(4.7200000000,4.2033745601)--(4.7500000000,4.1892535537)--(4.7800000000,4.1752007170)--(4.8100000000,4.1612154093)--(4.8400000000,4.1472969998)--(4.8700000000,4.1334448674)--(4.9000000000,4.1196584007)--(4.9300000000,4.1059369974)--(4.9600000000,4.0922800648)--(4.9900000000,4.0786870186)--(5.0200000000,4.0651572836)--(5.0500000000,4.0516902932)--(5.0800000000,4.0382854890)--(5.1100000000,4.0249423210)--(5.1400000000,4.0116602472)--(5.1700000000,3.9984387335)--(5.2000000000,3.9852772535)--(5.2300000000,3.9721752885)--(5.2600000000,3.9591323271)--(5.2900000000,3.9461478652)--(5.3200000000,3.9332214060)--(5.3500000000,3.9203524594)--(5.3800000000,3.9075405423)--(5.4100000000,3.8947851785)--(5.4400000000,3.8820858982)--(5.4700000000,3.8694422381)--(5.5000000000,3.8568537412)--(5.5300000000,3.8443199568)--(5.5600000000,3.8318404402)--(5.5900000000,3.8194147530)--(5.6200000000,3.8070424622)--(5.6500000000,3.7947231410)--(5.6800000000,3.7824563679)--(5.7100000000,3.7702417273);
\fill[blue] (1.6741071429,0.0000000000) circle(1.9pt);
\node[font=\scriptsize,anchor=south east] at (1.5741071429,0.2300000000) {$(5)$};
\fill[blue] (2.2321428571,0.1674107143) circle(1.9pt);
\node[font=\scriptsize,anchor=south east] at (2.1821428571,0.5874107143) {$(4,1)$};
\fill[blue] (3.1250000000,0.2343750000) circle(1.9pt);
\node[font=\scriptsize,anchor=south west] at (3.1650000000,0.3743750000) {$(3,2)$};
\fill[blue] (3.1250000000,0.7812500000) circle(1.9pt);
\node[font=\scriptsize,anchor=south east] at (3.0250000000,0.9412500000) {$(3,1,1)$};
\fill[blue] (4.6875000000,0.8437500000) circle(1.9pt);
\node[font=\scriptsize,anchor=west] at (4.8275000000,0.8437500000) {$(2,2,1)$};
\fill[blue] (4.6875000000,4.2187500000) circle(1.9pt);
\node[font=\scriptsize,anchor=south west] at (4.7875000000,4.3587500000) {$(2,1^3)$};
\fill[blue] (4.6875000000,4.2187500000) circle(2.8pt);
\end{scope}
\node[font=\scriptsize,align=center] at (10.8,3.05)
 {$\lambda_{\mathrm{wrap}}=(2,1^3)$\\$\Fopt=\Fwrap=\frac{23+6\sqrt{10}}{128}$};
\end{tikzpicture}}
\caption{\normalfont coupled-sector polytopes for two certified examples. The filled region is the convex hull of the actual sector vectors, and the dashed curve is the optimal level set of $\sqrt{q^{(2)}}+\sqrt{q^{(1,1)}}$. (a) At $(4,2,2)$ the optimum lies on a two-sector edge with the displayed weights. (b) At $(4,3,2)$ the wrapped vertex maximises both coordinates. These finite examples are certified in Appendix~\ref{app:exact-numerical-benchmarks}; they do not establish universal wrapped dominance.}
\label{fig:pareto-simplex}
\end{figure}

Table~\ref{tab:wrapped_single_block_numerics} compares the wrapped restriction with ten exactly certified unrestricted optima. For $(4,2,3)$, Eq.~\eqref{eq:cert-423-opt} specifies the optimum through an isolated algebraic root. Appendix~\ref{app:exact-numerical-benchmarks} gives the matching primal and dual certificates; Figure~\ref{fig:pareto-simplex} illustrates two examples.

\begin{table}[htbp]

\renewcommand{\tablename}{Table}
\centering\small
\setlength{\tabcolsep}{4pt}
\begin{tabular}{@{}cccccl@{}}
\toprule
$(d,k,\ell)$ & $\lambda_{\mathrm{wrap}}$ & $\Fwrap$ & $\Fopt$ (exact) & value (approx.) & active sectors $\lambda$\\
\midrule
$(4,2,2)$ & $(1^4)$ & $\frac9{64}$ & $\frac{49}{304}$ & $0.161184$ & $(2,2),\ (1^4)$ \\[5pt]
$(4,3,2)$ & $(2,1^3)$ & $\frac{23+6\sqrt{10}}{128}$ & $\frac{23+6\sqrt{10}}{128}$ & $0.327919$ & $(2,1^3)$ \\[5pt]
$(4,4,2)$ & $(2,2,1,1)$ & $\frac{121}{256}$ & $\frac{121}{256}$ & $0.472656$ & $(2,2,1,1)$ \\[5pt]
$(4,5,2)$ & $(2,2,2,1)$ & $\frac{43+30\sqrt2}{128}$ & $\frac{43+30\sqrt2}{128}$ & $0.667394$ & $(2,2,2,1)$ \\[5pt]
$(4,1,3)$ & $(1^4)$ & $\frac1{256}$ & $\frac{281}{27776}$ & $0.010117$ & $(3,1),\ (2,1,1),\ (1^4)$ \\[5pt]
$(4,2,3)$ & $(2,1^3)$ & $\frac{17+2\sqrt{30}}{512}$ & Eq.~\eqref{eq:cert-423-opt} & $0.055663$ & $(3,1,1),\ (2,1^3)$ \\[5pt]
$(4,3,3)$ & $(2,2,1,1)$ & $\frac{21+4\sqrt5}{256}$ & $\frac{89+4\sqrt{85}}{1024}$ & $0.122928$ & $(3,1^3),\ (2,2,1,1)$ \\[5pt]
$(4,5,3)$ & $(2^4)$ & $\frac{121}{256}$ & $\frac{1459+34\sqrt{70}}{3584}$ & $0.486458$ & $(3,3,1,1),\ (2^4)$ \\[5pt]
$(5,3,2)$ & $(1^5)$ & $\frac4{25}$ & $\frac{152}{875}$ & $0.173714$ & $(2,2,1),\ (1^5)$ \\[5pt]
$(5,4,2)$ & $(2,1^4)$ & $\frac{23+4\sqrt{15}}{125}$ & $\frac{23+4\sqrt{15}}{125}$ & $0.307935$ & $(2,1^4)$ \\[5pt]
\bottomrule
\end{tabular}
\caption{\normalfont wrapped-sector scores and unrestricted optima. Every row has an exact certificate in Appendix~\ref{app:exact-numerical-benchmarks}; the decimal column evaluates the displayed expression. The $(4,2,3)$ optimum is given by the isolated-root expression~\eqref{eq:cert-423-opt}. The listed sectors support an optimal simplex mixture. Appendix~\ref{app:previous_comparisons} summarises the numerical checks.}
\label{tab:wrapped_single_block_numerics}
\end{table}

\subsection{A circuit from complementary Young diagrams}
\label{subsec:schur_sector_complement_protocol}

We next construct an explicit coherent circuit without solving an SDP, adapting the Schur-sector simulation method of Ref.~\cite[Appendix~E]{ChiribellaYangHuang2015} to complementary Young diagrams; complete channel maps are verified in Appendix~\ref{app:sector_complement_circuit}. In fixed Schur coordinates on $\Hil_\ell=(\C^d)^{\otimes\ell}$, the target action $T_U=\overline U^{\otimes\ell}$ decomposes as
\begin{equation}
\mathcal H_\ell\simeq
\bigoplus_{\beta\vdash_d\ell}
\overline{\mathcal U_\beta^{(d)}}\otimes\mathcal S_\beta,
\qquad
T_U\simeq\bigoplus_{\beta\vdash_d\ell}
\overline{U_\beta(U)}\otimes I_{\mathcal S_\beta},
\qquad
\sum_{\beta\vdash_d\ell}m_\beta^{(d)}f^\beta=d^\ell=D.
\label{eq:ssc_schur_weyl_decomposition}
\end{equation}
Padding each $\beta\vdash_d\ell$ to $d$ rows, if $\beta_1\le s$ its complement in a $d\times s$ rectangle is
\begin{equation}
\beta^{\vee,s}=(s-\beta_d,\ldots,s-\beta_1),
\qquad |\beta^{\vee,s}|=ds-\ell,
\qquad
\mathcal U_{\beta^{\vee,s}}^{(d)}
\simeq(\det)^s\otimes\overline{\mathcal U_\beta^{(d)}}.
\label{eq:ssc_complement_diagram}
\end{equation}
Consequently, there is a fixed unitary intertwiner $J_{\beta,s}$ between the representation spaces satisfying
\begin{equation}
U_{\beta^{\vee,s}}(U)J_{\beta,s}
=J_{\beta,s}\overline{U_\beta(U)}
\qquad(U\in\SU(d)).
\label{eq:second-R2-3}
\end{equation}
Given $k$ queries, we set
\begin{align}
s&=\left\lfloor\frac{k+\ell}{d}\right\rfloor,
\qquad
\mathcal B_s=\{\beta\vdash_d\ell:\beta_1\le s\},
\label{eq:ssc_choice_of_s}\\
p_s(d,\ell)&=\frac{\operatorname{Tr}\Pi_s}{D}
=\frac1{d^\ell}\sum_{\beta\in\mathcal B_s}m_\beta^{(d)}f^\beta,
\label{eq:ssc_allowed_weight}
\end{align}

where $\Pi_s$ projects onto the retained target subspace. If $\mathcal B_s=\emptyset$, then $\Pi_s=0$ and we use the replacement channel $\rho\mapsto I_F/D$, whose fidelity is $D^{-2}$; no active-query embedding is needed. In the following construction assume $\mathcal B_s\ne\emptyset$, equivalently $s\ge\lceil\ell/d\rceil$. Then $q=ds-\ell\ge0$, and we use $q$ active queries, discarding the remaining $0\le k-q\le d-1$ queries. For this nonempty retained subspace, a common quantum memory $\mathcal M_s$ of dimension
\begin{equation}
\dim\mathcal M_s=
\max_{\beta\in\mathcal B_s}
\left\lceil\frac{f^\beta}{f^{\beta^{\vee,s}}}\right\rceil
\label{eq:article_complement_memory}
\end{equation}
suffices to embed each $\mathcal S_\beta$ isometrically via
$V_\beta:\mathcal S_\beta\to\mathcal S_{\beta^{\vee,s}}\otimes\mathcal M_s$.
Let $\widehat E_s$ denote the encoder on $\Pi_s\Hil_\ell$ in Schur
coordinates and $E_s$ the same isometry in the physical basis. They obey
\begin{equation}
\widehat E_s(|\psi_\beta\rangle\otimes|a_\beta\rangle)
=J_{\beta,s}|\psi_\beta\rangle\otimes V_\beta|a_\beta\rangle,
\qquad
E_s^\dagger(U^{\otimes q}\otimes I_{\mathcal M_s})E_s
=T_U\big|_{\Pi_s\mathcal H_\ell},
\label{eq:second-R2-7}
\end{equation}
and preserve coherence across all sectors $\beta\in\mathcal B_s$. Completing the orthogonal complement $Q_s=I-\Pi_s$ with one classical failure flag and the replacement state $\sigma_0=Q_s/\Tr Q_s$ (when $p_s<1$) yields the deterministic channel
\begin{equation}
\Phi_{U,s}(\rho)
=T_U\Pi_s\rho\Pi_sT_U^\dagger
+\operatorname{Tr}(Q_s\rho)\sigma_0,
\qquad \sigma_0=\frac{Q_s}{\operatorname{Tr}Q_s},
\label{eq:second-R2-11}
\end{equation}
whose global channel fidelity is independent of $U$ and equals
\begin{align}
F_{\mathrm{ch}}(\Phi_{U,s},T_U)
&=\begin{cases}
p_s^2+D^{-2},&p_s<1,\\
1,&p_s=1,
\end{cases}
\label{eq:second-R3-3}\\
F_{\mathrm{ch}}(\Phi_{U,s},T_U)
&\ge p_s^2=:F_{\mathrm{sec}}^{\mathrm{lb}}(d,k,\ell).
\label{eq:ssc_sector_complement_lower_bound}
\end{align}

For comparison, consider a composed protocol that first implements
$N'$ exact conjugate queries from $(d-1)N'$ calls of
$U$~\cite{MiyazakiSoedaMurao2019}, where
$1\le N'\le\lfloor k/(d-1)\rfloor$, $N'<\ell$, and
$d\mid(\ell-N')$. It then applies the Schur-sector replication
circuit of Ref.~\cite[Appendix~E]{ChiribellaYangHuang2015}, retaining
$\mathcal A=\{\beta\vdash_d\ell:\beta_d\ge(\ell-N')/d\}$.
Every $\beta\in\mathcal A$ obeys
\begin{equation}
\beta_1\le\ell-(d-1)\beta_d
\le\frac{\ell+(d-1)N'}d
\le\frac{\ell+k}d
\quad\Longrightarrow\quad
\mathcal A\subseteq\mathcal B_s.
\label{eq:article_retained_inclusion}
\end{equation}
The inclusion is strict, for instance, at $(d,k,\ell)=(3,2,4)$ ($N'=1$), where $\mathcal A=\{(2,1,1)\}$ has retained weight $r=1/9$, while $\mathcal B_s=\{(2,1,1),(2,2)\}$ has weight $p_s=7/27$, giving
\begin{equation}
F_{\mathrm{composed}}=\frac9{729},\qquad
p_s^2=\frac{49}{729},\qquad
F_{\mathrm{ch}}(\Phi_{U,s},T_U)=\frac{442}{6561}.
\label{eq:article_complement_comparison_example}
\end{equation}
\subsection{The exact query threshold}
\label{subsec:exact_parallel_threshold}

The complementary-diagram circuit is exact once every target diagram
fits in the rectangle. Theorem~\ref{thm:simplex-reciprocal} and
Proposition~\ref{prop:frobenius-unification} give a short converse,
valid with arbitrary finite memory: unit fidelity requires every
target sector to saturate its dimension
bound, which fixes the minimum number of queries.

\begin{proposition}[Exact deterministic parallel query threshold]
\label{prop:ssc_exact_parallel_threshold}
For $d\ge2$ and $\ell\ge1$, a deterministic parallel circuit implements
the channel of $\overline U^{\otimes\ell}$ exactly for every
$U\in SU(d)$ using $k$ calls of $U$ if and only if
\begin{equation}
k\ge(d-1)\ell.
\label{eq:second-R4-1}
\end{equation}
\end{proposition}

\begin{proof}
For necessity, combine~\eqref{eq:main-q-lambda-beta} with the Frobenius
bound~\eqref{eq:frobenius-saturation} to obtain
\begin{equation}
q_\lambda^\beta\le\left(\frac{m_\beta f^\beta}{D}\right)^2,
\qquad\text{with equality if and only if}\quad
\lambda_d\ge\beta_1.
\label{eq:exact-threshold-coordinate-bound}
\end{equation}
Hence every probability vector $\mu$ in~\eqref{eq:simplex-minimax}
satisfies
\begin{equation}
\sum_{\beta\vdash_d\ell}
\sqrt{\sum_{\lambda\vdash_dN}\mu_\lambda q_\lambda^\beta}
\le\sum_{\beta\vdash_d\ell}\frac{m_\beta f^\beta}{D}=1,
\label{eq:exact-threshold-simplex-bound}
\end{equation}
where the last equality is Schur--Weyl dimension counting.
Exact implementation gives $\Fopt(d,k,\ell)=1$. The simplex maximum
is attained by compactness, and equality in the sum above requires
equality in every target coordinate. Thus, for every $\beta$,
\begin{equation}
\sum_\lambda\mu_\lambda
\left[\left(\frac{m_\beta f^\beta}{D}\right)^2
      -q_\lambda^\beta\right]=0.
\end{equation}
Each summand is nonnegative. Every sector with $\mu_\lambda>0$
therefore saturates~\eqref{eq:exact-threshold-coordinate-bound} for
every target partition. In particular, $\beta=(\ell)$ is always an
allowed target, so $\lambda_d\ge\ell$ for each such sector. At least
one has positive weight, and its $d$ rows give
$k+\ell=|\lambda|\ge d\lambda_d\ge d\ell$.

For sufficiency, tensor the antisymmetric isometry $E$ of
Ref.~\cite{MiyazakiSoedaMurao2019}, which obeys
$U^{\otimes(d-1)}E=E\overline U$. Then
\begin{equation}
U^{\otimes(d-1)\ell}E^{\otimes\ell}
=E^{\otimes\ell}\overline U^{\otimes\ell}.
\label{eq:article_tensorized_conjugator}
\end{equation}
Encoding by $E^{\otimes\ell}$ and decoding on its invariant image
implement the target, including on inputs entangled with a reference.
Extra queries may be ignored. The complementary-diagram circuit also
becomes exact: $k\ge(d-1)\ell$ implies $s\ge\ell$, so every target
partition is retained and $\Pi_s=I$.
\end{proof}

The argument also proves the equivalence
\begin{equation}
F_{\mathrm{opt}}(d,k,\ell)=1
\quad\Longleftrightarrow\quad k\ge(d-1)\ell.
\label{eq:second-R4-5}
\end{equation}
Indeed, the necessity proof uses only unit optimal Haar-averaged
fidelity, and the construction attains it. More generally, the optimum
is attained by a deterministic circuit by
Theorem~\ref{thm:simplex-reciprocal} and positive completion.
Its channel fidelity is continuous in $U$ and at most one, so a Haar
average of one forces fidelity one everywhere: any strict deficit
would persist on an open set of positive Haar measure. Fidelity one
identifies the target unitary channel. In particular, exact
implementation with $\ell>k$ is impossible for every $d\ge2$.
When $k=\ell$, it is possible for qubits and impossible for $d>2$.

For one target, the lower bound was proved by a diagonal-phase
argument in Ref.~\cite[Sec.~V]{QuintinoEtAl2019}. The multi-target
bound also follows from the subgroup query theorem of
Ref.~\cite{OdakeYoshidaMurao2025} (Theorem~S1 in the Supplemental Material
and Theorem~S5 in the arXiv version). Restrict $U$ to the
determinant-one diagonal torus and encode by the fixed isometry
$W|i\rangle=|i\rangle^{\otimes\ell}$. Since
$\overline U^{\otimes\ell}W=WU^{-\ell}$, an exact target processor
implements $U\mapsto U^{-\ell}$ on one $d$-dimensional system with
the same queries. This is a linear encoding, not a map that copies
arbitrary unknown states. At the identity, the derivative of
$U\mapsto U^{-\ell}$ on diagonal traceless generators is $H\mapsto-\ell H$. Positive homogeneity of the source's
subgroup bound therefore multiplies the diagonal-inversion value
$d-1$ by $\ell$. This encoding matches the theorem's input and output
dimensions; applying it directly to the $d^\ell$-dimensional target
would not meet that hypothesis.

\subsection{High-fidelity scaling}
\label{subsec:sector_complement_scaling}

Approximate transformations can approach unit fidelity below the exact
query threshold. Their performance is controlled by the dimension of
the target subspace selected by the circuit. Introduce the Schur--Weyl
probability measure
\begin{align}
\mathbb P_{\ell,d}^{\mathrm{SW}}(\beta)
=\frac{m_\beta^{(d)}f^\beta}{d^\ell},
\label{eq:ssc_schur_weyl_measure}
\\
p_s(d,\ell)=\mathbb P_{\ell,d}^{\mathrm{SW}}[\beta_1\le s].
\label{eq:ssc_probability_interpretation}
\end{align}
Appendix~\ref{app:schur_sector_concentration} proves the uniform
moment bound
\begin{equation}
\mathbb E\bigl[(\beta_1-\ell/d)^2\bigr]\le\frac{17}{4}\ell.
\label{eq:article_first_row_moment}
\end{equation}
It combines the first-row expectation estimate of
Ref.~\cite[Theorem~5.2]{ODonnellWright2016} with an elementary
bounded-difference variance estimate. O'Donnell and Wright also give expectation bounds for every row of the diagram~\cite{ODonnellWright2017}.
The centre $\ell/d$ is the average row length of each diagram, not
the expectation of its first row. The first-row fluctuations are
therefore at most of order $\sqrt\ell$ in probability, whereas the
rectangle width exceeds $\ell/d$ by approximately $k/d$.
The next estimate quantifies this comparison and retains the integer
cutoff in the discarded event.

\begin{proposition}[High-fidelity scaling]
\label{prop:ssc_high_fidelity_scaling}
Let $d\ge2$, $\ell\ge1$, $k\ge1$, and
$s=\lfloor(k+\ell)/d\rfloor$. Then
\begin{equation}
1-p_s(d,\ell)\le
\min\left\{1,\frac{17\ell}{4(s+1-\ell/d)^2}\right\}.
\label{eq:second-R5-2}
\end{equation}
Define
\begin{equation}
\delta_{d,k,\ell}=\min\left\{1,
\frac{17d^2\ell}{4(k+1)^2}\right\}.
\label{eq:article_delta}
\end{equation}
The circuit satisfies, uniformly in $U\in SU(d)$,
\begin{equation}
F_{\mathrm{ch}}(\Phi_{U,s},T_U)\ge(1-\delta_{d,k,\ell})^2,
\qquad
1-F_{\mathrm{ch}}(\Phi_{U,s},T_U)\le2\delta_{d,k,\ell}.
\label{eq:second-R5-3}
\end{equation}
Consequently, for fixed $d$ and integer sequences $k\to\infty$,
\begin{equation}
\ell=o(k^2)
\quad\Longrightarrow\quad
\inf_{U\in SU(d)}F_{\mathrm{ch}}(\Phi_{U,s},T_U)\longrightarrow1.
\label{eq:second-R5-4}
\end{equation}
More generally, $d^2\ell/k^2\to0$ is sufficient when $d$ also varies.
\end{proposition}

\begin{proof}
Since the first row is integral, the discarded event is
$\beta_1\ge s+1$. Its distance from $\ell/d$ is positive: writing
$k+\ell=ds+r$ with $0\le r\le d-1$ gives
$s+1-\ell/d=(k+d-r)/d\ge(k+1)/d$.
Markov's inequality applied to \eqref{eq:article_first_row_moment}
therefore proves \eqref{eq:second-R5-2} and
\begin{equation}
1-p_s(d,\ell)\le
\min\left\{1,\frac{17d^2\ell}{4(k+1)^2}\right\}
=\delta_{d,k,\ell}.
\label{eq:ssc_ps_explicit_k_bound}
\end{equation}
Thus $p_s\ge1-\delta_{d,k,\ell}$, and
\eqref{eq:ssc_sector_complement_lower_bound} yields
$F_{\mathrm{ch}}\ge(1-\delta_{d,k,\ell})^2$ and
$1-F_{\mathrm{ch}}\le2\delta_{d,k,\ell}-\delta_{d,k,\ell}^2$.
The stated scaling conditions make $\delta_{d,k,\ell}\to0$.
\end{proof}

\begin{proof}[{Proof of the fixed-fidelity output rate in~\eqref{eq:fidelity-main-output-rate}}]
Fix $d\ge2$, $0\le F<1$, and $R>0$. Set
\begin{equation}
 c_{d,F}:=\frac{4(1-\sqrt F)}{17d^2}>0,
 \qquad
 \ell=\lfloor c_{d,F}k^2\rfloor.
 \label{eq:fidelity-quadratic-output-choice}
\end{equation}
For all sufficiently large $k$, we have $\ell\ge1$ and
\begin{equation}
 \delta_{d,k,\ell}
 \le\frac{17d^2\ell}{4(k+1)^2}
 \le1-\sqrt F.
\end{equation}
Proposition~\ref{prop:ssc_high_fidelity_scaling} therefore gives
$F_{\mathrm{ch}}(\Phi_{U,s},T_U)\ge F$ for every $U\in\SU(d)$.
Moreover,
\begin{equation}
 \frac{\ell}{k}\ge c_{d,F}k-\frac1k\longrightarrow\infty,
\end{equation}
so $\ell\ge Rk$ for all sufficiently large $k$. The circuit of
Section~\ref{subsec:schur_sector_complement_protocol} is
deterministic and parallel, with finite-dimensional memory.
Finally, the example $\ell=\lfloor k^{3/2}\rfloor$ follows directly
from~\eqref{eq:second-R5-4}.
\end{proof}

The fixed-$d$ achievable regime also follows directly from earlier
unitary-estimation results. Kahn's parallel covariant estimator
$\widehat U$, using $k$ calls of $U$, has the uniform risk
\cite[Theorem~VI.1]{Kahn2007}
\begin{equation}
\mathbb E_U\!\left[1-
\frac{|\operatorname{Tr}(U^\dagger\widehat U)|^2}{d^2}\right]
=\frac{C_d^{\mathrm{est}}}{k^2}+O_d(k^{-3}).
\label{eq:article_kahn_risk}
\end{equation}
Here the expectation is over its measurement outcomes for fixed $U$;
covariance makes the risk independent of $U$. Store the target input
in memory during estimation and, after obtaining $\widehat U$, apply
$\overline{\widehat U}^{\otimes\ell}$ to that input. With
$x=|\operatorname{Tr}(U^\dagger\widehat U)|^2/d^2\in[0,1]$, the
conditional global channel fidelity is $x^\ell$. The pure target
Choi state makes fidelity linear in the implemented channel, so
\begin{equation}
1-F_{\mathrm{ch}}(U)
=\mathbb E_U(1-x^\ell)
\le\ell\,\mathbb E_U(1-x)
\le\ell\left[\frac{C_d^{\mathrm{est}}}{k^2}+O_d(k^{-3})\right].
\label{eq:article_estimation_replication}
\end{equation}
The inequality follows from
$1-x^\ell=(1-x)(1+x+\cdots+x^{\ell-1})\le\ell(1-x)$.

Fix $d\ge2$ and take $\ell=\lfloor k^{3/2}\rfloor$.
Equation~\eqref{eq:article_estimation_replication} gives Kahn's estimator
a global channel infidelity of $O_d(k^{-1/2})$. At the same output rate,
the coherent circuit achieves a smaller infidelity uniformly in $U$ than
any strategy applying the conjugate estimate $\overline{\widehat U}^{\otimes\ell}$
can achieve on Haar average.
For all sufficiently large $k$,
\begin{equation}
 \begin{aligned}
 \sup_{U\in\SU(d)}\bigl[1-F_{\mathrm{ch}}(\Phi_{U,s},T_U)\bigr]
 &\le 2e^{-\sqrt{k}/(2d^2)}
 &&\text{(coherent circuit)},\\
 \int_{\SU(d)}\mathbb E_U[1-x^\ell]\,dU
 &\ge \frac{c_d}{k^2}
 &&\text{(every estimate-and-apply strategy)}.
 \end{aligned}
\end{equation}
The first bound follows from $1-F_{\mathrm{ch}}\le2(1-p_s)$ and
Eq.~\eqref{eq:article_discarded_exponential}, since
$s+1-\ell/d-2\sqrt{\ell}\ge k/(2d)$ for sufficiently large $k$.
For the second, $x^\ell\le x$ for every estimate, and the optimal
single-gate Haar-averaged estimation infidelity is at least $c_d/k^2$
for some $c_d>0$ depending only on $d$~\cite[Lemma~2]{YoshidaEtAl2026UnitaryEstimation}.
Chiribella and Yang~\cite{ChiribellaYang2016Superreplication} identified
the analogous advantage for replication of $U$ itself.

In Kahn's protocol, all unknown calls remain parallel. The target and probe memories
are finite for each $(d,k,\ell)$. Even if the estimator has
continuous outcomes, averaging the measurement and subsequent
known-unitary operations defines one channel between finite-dimensional
matrix algebras; it has a finite Kraus representation. Thus this
estimate-and-apply construction is admissible in our model and
already supplies every fixed-$d$ sequence $\ell=o(k^2)$.
The constant $C_d^{\mathrm{est}}$ is the risk coefficient of this estimator; no
optimal finite-error or minimax-constant claim is required here.

For the converse, we combine postselected gate simulation
\cite{ChiribellaYangHuang2015} with the clock-state method
\cite{ChiribellaYangYao2013}. The finite bound covers arbitrary
sequences, including those without a fixed power law.

\begin{proposition}[Finite converse and asymptotic scaling]
\label{prop:article_quadratic_converse}
For $d\ge2$, $k\ge1$, and $\ell\ge1$,
\begin{equation}
F_{\mathrm{opt}}(d,k,\ell)
\le\min\left\{1,\sqrt{\frac\pi8}
\frac{d(k+1)}{\sqrt{\ell\lfloor d^2/4\rfloor}}\right\}.
\label{eq:article_finite_clock_converse}
\end{equation}
In particular, the dimension-independent bound
\begin{equation}
F_{\mathrm{opt}}(d,k,\ell)
\le\min\left\{1,\frac{3\sqrt\pi}{4}
\frac{k+1}{\sqrt\ell}\right\}
\label{eq:article_uniform_clock_converse}
\end{equation}
implies $F_{\mathrm{opt}}\to0$ whenever $\ell/k^2\to\infty$,
including sequences with varying $d$.
For fixed $d$ and $k\to\infty$,
\begin{equation}
F_{\mathrm{opt}}(d,k,\ell)\longrightarrow1
\quad\Longleftrightarrow\quad \ell=o(k^2),
\label{eq:article_optimal_little_o}
\end{equation}
and, if $\ell/k^2\to c\in(0,\infty)$, then
\begin{equation}
\limsup F_{\mathrm{opt}}(d,k,\ell)
\le2\Phi\!\left(\frac{d}{2\sqrt{c\lfloor d^2/4\rfloor}}\right)-1<1,
\label{eq:article_critical_gap}
\end{equation}
where $\Phi$ is the standard normal distribution function.
\end{proposition}

Together with the uniform construction in Eq.~\eqref{eq:second-R5-4}, these bounds prove Result~\ref{res:fidelity-query-rate}. If $\ell/k^2$ does not tend to zero, it has a subsequence tending to a positive constant or to infinity. In the first case Eq.~\eqref{eq:article_critical_gap} bounds the fidelity away from one. In the second, Eq.~\eqref{eq:article_uniform_clock_converse} makes it tend to zero.

Appendix~\ref{subsec:article_clock_converse} proves the bound by
postselected gate simulation: opposite query and target phases
restrict each Kraus output to at most $k+1$ consecutive binomial
energy values. Choosing the two eigenspaces of the clock subgroup
with dimensions $\lfloor d/2\rfloor$ and $\lceil d/2\rceil$
gives the constants above. Equation~\eqref{eq:article_critical_gap} bounds the
critical fidelity; it does not evaluate it. For growing dimension,
$d^2\ell/k^2\to0$ remains only sufficient. The finite-parameter
exact threshold remains~\eqref{eq:second-R4-5}.


At quadratic scaling $\ell=\lfloor ck^2\rfloor$, Proposition~\ref{prop:article_quadratic_converse} supplies an upper bound on the optimal fidelity. For qubits we can also evaluate the limiting fidelity of the explicit complementary and wrapped constructions.

\begin{proposition}[Critical-scaling limit of the qubit wrapped construction]
\label{prop:critical-scaling-limit}
Let $d=2$, $c>0$, and $\ell=\lfloor ck^2\rfloor$. Then
\begin{equation}
 \lim_{k\to\infty}\Fwrap(2,k,\lfloor ck^2\rfloor)
 =\lim_{k\to\infty}p_{\lfloor(k+\ell)/2\rfloor}(2,\lfloor ck^2\rfloor)^2
 =\left[\operatorname{erf}\!\left(\frac1{\sqrt{2c}}\right)
 -\sqrt{\frac2{\pi c}}\,e^{-1/(2c)}\right]^2.
 \label{eq:qubit-critical-wrapped-limit}
\end{equation}
The completed complementary circuit has the same limit, since its replacement contribution vanishes as $\ell\to\infty$.
\end{proposition}

\begin{proof}
For $d=2$, write $\beta=(\ell/2+J,\ell/2-J)$, so that
$m_\beta=2J+1$ and
$f^\beta=(2J+1)\binom{\ell}{\ell/2-J}/(\ell/2+J+1)$.
Under $J=y\sqrt{\ell/2}$, the local De Moivre--Laplace estimate gives the limiting Schur--Weyl density
$\rho(y)=4y^2e^{-y^2}/\sqrt\pi$ on $[0,\infty)$.
The retained condition $\beta_1\le\lfloor(k+\ell)/2\rfloor$ becomes
$y\le1/\sqrt{2c}+o(1)$. Integrating this density gives
$\operatorname{erf}(1/\sqrt{2c})-\sqrt{2/(\pi c)}e^{-1/(2c)}$.
Equation~\eqref{eq:fwrap-vs-ps} expresses the difference between
the square root of the wrapped score and the retained weight as the
contribution of a single boundary sector. This contribution is bounded
by its Schur--Weyl mass, which is $O(\ell^{-1/2})$ and therefore
vanishes in the limit. The squared quantities consequently have the
same limit, proving~\eqref{eq:qubit-critical-wrapped-limit}.
\end{proof}

\subsection{Parallel backward evolution of real Hamiltonians}
\label{subsec:app-time-reversal}

Suppose that the unknown Hamiltonian is real in the computational basis, $H=\overline H$. Then its forward evolution $U(t)=e^{-iHt}$ obeys
\begin{equation}
 \overline{U(t)}=\exp(+iHt)=U(t)^\dagger=U(-t).
 \label{eq:real-hamiltonian-inversion}
\end{equation}
Thus a universal conjugation circuit provides a parallel implementation of backward evolution for this restricted family. No Hamiltonian tomography is required. An overall phase can be removed from $U(t)$ to obtain an $\SU(d)$ representative, without changing the channel. The assumption used here is specifically reality in the chosen basis; we do not identify it with every possible physical time-reversal symmetry.

\begin{corollary}[Multi-probe backward evolution and observable error bounds]
\label{cor:real-hamiltonian-time-reversal}
Let $H=\overline H$ be an unknown real Hamiltonian on $\C^d$ with $d\ge2$, and let $U(t)=e^{-iHt}$ be queried $k$ times in parallel.
\begin{enumerate}
\item Fix $t\ne0$ and $0\le\varepsilon<1/d$. A deterministic circuit can
simulate $U(-t)^{\otimes\ell}$ with normalised diamond error at most
$\varepsilon$ for every such $H$ if and only if $k\ge(d-1)\ell$.
At and above this threshold, both the tensor-product antisymmetric
circuit and the complementary-diagram circuit of
Eq.~\eqref{eq:second-R2-11} implement $U(-t)^{\otimes\ell}$ exactly.
\item A universal covariant circuit attaining $\Fopt(d,k,\ell)$ has this same global Choi fidelity for every $U(t)$ in the real-Hamiltonian family. In particular, the certified two-target values above and the wrapped score~\eqref{eq:two-target-universal-wrapped} give achievable guarantees for parallel reversal. This does not assert optimality for the restricted family or for a specified probe state.
\item Put $s=\lfloor(k+\ell)/d\rfloor$ and $Q_s=I_P-\Pi_s$. The complementary circuit acts exactly on $\Pi_s\Hil_P$ and, for any state $\rho$ on $\Hil_P$, satisfies
\begin{equation}
 \frac12\bigl\|\Phi_{U(t),s}(\rho)-U(-t)^{\otimes\ell}\rho U(t)^{\otimes\ell}\bigr\|_1
 \le\sqrt{2p-p^2},\qquad p=\Tr(Q_s\rho).
 \label{eq:state-dependent-reversal-error}
\end{equation}
The same bound holds with an arbitrary reference system, with $p=\Tr[(Q_s\otimes I_R)\rho_{PR}]$. If the full input state (including the reference when present) is block diagonal with respect to the retained and discarded target subspaces, the stronger bound $p$ holds.
For a joint state with $\Tr_R\rho_{PR}=I_P/D$ and any observable $O$ satisfying $\|O\|_\infty\le1$,
\begin{equation}
 \begin{split}
 &\bigl|\Tr\bigl[O(\Phi_{U(t),s}\otimes\operatorname{id}_R)(\rho_{PR})\bigr]
 -\Tr\bigl[O(U(-t)^{\otimes\ell}\otimes I_R)
 \rho_{PR}(U(t)^{\otimes\ell}\otimes I_R)\bigr]\bigr|\\
 &\hspace{25mm}\le2\sqrt{2\delta_{d,k,\ell}}.
 \end{split}
 \label{eq:loschmidt-error-bound}
\end{equation}
The right-hand side vanishes for $\ell=o(k^2)$ at fixed $d$.
\end{enumerate}
\end{corollary}

\begin{proof}
Exact conjugation gives sufficiency by Eq.~\eqref{eq:real-hamiltonian-inversion}.
For necessity, take $H=-t^{-1}\operatorname{diag}(\theta_1,\ldots,\theta_d)$.
Then $U(t)=\operatorname{diag}(e^{i\theta_1},\ldots,e^{i\theta_d})$ ranges over
the diagonal unitaries used in the proof of Eq.~\eqref{eq:diamond-phase-error-bound}.
If $k<(d-1)\ell$, that phase test gives normalised diamond error at least
$1/d$ for some such $H$. The second statement follows from covariance.
To prove the state bound, undo the ideal output unitary and purify the input, including any reference. The retained Kraus operator is $\Pi_s$, so the squared fidelity of the output with the original purification is at least
$|\langle\psi|(\Pi_s\otimes I)|\psi\rangle|^2=(1-p)^2$.
The Fuchs--van de Graaf inequality and contractivity under discarding the purifying register~\cite{Watrous2018} give~\eqref{eq:state-dependent-reversal-error}. For a block-diagonal input only the discarded block, of trace $p$, is replaced; the trace distance is consequently at most $p$.
If the target marginal is maximally mixed, then $p=1-p_s(d,\ell)\le\delta_{d,k,\ell}$. Applying the reference-system version of the state bound and $|\Tr(OX)|\le\|O\|_\infty\|X\|_1$ proves~\eqref{eq:loschmidt-error-bound}.
\end{proof}

\subsection{Approximating unitary conjugation in the diamond norm}
\label{subsec:diamond-norm-approximation}

We prove Result~\ref{thm:diamond-error-gap} and give its finite-error
and query-rate consequences. Throughout, errors use the normalisation
$\varepsilon_{\mathrm{ch}}=\tfrac12\|\mathcal C_U-\mathcal T_U\|_\diamond$
from~\eqref{eq:diamond-channel-error}, and circuits are deterministic
and parallel, with arbitrary finite-dimensional memory.

\subsubsection{Covariant averaging and the optimal error}
We first justify the equality of the average and worst-case optima
in~\eqref{eq:diamond-optimal-error}. Given an encoder--decoder circuit,
keep its encoder and replace its decoder by the channel
\begin{equation}
 \widetilde{\mathcal D}
 :=\int_{\SU(d)}\mathcal T_V^{-1}\circ\mathcal D
 \circ(\mathcal V^{\otimes k}\otimes\operatorname{id}_M)\,dV,
 \qquad \mathcal V(\rho)=V\rho V^\dagger.
 \label{eq:diamond-averaged-decoder}
\end{equation}
Each integrand acts on the same finite-dimensional registers, so
$\widetilde{\mathcal D}$ has a finite Kraus representation and requires
no additional queries or memory. Haar invariance and
$\mathcal T_{VU}=\mathcal T_V\circ\mathcal T_U$ give
\begin{equation}
 \widetilde{\mathcal C}_U
 =\int_{\SU(d)}\mathcal T_V^{-1}\circ\mathcal C_{VU}\,dV
 =\mathcal T_U\circ\widetilde{\mathcal C}_{I_d}.
 \label{eq:diamond-left-covariance}
\end{equation}
Thus the new error is independent of $U$. Convexity and unitary
invariance of the diamond norm imply, for every $U$,
\begin{equation}
 \begin{aligned}
 \varepsilon_{\mathrm{ch}}(\widetilde{\mathcal C}_U,\mathcal T_U)
 &\le\int_{\SU(d)}\frac12
 \|\mathcal T_V^{-1}\circ\mathcal C_{VU}-\mathcal T_U\|_\diamond\,dV\\
 &=\int_{\SU(d)}\varepsilon_{\mathrm{ch}}
                  (\mathcal C_{VU},\mathcal T_{VU})\,dV
 =\varepsilon(\mathcal E,\mathcal D).
 \end{aligned}
 \label{eq:diamond-twirl-error-bound}
\end{equation}
Since every circuit also satisfies
$\varepsilon(\mathcal E,\mathcal D)\le
\varepsilon_{\mathrm{wc}}(\mathcal E,\mathcal D)$, the two infima agree.
The feasible combs in~\eqref{eq:primal-full} form a compact set, and
both error objectives are continuous on it; every feasible comb has
a finite-memory realisation. Hence both infima are attained, proving
\eqref{eq:diamond-optimal-error}. Averaging a minimiser gives a circuit
whose error is $\varepsilon_{\mathrm{opt}}(d,k,\ell)$ for every $U$.

\subsubsection{Phase-counting bound and proof of the query threshold}
The following stronger inequality implies Result~\ref{thm:diamond-error-gap}:
\begin{equation}
 \varepsilon_{\mathrm{opt}}(d,k,\ell)
 \ge 1-\frac{r_{d,k,\ell}}{d},
 \qquad
 r_{d,k,\ell}:=\min\!\left\{d,1+\left\lfloor\frac{k}{\ell}\right\rfloor\right\}.
 \label{eq:diamond-phase-error-bound}
\end{equation}

\begin{proof}[Proof of~\eqref{eq:diamond-phase-error-bound} and Result~\ref{thm:diamond-error-gap}]
We extend the diagonal-phase argument of
Ref.~\cite[Sec.~V]{QuintinoEtAl2019} to approximate multi-output
conjugation. Global phases do not affect the query or target channels,
so the circuit and its error can also be evaluated on $\U(d)$.
Restrict to $U_{\boldsymbol\theta}=\operatorname{diag}
(e^{i\theta_1},\ldots,e^{i\theta_d})$, with independent uniform phases
$\theta_j\in[0,2\pi)$, and test the input
\begin{equation}
 |\chi_\ell\rangle=\frac1{\sqrt d}\sum_{j=1}^d|j\rangle^{\otimes\ell},
 \qquad
 |\phi_{\boldsymbol\theta}\rangle
 :=T_{U_{\boldsymbol\theta}}|\chi_\ell\rangle
 =\frac1{\sqrt d}\sum_{j=1}^d
 e^{-i\ell\theta_j}|j\rangle^{\otimes\ell}.
 \label{eq:diamond-phase-test-input}
\end{equation}
For any admissible circuit, purify its encoder and decoder and retain
all environment registers in $Z$. Its final pure state has the form
\begin{equation}
 \begin{aligned}
 |\Psi_{\boldsymbol\theta}\rangle_{FZ}
 &=\sum_{\mathbf n\in\mathcal N_k}
 e^{i\mathbf n\cdot\boldsymbol\theta}|v_{\mathbf n}\rangle,
 &\sum_{\mathbf n\in\mathcal N_k}\|v_{\mathbf n}\|^2&=1,\\
 \mathcal N_m&:=\left\{\mathbf n\in\mathbb Z_{\ge0}^d:
                  \sum_j n_j=m\right\}.
 \end{aligned}
 \label{eq:diamond-phase-query-expansion}
\end{equation}
Indeed, each term of $U_{\boldsymbol\theta}^{\otimes k}$ has a
frequency in $\mathcal N_k$. The coefficients are independent of
the phases, and integrating $\|\Psi_{\boldsymbol\theta}\|^2=1$
over $d\nu(\boldsymbol\theta)=\prod_jd\theta_j/(2\pi)$ gives the
displayed normalisation by Fourier orthogonality. This purification
includes the memory and all discarded systems.

Put $|w_{\mathbf n,j}\rangle
=(\langle j|^{\otimes\ell}\otimes I_Z)|v_{\mathbf n}\rangle$ and
$\rho_{\boldsymbol\theta}=\Tr_Z|\Psi_{\boldsymbol\theta}\rangle
\langle\Psi_{\boldsymbol\theta}|$. Grouping equal Fourier frequencies
$\mathbf t=\mathbf n+\ell\mathbf e_j$ gives
\begin{equation}
 \begin{aligned}
 \int\langle\phi_{\boldsymbol\theta}|\rho_{\boldsymbol\theta}
 |\phi_{\boldsymbol\theta}\rangle\,d\nu(\boldsymbol\theta)
 &=\frac1d\sum_{\mathbf t\in\mathcal N_{k+\ell}}
 \left\|\sum_{j:\,t_j\ge\ell}
 |w_{\mathbf t-\ell\mathbf e_j,j}\rangle\right\|^2\\
 &\le\frac{r_{d,k,\ell}}d
 \sum_{\mathbf n\in\mathcal N_k}\sum_{j=1}^d
 \|w_{\mathbf n,j}\|^2
 \le\frac{r_{d,k,\ell}}d.
 \end{aligned}
 \label{eq:diamond-phase-test-fidelity}
\end{equation}
Here $\mathbf e_j$ is the $j$th coordinate vector. For fixed
$\mathbf t$, a contributing index requires $t_j\ge\ell$.
Since $\sum_jt_j=k+\ell$, there are at most
$\min\{d,\lfloor(k+\ell)/\ell\rfloor\}=r_{d,k,\ell}$ such indices.
Cauchy--Schwarz therefore gives the first inequality. The second
uses orthogonality of the vectors $|j\rangle^{\otimes\ell}$ and
the normalisation in~\eqref{eq:diamond-phase-query-expansion}.

Write $e(U)=\varepsilon_{\mathrm{ch}}(\mathcal C_U,\mathcal T_U)$.
Testing the projector onto the ideal output gives
\begin{equation}
 e(U_{\boldsymbol\theta})
 \ge1-\langle\phi_{\boldsymbol\theta}|\rho_{\boldsymbol\theta}
 |\phi_{\boldsymbol\theta}\rangle.
\end{equation}
Thus $\int e(U_{\boldsymbol\theta})\,d\nu(\boldsymbol\theta)
\ge1-r_{d,k,\ell}/d$, already proving the worst-case lower bound.
To obtain the Haar-averaged bound directly, fix $V\in\U(d)$ and
apply the same test to
$\mathcal C^{(V)}_U=\mathcal T_V^{-1}\circ\mathcal C_{VU}$.
This is an admissible circuit with the same queries: append the
known $V$ to each query and apply $\mathcal T_V^{-1}$ at the output.
Its error at $U$ is $e(VU)$, so Haar averaging over $V$ yields
\begin{equation}
 \int_{\SU(d)}e(U)\,dU
 =\int_{\U(d)}\!dV\int
 e(VU_{\boldsymbol\theta})\,d\nu(\boldsymbol\theta)
 \ge1-\frac{r_{d,k,\ell}}d.
 \label{eq:diamond-phase-haar-error}
\end{equation}
Haar invariance makes the $V$-average independent of
$U_{\boldsymbol\theta}$, and global-phase invariance makes the
$\U(d)$ and $\SU(d)$ averages equal. Minimising over circuits proves
\eqref{eq:diamond-phase-error-bound} for both error criteria.

If $k<(d-1)\ell$, then $r_{d,k,\ell}\le d-1$, giving
\begin{equation}
 k<(d-1)\ell
 \quad\Longrightarrow\quad
 \varepsilon_{\mathrm{opt}}(d,k,\ell)\ge\frac1d.
 \label{eq:diamond-error-gap}
\end{equation}
Hence an error tolerance $\varepsilon<1/d$ requires
$k\ge(d-1)\ell$. For sufficiency, run $\ell$ exact
single-output conjugators in parallel, ignoring any surplus calls.
This achieves zero error and completes the proof of Result~\ref{thm:diamond-error-gap}.
\end{proof}

\begin{corollary}[{Diamond error at superlinear output rates}]
\label{cor:diamond-superlinear-outputs}
For every $d\ge2$ and $k,\ell\ge1$, the optimal worst-case normalised diamond error satisfies
\begin{equation}
 \varepsilon_{\mathrm{opt}}(d,k,\ell)
 \ge 1-\frac{1}{1+\lfloor\ell/(k+1)\rfloor}.
 \label{eq:diamond-separated-weights}
\end{equation}
In particular, $\varepsilon_{\mathrm{opt}}(d,k,\ell)\to1$ whenever $\ell/k\to\infty$.
\end{corollary}

\begin{proof}
Choose two computational basis states $|0\rangle,|1\rangle$ and, up to a
global phase, take $U_\theta$ to multiply $|1\rangle$ by $e^{i\theta}$ and fix
its orthogonal complement. Let $m=1+\lfloor\ell/(k+1)\rfloor$. For each
$0\le j<m$, choose a binary string $x_j$ of length $\ell$ with $w_j=j(k+1)$ ones.
On the input $m^{-1/2}\sum_j|x_j\rangle$, the ideal output is
$|\phi_\theta\rangle=m^{-1/2}\sum_j e^{-iw_j\theta}|x_j\rangle$.

By Eq.~\eqref{eq:diamond-phase-query-expansion}, each matrix element of the
simulated output $\rho_\theta$ has Fourier frequencies between $-k$ and $k$.
For $i\ne j$, $|w_i-w_j|>k$, so the off-diagonal contributions to the fidelity
vanish when averaged over uniform $\theta\in[0,2\pi)$. Thus
\begin{equation}
 \mathbb E_\theta\langle\phi_\theta|\rho_\theta|\phi_\theta\rangle
 =\frac{1}{m}\,\mathbb E_\theta\sum_{j=0}^{m-1}\langle x_j|\rho_\theta|x_j\rangle
 \le\frac{1}{m}.
\end{equation}
For some $\theta$ the fidelity is therefore at most $1/m$.
Testing the projector onto $|\phi_\theta\rangle$ gives normalised diamond
error at least $1-1/m$.
\end{proof}
Sekatski et al.~\cite[Corollary~2.2]{SekatskiEtAl2025Cloning}
ruled out deterministic superlinear unitary cloning with vanishing
error under their worst-input (diamond-fidelity) criterion.
For qubits, this obstruction also applies to conjugation, since
$\overline U=\sigma_y U\sigma_y$ for $U\in\SU(2)$ and fixed unitary
pre- and post-processing preserves the error.
Equation~\eqref{eq:diamond-separated-weights} shows that, for
deterministic parallel conjugation in every dimension $d\ge2$,
the optimal worst-case normalised diamond error tends to one
whenever $\ell/k\to\infty$.

\subsubsection{Sharp threshold and output rate}

The strict condition $\varepsilon<1/d$ is essential
to the inference from~\eqref{eq:diamond-error-gap}; the argument
does not determine whether fewer queries suffice at the endpoint
$\varepsilon=1/d$.

For $0\le\varepsilon<1$, define the largest achievable output number
and its upper asymptotic rate by
\begin{align}
 \ell_\diamond(d,k,\varepsilon)
 &:=\max\!\left(\{0\}\cup
 \{m\in\mathbb N:\varepsilon_{\mathrm{opt}}(d,k,m)
                      \le\varepsilon\}\right),
 \label{eq:diamond-query-output-count}\\
 \ell_\diamond^*(d,\varepsilon)
 &:=\limsup_{k\to\infty}\frac{\ell_\diamond(d,k,\varepsilon)}{k}.
 \label{eq:diamond-query-asymptotic-rate}
\end{align}
The first maximum is finite: testing a maximally entangled input
and projecting onto the target Choi state gives
$\varepsilon_{\mathrm{opt}}(d,k,m)\ge1-F_{\mathrm{opt}}(d,k,m)$,
while Proposition~\ref{prop:article_quadratic_converse} implies
$F_{\mathrm{opt}}(d,k,m)\to0$ as $m\to\infty$ at fixed $d,k$.
The limsup does not assume convergence outside the range below.

\begin{corollary}[Exact output rate at small diamond error]
\label{thm:diamond-small-error-rate}
For every $d\ge2$, $k\ge1$, and $0\le\varepsilon<1/d$,
\begin{equation}
 \ell_\diamond(d,k,\varepsilon)
 =\left\lfloor\frac{k}{d-1}\right\rfloor,
 \qquad
 \ell_\diamond^*(d,\varepsilon)=\frac1{d-1}.
 \label{eq:diamond-small-error-rate}
\end{equation}
In this range, the ordinary limit in $k$ exists.
\end{corollary}
\begin{proof}
Result~\ref{thm:diamond-error-gap} bounds the output number by
$\lfloor k/(d-1)\rfloor$, and exact conjugation attains this number.
Dividing by $k$ and taking $k\to\infty$ proves the rate formula.
\end{proof}

\subsubsection{Exponential query cost for qubit registers}
For any tolerance $0\le\varepsilon<1$, a circuit whose worst-case
or Haar-averaged error is at most $\varepsilon$ must satisfy
$r_{d,k,\ell}\ge d(1-\varepsilon)$ by
\eqref{eq:diamond-phase-error-bound}. Since $r_{d,k,\ell}$ is an
integer and is at most $1+\lfloor k/\ell\rfloor$, this gives
\begin{equation}
 k\ge\ell\bigl(\lceil d(1-\varepsilon)\rceil-1\bigr).
 \label{eq:diamond-finite-error-query-bound}
\end{equation}
For an $n$-qubit unitary, $d=2^n$, and hence
\begin{equation}
 k\ge\ell\bigl(\lceil(1-\varepsilon)2^n\rceil-1\bigr)
 \ge\ell\bigl((1-\varepsilon)2^n-1\bigr).
 \label{eq:diamond-qubit-query-bound}
\end{equation}
Thus every fixed tolerance $\varepsilon<1$, independent of $n$,
requires $k=\Omega(\ell 2^n)$ as $n\to\infty$.
When $\varepsilon<2^{-n}$, the ceiling in
\eqref{eq:diamond-qubit-query-bound} equals $2^n$, recovering the
sharp threshold $k\ge\ell(2^n-1)$ of Result~\ref{thm:diamond-error-gap}.

\subsubsection{Stabilized fidelity and worst-case inputs}
For completeness, we give the fidelity counterpart of the diamond
bound. Put $\Lambda_U=\mathcal T_U^{-1}\circ\mathcal C_U$.
With the squared-fidelity convention, the stabilized
fidelity~\cite[Sec.~IV.C]{GilchristLangfordNielsen2005} is
\begin{equation}
 F_{\mathrm{stab}}(\mathcal C_U,T_U)
 :=\min_{\substack{|\Psi\rangle\in\Hil_P\otimes\Hil_R\\
                   \langle\Psi|\Psi\rangle=1}}
 \langle\Psi|
 (\Lambda_U\otimes\operatorname{id}_R)
 (|\Psi\rangle\langle\Psi|)
 |\Psi\rangle,
 \qquad \dim\Hil_R=D.
 \label{eq:stabilized-channel-fidelity}
\end{equation}
For each pure joint input the ideal output is pure, so the
projector test and the trace-distance--fidelity
inequality~\cite{Watrous2018} give $1-f\le t\le\sqrt{1-f}$,
where $f$ is the output fidelity and $t$ the output trace distance.
Optimising over inputs yields the dimension-independent bounds
\begin{equation}
 1-F_{\mathrm{stab}}(\mathcal C_U,T_U)
 \le\varepsilon_{\mathrm{ch}}(\mathcal C_U,\mathcal T_U)
 \le\sqrt{1-F_{\mathrm{stab}}(\mathcal C_U,T_U)}.
 \label{eq:stabilized-diamond-bounds}
\end{equation}
Thus stabilized fidelity tending to one is equivalent to diamond
error tending to zero, even as $D=d^\ell$ grows.

The phase-counting proof gives a sharper query threshold directly.
The minimum in~\eqref{eq:stabilized-channel-fidelity} includes the
test state $|\chi_\ell\rangle$ of~\eqref{eq:diamond-phase-test-input}
with an uncorrelated reference. Hence, for every admissible circuit,
\eqref{eq:diamond-phase-test-fidelity} implies
\begin{equation}
 \min_{U\in\SU(d)}F_{\mathrm{stab}}(\mathcal C_U,T_U)
 \le\int\langle\phi_{\boldsymbol\theta}|\rho_{\boldsymbol\theta}
 |\phi_{\boldsymbol\theta}\rangle\,d\nu(\boldsymbol\theta)
 \le\frac{r_{d,k,\ell}}d.
 \label{eq:stabilized-fidelity-phase-bound}
\end{equation}
Global phases leave both channels unchanged, so the diagonal
unitaries used in this test may be taken in $\SU(d)$.
If $k<(d-1)\ell$, the last bound is at most $1-1/d$.
Requiring stabilized fidelity strictly greater than $1-1/d$
uniformly in $U$ therefore forces $k\ge(d-1)\ell$; exact
conjugation attains this threshold with fidelity one.

For the averaged circuit in Eq.~\eqref{eq:diamond-left-covariance}, the overlap in Eq.~\eqref{eq:stabilized-channel-fidelity} is the Haar average of the original overlaps for the same joint input. Its minimum over inputs is at least the average of the minima. Applying Eq.~\eqref{eq:stabilized-fidelity-phase-bound} to the averaged circuit gives
\begin{equation}
 \int_{\SU(d)} F_{\mathrm{stab}}(\mathcal C_U,T_U)\,dU
 \le \min_{V\in\SU(d)} F_{\mathrm{stab}}(\widetilde{\mathcal C}_V,T_V)
 \le \frac{r_{d,k,\ell}}{d}.
\end{equation}

\section{One-query cloning and its relation to conjugation}
\label{sec:unitary-cloning}

For unitary cloning, let \(F_{\mathrm{cl}}(d,k,\ell)\) denote the
optimal Haar-averaged global channel fidelity for the target
\(U^{\otimes\ell}\), using \(k\) parallel queries to
\(U\in SU(d)\) and the same encoder, decoder, and finite quantum
memory as for conjugation. This fidelity includes entangled inputs.
We consider \(k=1\), for which the transposed query Choi operator
and target carry \(V_U=\overline U\otimes U^{\otimes\ell}\).
Bisio et al.~\cite[Proposition~5]{Bisio2014Processing} supply the
general allocation and its deterministic realisation. We derive its
one-query constraints from physical comb normalisation and express
them in reciprocal scalar variables. Appendix~\ref{app:cloning-details}
recovers an optimal allocation from these variables.

\subsection{An exact scalar characterisation}

In the target decomposition, let \(\beta\vdash_d\ell\) label a
Young diagram with at most \(d\) rows. Its representation dimension
and multiplicity are \(m_\beta\) and \(f^\beta\), respectively.
Pad \(\beta\) with zeros to a \(d\)-tuple. Coupling its unitary
representation to the dual defining representation is multiplicity
free, with neighbouring highest weights
\begin{equation}
\begin{aligned}
\mathcal U_\beta\otimes\overline{\C^d}
&\simeq\bigoplus_{\mu\in\mathcal R_d(\beta)}\mathcal U_\mu,\\
\mathcal R_d(\beta)
&=\{\beta-e_i:\ i=d\ \text{or}\ \beta_i>\beta_{i+1}\}.
\end{aligned}
\label{eq:cloning-neighbours}
\end{equation}
Here \(e_i\) is the \(i\)-th coordinate vector. Subtraction from
the last coordinate is always allowed and can produce \(-1\).
Such signed weights are retained: they label valid irreducible
representations, although they are not Young diagrams. Their dimensions
are given by Weyl's formula,
\begin{equation}
m_\mu=\prod_{1\le i<j\le d}
\frac{\mu_i-\mu_j+j-i}{j-i}.
\label{eq:cloning-weyl-dimension}
\end{equation}
Write \(\mathcal M_{d,\ell}=\bigcup_{\beta\vdash_d\ell}
\mathcal R_d(\beta)\). All its weights have sum \(\ell-1\), so
distinct weights cannot become equivalent upon restriction to
\(SU(d)\) through a common determinant shift.

\begin{theorem}[One-query cloning]
\label{thm:one-query-cloning}
For \(d\ge2\) and \(\ell\ge1\),
\begin{equation}
\begin{aligned}
F_{\mathrm{cl}}(d,1,\ell)
&=d^{1-2\ell}\min_{t_\beta>0}
\sum_{\beta\vdash_d\ell}\frac{m_\beta(f^\beta)^2}{t_\beta},\\
\text{subject to}\quad
&\sum_{\beta:\,\mu\in\mathcal R_d(\beta)}t_\beta\le m_\mu
\quad(\mu\in\mathcal M_{d,\ell}).
\end{aligned}
\label{eq:cloning-convex-program}
\end{equation}
The minimum is attained at a unique vector \(t\), and a deterministic
one-query circuit attains the resulting fidelity.
\end{theorem}

Each target diagram contributes one variable and each mixed sector
one linear constraint. The \(f^\beta\) target multiplicity amplitudes
add coherently, producing \((f^\beta)^2\); shared mixed sectors also
couple distinct target diagrams. Appendix~\ref{app:cloning-scalar}
derives the programme from both physical comb normalisations and
constructs a deterministic circuit for every feasible allocation.

As consistency checks, the programme gives
\(F_{\mathrm{cl}}(d,1,1)=1\) and recovers the known two-output
fidelity \(F_{\mathrm{cl}}(d,1,2)=(d+\sqrt{d^2-1})/d^3\)
\cite{Chiribella2008UnitaryCloning}. The latter follows from the
single effective constraint shared by the symmetric and antisymmetric
target sectors.

For qubits, the mixed representations form a path of neighbouring
spins. When \(\ell\) is odd, the unique scalar minimiser assigns
half the representation dimension to each target variable. This
gives a closed expression for every odd output number.

\begin{theorem}[Odd qubit outputs]
\label{thm:cloning-odd-qubits}
For every odd \(\ell\ge1\),
\begin{equation}
F_{\mathrm{cl}}(2,1,\ell)
=\frac{4\operatorname{Cat}_{\ell}}{4^\ell},
\qquad
\operatorname{Cat}_{\ell}=\frac1{\ell+1}\binom{2\ell}{\ell}.
\label{eq:cloning-odd-qubit-fidelity}
\end{equation}
\end{theorem}

Thus \(F_{\mathrm{cl}}(2,1,3)=5/16\). For even output numbers the
path has a different endpoint constraint, and the same Catalan
formula does not apply: already
\(F_{\mathrm{cl}}(2,1,2)=(2+\sqrt3)/8\).
Appendices~\ref{subsec:cloning-two-three} and
\ref{subsec:cloning-qubit-parity} give the proofs, the exact
even-qubit programme, and further evaluations for three general
outputs and four qubit outputs.

For every even number of outputs, all adjacent spin constraints
are tight at the optimum. This leaves a single variable to determine
the optimal fidelity.

\begin{theorem}[{Even qubit outputs}]
\label{thm:cloning-even-qubits}
For every even output number $\ell=2n$ ($n\ge1$), let $m_j=2j+1$ and $f_j=\binom{2n}{n-j}-\binom{2n}{n-j-1}$ ($0\le j\le n$).
\begin{enumerate}
\item \emph{(Exact one-variable formula)} For $x\in(0,2)$, the alternating assignment
\begin{equation}
 t_j(x)=2\left\lfloor\frac{j+1}{2}\right\rfloor+(-1)^jx
 \qquad(0\le j\le n)
 \label{eq:even-cloning-chain-param}
\end{equation}
satisfies $t_j(x)>0$, saturates all $n$ adjacent spin constraints $t_j(x)+t_{j+1}(x)=2j+2$ ($0\le j<n$), and strictly satisfies the upper endpoint bound $t_n(x)<2n+2$.

The unique minimiser of the full programme~\eqref{eq:cloning-even-qubits}
is $t(x_n^*)$, where $x_n^*$ minimises the strictly convex function $\psi_n$ below. Thus
\begin{equation}
 \psi_n(x)=\sum_{j=0}^n\frac{(2j+1)f_j^2}{t_j(x)},\qquad
 F_{\mathrm{cl}}(2,1,2n)\mathrel{=} \frac{2}{4^{2n}}\min_{\,0<x<2}\psi_n(x).
 \label{eq:even-cloning-1d-objective}
\end{equation}
\item \emph{(Exact Legendre derivative identity and strict sub-Catalan bound)} At $x=1/2$, we have $t_j(1/2)=(2j+1)/2=m_j/2$ and $\frac{2}{4^{2n}}\psi_n(1/2)=4^{1-2n}\operatorname{Cat}_{2n}$. Moreover, the exact derivative of $\psi_n$ at $x=1/2$ is given by the central binomial identity
\begin{equation}
 -\psi_n'\!\left(\frac12\right)
 =\sum_{j=0}^n(-1)^j\frac{4f_j^2}{2j+1}
 =\frac{4}{2n+1}\binom{2n}{n}>0.
 \label{eq:even-cloning-legendre-slope}
\end{equation}
Consequently, the unique minimiser $x_n^*$ of $\psi_n$ on $(0,2)$ always lies in $(1/2,2)$, and $F_{\mathrm{cl}}(2,1,2n)<4^{1-2n}\operatorname{Cat}_{2n}$ for every $n\ge1$.
For $n\ge2$, the sharper bound $1/2<x_n^*<2/3$ holds.
\item \emph{(Optimality certificate and six-output fidelity)} For every $n\ge1$,
the multipliers of the adjacent constraints at $t(x_n^*)$ satisfy
$\eta_j=\sum_{r=j+1}^n(-1)^{r-j-1}(2r+1)f_r^2/t_r(x_n^*)^2\ge0$
for $0\le j<n$. For six outputs, $x_6:=x_3^*\approx0.5211966626$
is the unique solution in $(1/2,2/3)$ of
\begin{equation}
 25x^6+182x^5-2418x^4+4544x^3+2616x^2+800x-1600=0.
 \label{eq:cloning-six-qubit-sextic}
\end{equation}
The optimal fidelity is
\begin{equation}
 F_{\mathrm{cl}}(2,1,6)=\Fopt(2,1,6)
 =\frac1{2048}\left(\frac{25}{x_6}+\frac{243}{2-x_6}
 +\frac{125}{2+x_6}+\frac{7}{4-x_6}\right)
 \approx0.12884786.
 \label{eq:cloning-six-qubit-fidelity}
\end{equation}
\end{enumerate}
\end{theorem}

Appendix~\ref{subsec:cloning-qubit-parity} proves
Theorem~\ref{thm:cloning-even-qubits} and gives the four-output
quartic solution (Corollary~\ref{cor:cloning-four-qubits}).
By the qubit equivalence in Section~\ref{subsec:cloning-conjugation-relation},
Eq.~\eqref{eq:even-cloning-1d-objective} also gives the optimal conjugation
fidelity $\Fopt(2,1,2n)$ for every $n\ge1$.

At fixed \(d\), estimating \(U\) from one maximally entangled
query and applying the estimate to all target systems becomes
asymptotically optimal in relative fidelity, and
\(F_{\mathrm{cl}}(d,1,\ell)=\Theta_d(\ell^{-(d^2-1)/2})\).
For fixed \(\ell\) and \(d\to\infty\), the leading behaviour is
\(F_{\mathrm{cl}}(d,1,\ell)\sim\ell!d^{2-2\ell}\).
Appendices~\ref{app:cloning-moments} and
\ref{app:cloning-large-dimension} give the moment bounds and proofs.

\subsection{Relation to multi-target conjugation}
\label{subsec:cloning-conjugation-relation}

We return to a general number \(k\) of parallel queries. For qubits,
\(\overline U=\sigma_yU\sigma_y\), where \(\sigma_y\) is the
Pauli matrix. Consequently,
\begin{equation}
\Fopt(2,k,\ell)=F_{\mathrm{cl}}(2,k,\ell)
\qquad(k,\ell\ge1).
\label{eq:qubit-cloning-conjugation}
\end{equation}
Indeed, conjugating the input and output of a cloning circuit by
\(\sigma_y^{\otimes\ell}\) changes its target to
\(\overline U^{\otimes\ell}\) and preserves channel fidelity.
The transformation is its own inverse and leaves the query layer
unchanged. The one-query qubit results above therefore also give
exact conjugation fidelities.

For \(d\ge2\), the established antisymmetric encoder and decoder
implement \(\overline U\) exactly from \(d-1\) calls to \(U\),
without quantum memory~\cite{MiyazakiSoedaMurao2019}. Thus, for
\(k\ge d-1\) and \(\ell\ge1\),
\begin{equation}
\Fopt(d,k,\ell)\ge
F_{\mathrm{cl}}\!\left(d,\left\lfloor\frac{k}{d-1}\right\rfloor,\ell\right).
\label{eq:conjugation-from-cloning}
\end{equation}
To prove the bound, apply the exact circuit to disjoint groups of
\(d-1\) queries and insert the resulting calls to \(\overline U\)
into an optimal cloning circuit. All encoding operations precede
the original query layer and all decoding operations follow it,
so the composite circuit remains parallel. Surplus queries can be
ignored. Since complex conjugation preserves Haar measure, the
cloning fidelity is unchanged. In particular, every one-query
cloning fidelity is attainable for conjugation whenever
\(k\ge d-1\).

The reverse composition gives a useful upper comparison. Supply a
\(k\)-query conjugation circuit with \(k\) exact calls of
\(V=\overline U\), each obtained from \(d-1\) calls of \(U\).
Its target becomes \(\overline V^{\otimes\ell}=U^{\otimes\ell}\).
The same parallel-layer and Haar-invariance arguments give
\begin{equation}
\Fopt(d,k,\ell)\le F_{\mathrm{cl}}(d,(d-1)k,\ell).
\label{eq:cloning-from-conjugation}
\end{equation}
It also transfers upper bounds for cloning to conjugation. The direct
clock bound in Appendix~\ref{subsec:article_clock_converse} avoids
this additional query cost.

\section{Memory requirements for parallel conjugation}
\label{sec:memory-requirements}

The bypass $M$ in Fig.~\ref{fig:parallel-memory-circuit} carries
information from encoder to decoder around the unknown gates.
Write $r=\dim\Hil_M$ for its quantum dimension; $r=1$ removes quantum memory but permits
a classical record when allowed. Without covariance averaging,
we bound fidelity by the dimension available to transmit the target
input and its reference entanglement through the queries and memory,
using the standard Schmidt-number fidelity bound~\cite[Lemma~1]{TerhalHorodecki2000Schmidt}.

\begin{proposition}[Fidelity and memory dimension]
\label{prop:memory-fidelity-bound}
For $d\ge2$ and $k,\ell\ge1$, a deterministic parallel circuit
of the form \eqref{eq:front-encoder-decoder}, with
$r=\dim\Hil_M$, satisfies
\begin{equation}
 F_{\mathrm{ch}}(\mathcal C_U,T_U)
 \le\min\{1,r d^{k-\ell}\}
 \qquad(U\in\SU(d)).
 \label{eq:memory-fidelity-bound}
\end{equation}
The same bound holds for its Haar-averaged fidelity. Consequently,
every implementation attaining the unrestricted optimum obeys
\begin{equation}
 r\ge\left\lceil d^{\ell-k}\Fopt(d,k,\ell)\right\rceil.
 \label{eq:optimal-memory-lower-bound}
\end{equation}
These bounds also hold when an $r$-dimensional quantum memory is
supplemented by a classical record of unrestricted size.
\end{proposition}

\begin{proof}
Let $E_a$ and $D_b$ be Kraus operators of the encoder and decoder.
The implemented channel has Kraus operators
\begin{equation}
 K_{ba}(U)=D_b(U^{\otimes k}\otimes I_M)E_a,
 \qquad \rank K_{ba}(U)\le d^k r,
\end{equation}
because each operator factors through
$\Hil_I\otimes\Hil_M$, of dimension $d^k r$. For any matrix
$K$ and unitary $T_U$, the singular-value inequality and
Cauchy--Schwarz give
\begin{equation}
 |\Tr(T_U^\dagger K)|^2
 \le\bigl(\Tr\sqrt{K^\dagger K}\bigr)^2
 \le\rank(K)\Tr(K^\dagger K).
\end{equation}
Using the fidelity convention in \eqref{eq:second-R1-1} and
$D=d^\ell$, we obtain
\begin{equation}
 \begin{aligned}
 F_{\mathrm{ch}}(\mathcal C_U,T_U)
 &=D^{-2}\sum_{a,b}|\Tr(T_U^\dagger K_{ba}(U))|^2\\
 &\le\frac{d^k r}{D^2}
       \sum_{a,b}\Tr(K_{ba}(U)^\dagger K_{ba}(U))
 =r d^{k-\ell}.
 \end{aligned}
\end{equation}
The last equality uses trace preservation. Fidelity is also at most
one, proving \eqref{eq:memory-fidelity-bound}; averaging and
rearranging give \eqref{eq:optimal-memory-lower-bound}.

If the encoder records a classical outcome $x$, use its instrument
Kraus operators $E_{x,a}$ and the corresponding decoder operators
$D_{x,b}$. Each $K_{x,ba}(U)$ still has rank at most $d^k r$,
and the sum over all outcomes is trace preserving. The same proof
therefore applies, without normalising individual branches. All
quantum systems retained between encoding and decoding count towards
$r$; additional classical records do not. This is the distinction
between quantum memory and classical assistance used in
Ref.~\cite{BisioEtAl2012Memory}.
\end{proof}

\begin{corollary}[Quantum memory is necessary for one-to-three qubit conjugation]
\label{cor:qubit-memory-necessity}
Every optimal circuit for $(d,k,\ell)=(2,1,3)$ requires quantum
memory of dimension at least two, even with unrestricted classical
storage.
\end{corollary}

\begin{proof}
Theorem~\ref{thm:cloning-odd-qubits} and the qubit equivalence
\eqref{eq:qubit-cloning-conjugation} give
\begin{equation}
 \Fopt(2,1,3)=\frac5{16}>\frac14.
\end{equation}
For $r=1$, Proposition~\ref{prop:memory-fidelity-bound} bounds
the fidelity by $2^{1-3}=1/4$. Thus a circuit attaining $5/16$
cannot omit the quantum bypass or replace it by classical storage.
\end{proof}

Thus the memory-free single-target optimum (Section~\ref{subsec:k_to_one_product_recovery}) does not extend to all multi-target tasks. Theorem~\ref{thm:bounded-memory-exact} determines the minimum quantum memory in this example.

\begin{corollary}[Memory growth at fixed dimension and query number]
\label{cor:asymptotic-memory-necessity}
For every fixed $d\ge2$ and $k\ge1$, any sequence of optimal
implementations, with quantum memory dimension $r$ allowed to depend
on $\ell$, satisfies
\begin{equation}
 r=\Omega_d\!\left(
       \frac{d^{\ell-k}}{\ell^{(d^2-1)/2}}\right)
 \qquad(\ell\to\infty),
 \label{eq:asymptotic-memory-lower-bound}
\end{equation}
also with free classical storage. In particular, quantum memory is
necessary for optimality for all sufficiently large $\ell$.
\end{corollary}

\begin{proof}
Use one query to estimate $U$ as in
Appendix~\ref{app:cloning-moments}, store the target input, and
apply the complex conjugate of the estimated gate to every target
system. Complex conjugation preserves the absolute trace overlap,
so the achieved fidelity is the same as in
\eqref{eq:cloning-estimation-fidelity}. Ignoring the remaining
$k-1$ queries gives
\begin{equation}
 \Fopt(d,k,\ell)\ge
 d^{-2\ell}\int_{\SU(d)}|\Tr W|^{2\ell+2}\,dW
 =\Theta_d\!\left(\ell^{-(d^2-1)/2}\right).
\end{equation}
The final estimate is the moment asymptotic proved in
Appendix~\ref{app:cloning-moments},
Eq.~\eqref{eq:cloning-moment-asymptotic}. Substitution into
\eqref{eq:optimal-memory-lower-bound} proves the claim. The
implicit positive constant can depend on $d$ and is independent
of $\ell$.
\end{proof}

At fixed dimension and query number, an achievable fidelity decreases
polynomially with the output number, whereas the bound without quantum
memory decreases exponentially. Memoryless optima remain possible for
one target and, by tensoring exact single-target conjugators, whenever
$k\ge(d-1)\ell$ (Section~\ref{subsec:exact_parallel_threshold}).
The dimension bound does not classify all remaining parameters:
at $(4,2,2)$ it gives only the trivial upper bound one.

Optimising the normalised encoder and decoder under explicit memory constraints sharpens Proposition~\ref{prop:memory-fidelity-bound} to the following exact fidelities.

\begin{theorem}[Exact memory-constrained fidelities]
\label{thm:bounded-memory-exact}
Let $F_r^{\mathrm{quant}}(d,k,\ell)$ denote the maximum Haar-averaged global channel fidelity attainable with an $r$-dimensional quantum memory and unrestricted classical storage. Let $F_{\dim\Hil_M^{\mathrm{total}}=1}(d,k,\ell)$ denote the corresponding maximum for a strictly memoryless circuit, with neither quantum nor classical storage between the encoder and decoder.
\begin{enumerate}
\item For one-to-three qubit conjugation, the exact fidelities are
\begin{equation}
 \begin{aligned}
 F_1^{\mathrm{quant}}(2,1,3)&=\frac16,\\
 F_2^{\mathrm{quant}}(2,1,3)&=\frac3{10},\\
 F_3^{\mathrm{quant}}(2,1,3)&=\frac5{16}=\Fopt(2,1,3).
 \end{aligned}
 \label{eq:exact-r2-213}
\end{equation}
The first two values are attained with three classical outcomes, and the last with two classical outcomes. Thus a qutrit is necessary and sufficient to attain the unrestricted optimum when classical storage is free.
\item For $(d,k,\ell)=(4,2,2)$, one classical bit suffices to attain the unrestricted optimum, whereas strictly memoryless circuits satisfy
\begin{equation}
 \begin{aligned}
 F_{\dim\Hil_M^{\mathrm{total}}=1}(4,2,2)
 &=\frac{41}{256}\\
 &<\frac{49}{304}
 =F_1^{\mathrm{quant}}(4,2,2)=\Fopt(4,2,2).
 \end{aligned}
 \label{eq:exact-memoryless-422}
\end{equation}
\end{enumerate}
\end{theorem}

\begin{proof}
Appendix~\ref{app:bounded-memory-proof} gives the complete constructions and upper bounds. Independent group averaging preserves the memory constraints and reduces the encoder and decoder branches to multiplicity operators.

For one query, we then refine the encoder's classical outcomes until each branch occupies one coupled sector and is pure on its multiplicity space and the quantum memory. Its multiplicity marginal has rank at most $r$. Optimising the conditional decoder gives an exact rank-constrained programme, whose upper bounds and explicit feasible points yield~\eqref{eq:exact-r2-213}. For $(4,2,2)$, a weighted Cauchy--Schwarz inequality bounds every memoryless product comb, including all five coupled sectors, by $41/256$. A two-outcome encoder instrument and its two normalised decoders attain $49/304$, which matches the finite unrestricted certificate in Appendix~\ref{app:exact-numerical-benchmarks}.
\end{proof}

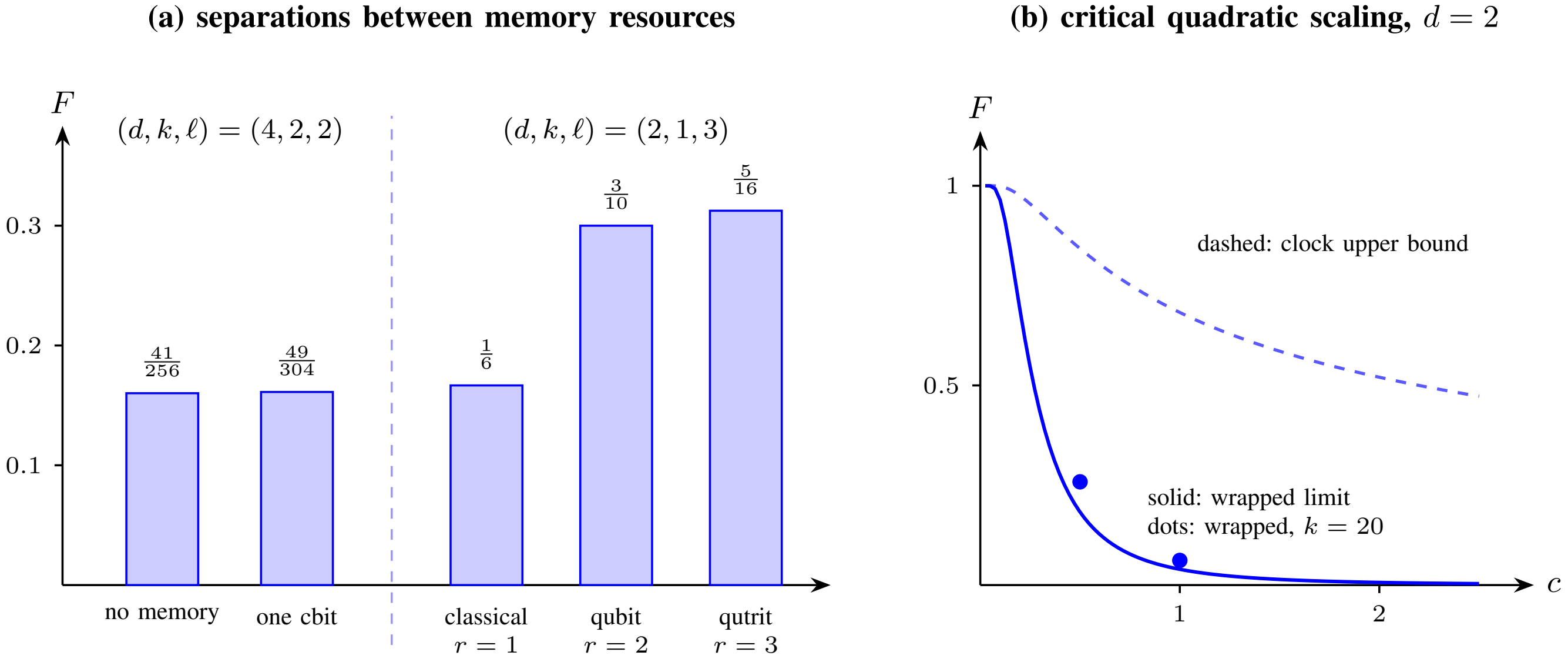
\begin{figure}[!htbp]

\centering
\resizebox{0.98\linewidth}{!}{%
\begin{tikzpicture}[font=\small,line width=.6pt]
\begin{scope}
\node[font=\bfseries\small,anchor=south] at (3.8,5.4) {(a) separations between memory resources};
\draw[-Stealth] (0,0)--(7.7,0);
\draw[-Stealth] (0,0)--(0,4.6) node[above] {$F$};
\draw (0.0000000000,1.2000000000)--(-0.0800000000,1.2000000000) node[left,font=\scriptsize] {$0.1$};
\draw (0.0000000000,2.4000000000)--(-0.0800000000,2.4000000000) node[left,font=\scriptsize] {$0.2$};
\draw (0.0000000000,3.6000000000)--(-0.0800000000,3.6000000000) node[left,font=\scriptsize] {$0.3$};
\fill[blue!20,draw=blue] (0.6400000000,0.0000000000) rectangle (1.3600000000,1.9218750000);
\node[above,font=\scriptsize] at (1.0000000000,1.9618750000) {$\frac{41}{256}$};
\node[below,font=\scriptsize,align=center] at (1.0000000000,-0.1000000000) {no memory};
\fill[blue!20,draw=blue] (1.9900000000,0.0000000000) rectangle (2.7100000000,1.9342105263);
\node[above,font=\scriptsize] at (2.3500000000,1.9742105263) {$\frac{49}{304}$};
\node[below,font=\scriptsize,align=center] at (2.3500000000,-0.1000000000) {one cbit};
\fill[blue!20,draw=blue] (3.8900000000,0.0000000000) rectangle (4.6100000000,2.0000000000);
\node[above,font=\scriptsize] at (4.2500000000,2.0400000000) {$\frac16$};
\node[below,font=\scriptsize,align=center] at (4.2500000000,-0.1000000000) {classical\\$r=1$};
\fill[blue!20,draw=blue] (5.1900000000,0.0000000000) rectangle (5.9100000000,3.6000000000);
\node[above,font=\scriptsize] at (5.5500000000,3.6400000000) {$\frac3{10}$};
\node[below,font=\scriptsize,align=center] at (5.5500000000,-0.1000000000) {qubit\\$r=2$};
\fill[blue!20,draw=blue] (6.4900000000,0.0000000000) rectangle (7.2100000000,3.7500000000);
\node[above,font=\scriptsize] at (6.8500000000,3.7900000000) {$\frac5{16}$};
\node[below,font=\scriptsize,align=center] at (6.8500000000,-0.1000000000) {qutrit\\$r=3$};
\node[font=\footnotesize] at (1.68,4.55) {$(d,k,\ell)=(4,2,2)$};
\node[font=\footnotesize] at (5.55,4.55) {$(d,k,\ell)=(2,1,3)$};
\draw[blue!40,dashed] (3.3,-.6)--(3.3,4.7);
\end{scope}
\begin{scope}[xshift=9.2cm]
\node[font=\bfseries\small,anchor=south] at (2.75,5.4) {(b) critical quadratic scaling, $d=2$};
\draw[-Stealth] (0,0)--(5.55,0) node[right] {$c$};
\draw[-Stealth] (0,0)--(0,4.55) node[above] {$F$};
\draw (0,4)--(-.08,4) node[left,font=\scriptsize] {$1$};
\draw (0,2)--(-.08,2) node[left,font=\scriptsize] {$0.5$};
\draw (2,0)--(2,-.08) node[below,font=\scriptsize] {$1$};
\draw (4,0)--(4,-.08) node[below,font=\scriptsize] {$2$};
\draw[blue!65,dashed,line width=.9pt] (0.0500000000,3.9999999990)--(0.0995000000,3.9999706091)--(0.1490000000,3.9990056724)--(0.1985000000,3.9939900640)--(0.2480000000,3.9819437886)--(0.2975000000,3.9619224036)--(0.3470000000,3.9345572438)--(0.3965000000,3.9011623027)--(0.4460000000,3.8631701851)--(0.4955000000,3.8218774288)--(0.5450000000,3.7783626668)--(0.5945000000,3.7334836503)--(0.6440000000,3.6879041875)--(0.6935000000,3.6421285601)--(0.7430000000,3.5965342300)--(0.7925000000,3.5513997453)--(0.8420000000,3.5069273633)--(0.8915000000,3.4632609015)--(0.9410000000,3.4204996178)--(0.9905000000,3.3787089153)--(1.0400000000,3.3379285652)--(1.0895000000,3.2981790104)--(1.1390000000,3.2594661951)--(1.1885000000,3.2217852656)--(1.2380000000,3.1851234069)--(1.2875000000,3.1494620170)--(1.3370000000,3.1147783743)--(1.3865000000,3.0810469143)--(1.4360000000,3.0482402064)--(1.4855000000,3.0163297000)--(1.5350000000,2.9852862902)--(1.5845000000,2.9550807469)--(1.6340000000,2.9256840352)--(1.6835000000,2.8970675544)--(1.7330000000,2.8692033107)--(1.7825000000,2.8420640420)--(1.8320000000,2.8156233023)--(1.8815000000,2.7898555180)--(1.9310000000,2.7647360195)--(1.9805000000,2.7402410567)--(2.0300000000,2.7163478003)--(2.0795000000,2.6930343337)--(2.1290000000,2.6702796362)--(2.1785000000,2.6480635626)--(2.2280000000,2.6263668167)--(2.2775000000,2.6051709244)--(2.3270000000,2.5844582030)--(2.3765000000,2.5642117314)--(2.4260000000,2.5444153182)--(2.4755000000,2.5250534712)--(2.5250000000,2.5061113669)--(2.5745000000,2.4875748196)--(2.6240000000,2.4694302531)--(2.6735000000,2.4516646719)--(2.7230000000,2.4342656340)--(2.7725000000,2.4172212246)--(2.8220000000,2.4005200307)--(2.8715000000,2.3841511175)--(2.9210000000,2.3681040053)--(2.9705000000,2.3523686471)--(3.0200000000,2.3369354085)--(3.0695000000,2.3217950473)--(3.1190000000,2.3069386949)--(3.1685000000,2.2923578386)--(3.2180000000,2.2780443041)--(3.2675000000,2.2639902400)--(3.3170000000,2.2501881021)--(3.3665000000,2.2366306391)--(3.4160000000,2.2233108789)--(3.4655000000,2.2102221155)--(3.5150000000,2.1973578967)--(3.5645000000,2.1847120125)--(3.6140000000,2.1722784839)--(3.6635000000,2.1600515524)--(3.7130000000,2.1480256702)--(3.7625000000,2.1361954905)--(3.8120000000,2.1245558588)--(3.8615000000,2.1131018041)--(3.9110000000,2.1018285311)--(3.9605000000,2.0907314126)--(4.0100000000,2.0798059817)--(4.0595000000,2.0690479256)--(4.1090000000,2.0584530786)--(4.1585000000,2.0480174160)--(4.2080000000,2.0377370480)--(4.2575000000,2.0276082144)--(4.3070000000,2.0176272790)--(4.3565000000,2.0077907246)--(4.4060000000,1.9980951479)--(4.4555000000,1.9885372554)--(4.5050000000,1.9791138584)--(4.5545000000,1.9698218694)--(4.6040000000,1.9606582975)--(4.6535000000,1.9516202451)--(4.7030000000,1.9427049041)--(4.7525000000,1.9339095523)--(4.8020000000,1.9252315502)--(4.8515000000,1.9166683379)--(4.9010000000,1.9082174322)--(4.9505000000,1.8998764233)--(5.0000000000,1.8916429725);
\draw[blue,line width=1pt] (0.0500000000,3.9999999148)--(0.0995000000,3.9987057600)--(0.1490000000,3.9696100113)--(0.1985000000,3.8578098617)--(0.2480000000,3.6504152832)--(0.2975000000,3.3761710308)--(0.3470000000,3.0716718945)--(0.3965000000,2.7649460257)--(0.4460000000,2.4731051608)--(0.4955000000,2.2048205015)--(0.5450000000,1.9633205506)--(0.5945000000,1.7486859177)--(0.6440000000,1.5593513788)--(0.6935000000,1.3930112855)--(0.7430000000,1.2471337140)--(0.7925000000,1.1192349829)--(0.8420000000,1.0070136158)--(0.8915000000,0.9084047726)--(0.9410000000,0.8215914684)--(0.9905000000,0.7449936666)--(1.0400000000,0.6772472078)--(1.0895000000,0.6171791770)--(1.1390000000,0.5637831988)--(1.1885000000,0.5161963829)--(1.2380000000,0.4736786498)--(1.2875000000,0.4355946281)--(1.3370000000,0.4013980399)--(1.3865000000,0.3706183588)--(1.4360000000,0.3428494778)--(1.4855000000,0.3177401179)--(1.5350000000,0.2949857265)--(1.5845000000,0.2743216376)--(1.6340000000,0.2555172979)--(1.6835000000,0.2383713888)--(1.7330000000,0.2227076999)--(1.7825000000,0.2083716337)--(1.8320000000,0.1952272391)--(1.8815000000,0.1831546892)--(1.9310000000,0.1720481329)--(1.9805000000,0.1618138596)--(2.0300000000,0.1523687297)--(2.0795000000,0.1436388287)--(2.1290000000,0.1355583093)--(2.1785000000,0.1280683958)--(2.2280000000,0.1211165231)--(2.2775000000,0.1146555925)--(2.3270000000,0.1086433265)--(2.3765000000,0.1030417082)--(2.4260000000,0.0978164926)--(2.4755000000,0.0929367814)--(2.5250000000,0.0883746499)--(2.5745000000,0.0841048215)--(2.6240000000,0.0801043809)--(2.6735000000,0.0763525227)--(2.7230000000,0.0728303296)--(2.7725000000,0.0695205765)--(2.8220000000,0.0664075579)--(2.8715000000,0.0634769344)--(2.9210000000,0.0607155967)--(2.9705000000,0.0581115452)--(3.0200000000,0.0556537820)--(3.0695000000,0.0533322158)--(3.1190000000,0.0511375755)--(3.1685000000,0.0490613343)--(3.2180000000,0.0470956413)--(3.2675000000,0.0452332597)--(3.3170000000,0.0434675118)--(3.3665000000,0.0417922295)--(3.4160000000,0.0402017098)--(3.4655000000,0.0386906743)--(3.5150000000,0.0372542330)--(3.5645000000,0.0358878513)--(3.6140000000,0.0345873208)--(3.6635000000,0.0333487316)--(3.7130000000,0.0321684488)--(3.7625000000,0.0310430894)--(3.8120000000,0.0299695030)--(3.8615000000,0.0289447528)--(3.9110000000,0.0279660993)--(3.9605000000,0.0270309850)--(4.0100000000,0.0261370202)--(4.0595000000,0.0252819708)--(4.1090000000,0.0244637462)--(4.1585000000,0.0236803890)--(4.2080000000,0.0229300649)--(4.2575000000,0.0222110541)--(4.3070000000,0.0215217429)--(4.3565000000,0.0208606163)--(4.4060000000,0.0202262506)--(4.4555000000,0.0196173077)--(4.5050000000,0.0190325288)--(4.5545000000,0.0184707290)--(4.6040000000,0.0179307922)--(4.6535000000,0.0174116668)--(4.7030000000,0.0169123612)--(4.7525000000,0.0164319399)--(4.8020000000,0.0159695195)--(4.8515000000,0.0155242662)--(4.9010000000,0.0150953915)--(4.9505000000,0.0146821504)--(5.0000000000,0.0142838377);
\fill[blue] (1.0000000000,1.0342622271) circle(2.2pt);
\fill[blue] (2.0000000000,0.2470806355) circle(2.2pt);
\node[anchor=west,font=\scriptsize] at (2.05,3.4) {dashed: clock upper bound};
\node[anchor=west,font=\scriptsize] at (1.55,.86) {solid: wrapped limit};
\node[anchor=west,font=\scriptsize] at (1.55,.57) {dots: wrapped, $k=20$};
\end{scope}
\end{tikzpicture}}
\caption{\normalfont (a) two examples separating memory resources, with a common fidelity scale. At $(4,2,2)$, one classical bit attains $49/304$, exceeding the memoryless optimum $41/256$. At $(2,1,3)$, free classical records accompany quantum dimensions $r=1,2,3$, giving $1/6$, $3/10$, and $5/16$. (b) the wrapped-protocol limit~\eqref{eq:qubit-critical-wrapped-limit} and the clock upper bound~\eqref{eq:article_critical_gap} at $\ell=\lfloor ck^2\rfloor$, together with finite-$k$ wrapped values. The optimal critical fidelity is not determined by these two curves.}
\label{fig:memory-and-scaling}
\end{figure}

Figure~\ref{fig:memory-and-scaling} shows the two memory separations and the established lower and upper bounds at critical scaling.

These bounds concern the bypass in Fig.~\ref{fig:parallel-memory-circuit}, with the target input available before the query. Delayed-input unitary learning~\cite{BisioEtAl2010Learning,SedlakBisioZiman2019} imposes a different causal restriction and hence a different storage optimisation.

\section{Open problems}
\label{sec:open-problems}

The exact programmes leave several concrete questions about their evaluation and physical implementation.

\subsection{The optimal fidelity at critical quadratic scaling}
\label{subsec:open-critical-fidelity}
For fixed $c>0$, determine whether $\Fopt(2,k,\lfloor ck^2\rfloor)$ converges and evaluate its limit. Proposition~\ref{prop:critical-scaling-limit} gives the wrapped-protocol limit, whereas~\eqref{eq:article_critical_gap} gives an upper bound. Closing this gap requires control of nearly optimal sector distributions as both query and target numbers grow. The corresponding problem for fixed $d\ge3$ is also open.

\subsection{Selection of the optimal coupled sectors}
\label{subsec:open-sector-selection}
Theorem~\ref{thm:simplex-reciprocal} bounds the number of active sectors without identifying their partitions. For two targets, determine whether the wrapped sector is always optimal for $d-1\le k<2(d-1)$ and identify the optimal pair for $1\le k\le d-2$. The single-sector and two-sector tests in Section~\ref{sec:numerical-results} give explicit inequalities against which such a classification can be checked. For larger target numbers, it is natural to seek parameter ranges where fewer than $|\operatorname{Par}_d(\ell)|$ sectors suffice.

\subsection{Memory trade-offs}
\label{subsec:open-memory}
Determine the optimal fidelity at a prescribed bypass quantum-memory dimension for general $d,k,\ell$, with the permitted classical record specified. The one-query rank-constrained programme in Appendix~\ref{app:memory-one-query} gives a starting point; extending it to several queries requires a separate treatment of the encoder's representation sectors. Comparisons with sequential circuits and delayed-input learning must retain their different causal constraints~\cite{BisioEtAl2010Learning,QuintinoEtAl2019Inversion,YoshidaSoedaMurao2023}.

\section{Discussion}
\label{sec:discussion}

We have studied how well $k$ calls to an unknown $d$-dimensional unitary $U$ can simulate $\ell$ parallel uses of its complex conjugate $\overline U$.
Ebler et al.~\cite{EblerEtAlComplexConjugation} found a memoryless circuit that attains the optimal channel fidelity for one target. For one call to a qubit gate and three targets, we found that optimality requires a qutrit of quantum memory even with free classical storage (Theorem~\ref{thm:bounded-memory-exact}).
For arbitrary $\ell$, a coherent component coupling matching input and output symmetry sectors carries the full fidelity of an optimal circuit. We used this structure to reduce the optimisation to a convex programme with one scalar variable per target symmetry sector (Result~\ref{res:coherent-circuit}).

Running the circuit of Miyazaki, Soeda, and Murao~\cite{MiyazakiSoedaMurao2019} independently on each target implements $\overline U^{\otimes\ell}$ deterministically and exactly whenever $k\ge\ell(d-1)$. We proved that even a worst-case normalised diamond error below $1/d$ requires this many calls (Result~\ref{thm:diamond-error-gap}).
At fixed $d$, the optimal global channel fidelity tends to one uniformly in $U$ if and only if $\ell=o(k^2)$ (Result~\ref{res:fidelity-query-rate}). As in unitary gate superreplication~\cite{ChiribellaYangHuang2015}, the number of outputs can grow faster than $k$. When $\ell/k\to\infty$, the optimal worst-case diamond error tends to one. For some $U$ and some joint input, the simulated and ideal outputs can then be distinguished almost perfectly (Corollary~\ref{cor:diamond-superlinear-outputs}).

The analogous problem for pure states is to convert $k$ copies of an unknown state $\rho\coloneqq|\psi\rangle\langle\psi|$ into $\ell$ copies of its complex conjugate. Since $|\overline\psi\rangle\langle\overline\psi|=\rho^T$ in the chosen basis, the desired transformation is $\rho^{\otimes k}\mapsto(\rho^T)^{\otimes\ell}$.
In Ref.~\cite{BrzicEtAl2026StateTransposition}, the authors showed that an optimal strategy measures the $k$ input copies jointly to estimate the state, then prepares $\ell$ copies of the conjugate estimate. Its fidelity is strictly below one for $d\ge2$ and any finite $k$.
Pure-state preparation is an isometry with a one-dimensional input. Yoshida and Murao~\cite{YoshidaMurao2026} studied conjugation for general isometries. For fixed dimensions $d_{\rm in}<d_{\rm out}$ and fixed $\ell$, their estimation strategy attains the optimal channel fidelity to first order in $1/k$ as $k\to\infty$.

For one unitary target and $k=d-1$, the coherent circuit has channel fidelity one. With the same calls, the best strategy that estimates $U$ and applies the conjugate estimate has fidelity only $1/d$~\cite{YoshidaEtAl2026UnitaryEstimation}.
At fixed $d$, estimating $U$ also gives fidelity tending to one whenever $\ell=o(k^2)$~\cite{Kahn2007}. Sekatski et al.~\cite[Sec.~IV.2.1]{SekatskiEtAl2025Cloning} obtained the same rates by estimating and reapplying a qubit gate.
For $\ell=\lfloor k^{3/2}\rfloor$, the infidelity of our coherent circuit decays faster than any inverse power of $k$, uniformly in $U$. Every estimate-and-apply strategy has Haar-averaged infidelity at least $c_d/k^2$ for some $c_d>0$ and all sufficiently large $k$ (Section~\ref{subsec:sector_complement_scaling}).

Much of the work on higher-order transformations of unitary operations has focused on simulating a single use of a target operation $f(U)$ from $k$ calls to an unknown unitary $U$~\cite{QuintinoEtAl2019,QuintinoEbler2022}.
Unitary cloning is a well-studied case in which the target consists of several uses of $U$ itself~\cite{Chiribella2008UnitaryCloning,ChiribellaYangHuang2015}.
For a general $f$, how fast can the number $\ell$ of parallel uses of $f(U)$ grow with $k$ while the simulation error tends to zero?
For complex conjugation, we found that the answer depends on the figure of merit. We hope that our results and methods will encourage the study of asymptotic conversion rates for other transformations in higher-order quantum computing.

\appendices

\section{Coefficient form of the reduced programme}
\label{subsec:exact_group_theoretic_formula}

We collect the dimension data and linear maps needed to implement
\eqref{eq:corr-R1}. For a partition $\lambda$ of $n$, let
$h_{ij}=\lambda_i-j+\lambda'_j-i+1$ be the hook length of its box
$(i,j)$. The hook-length and hook-content formulae give
\begin{equation}
 f^\lambda=\frac{n!}{\prod_{(i,j)\in\lambda}h_{ij}},
 \label{eq:specht-dim}
\end{equation}
and
\begin{equation}
 m_\lambda^{(d)}=\prod_{(i,j)\in\lambda}\frac{d+j-i}{h_{ij}}.
 \label{eq:u-dim}
\end{equation}
Here $\lambda'_j$ is the length of column $j$
\cite{FultonHarris1991}. The dimensions are positive for the retained
partitions with at most $d$ rows.

The auxiliary in \eqref{eq:corr-R1} may be averaged over the collective
action $U^{\otimes N}$ on $IP$, without changing $G$. The first trace of
$R(G)$ is invariant under this action, and ordinary partial-trace
covariance preserves the second inequality. We can therefore write
\begin{equation}
 A_{IP}=\bigoplus_\lambda I_{\mathcal U_\lambda}\otimes A^\lambda,
 \qquad Q_\lambda=\frac{m_\lambda}{D^2}
 |1_\lambda\rangle\langle1_\lambda|.
\end{equation}
For each $\lambda\vdash_dN$ and $\alpha\vdash_dk$, define
\begin{equation}
 \begin{aligned}
 \mathsf B_{\lambda,\alpha}(G)
 =\frac{m_\lambda}{m_\alpha}
 \sum_{\beta,r,a}\sum_{u,v=1}^{f^\alpha}
 &G_{(\alpha,u;\beta,a;r),(\alpha,v;\beta,a;r)}\\[-2pt]
 &\times |\alpha,u;\beta,a;r\rangle
 \langle\alpha,v;\beta,a;r|\otimes|u\rangle\langle v|.
 \end{aligned}
 \label{eq:corr-S1}
\end{equation}
The ranges are $\beta\vdash_d\ell$, $1\le r\le
c_{\alpha\beta}^\lambda$, and $1\le a\le f^\beta$; empty sums
vanish. This operator acts on $\C^{f^\lambda}\otimes\C^{f^\alpha}$.
It is the multiplicity block of $\Tr_FR(G)$ in representation sector
$(\lambda,\alpha)$, by \eqref{eq:corr-P7}.

Likewise, for $\beta\vdash_d\ell$ set
\begin{equation}
 \mathsf C_{\lambda,\beta}(A)
 =\frac{m_\lambda}{m_\beta}
 \sum_{\alpha,r}\sum_{u=1}^{f^\alpha}\sum_{a,b=1}^{f^\beta}
 A_{(\alpha,u;\beta,a;r),(\alpha,u;\beta,b;r)}|a\rangle\langle b|.
 \label{eq:corr-S2}
\end{equation}
This is the contribution of sector $\lambda$ to the
$\beta$-multiplicity block of $\Tr_IA_{IP}$, by
\eqref{eq:corr-P6}. Consequently the exact reduced SDP is
\begin{equation}
 \begin{aligned}
 F_{\mathrm{opt}}(d,k,\ell)=\max\quad&
 \sum_\lambda\Tr(Q_\lambda G^\lambda),\\
 G^\lambda\succeq0,\quad A^\lambda\succeq0,\qquad&
 \mathsf B_{\lambda,\alpha}(G^\lambda)
 \preceq A^\lambda\otimes I_{f^\alpha}\quad(\lambda,\alpha),\\
 &\sum_\lambda\mathsf C_{\lambda,\beta}(A^\lambda)
 \preceq I_{f^\beta}\quad(\beta).
 \end{aligned}
 \label{eq:corr-S3}
\end{equation}
All coupling copies enter separately. There is no division by a
Littlewood--Richardson coefficient, and no representation-space matrix
remains an optimisation variable. The coefficient maps are real, so
averaging a feasible pair with its entrywise conjugate gives a real
symmetric feasible pair with the same objective. The rank-one reduction
then gives an optimal family with real amplitudes.

The auxiliary can be chosen diagonal without changing $G$ or its
score. For any feasible pair in \eqref{eq:corr-S3}, compress the
first inequality to
$\operatorname{span}\{|j_u\rangle\otimes|u\rangle\}_u$,
where $j_u=(\alpha,u;\beta,a;r)$ with
$\lambda,\alpha,\beta,a,r$ fixed. This gives
\eqref{eq:direct-coherent-block-bound}, since the identity on the
second factor removes all off-diagonal entries of $A^\lambda$.
The orthogonal-block argument of
Section~\ref{subsec:coherent_extraction_from_full_covariant}
then proves the first inequality with
$\widehat A^\lambda=\diag A^\lambda$.
By \eqref{eq:corr-S2}, replacing every $A^\lambda$ in this way
replaces each target block of
$\sum_\lambda\mathsf C_{\lambda,\beta}(A^\lambda)$ by its
diagonal part, which remains bounded above by $I_{f^\beta}$.
Thus both inequalities remain valid with the same $G$.

\subsection{Relation to the scalar covariant-processing allocation}
\label{app:bisio-allocation}

We spell out the specialisation of
Bisio et al.~\cite[Proposition~5 and Lemmas~4--5]{Bisio2014Processing}
to conjugation. Put
\begin{equation}
 s_{\lambda\beta}=\sum_{\alpha\vdash_dk}m_\alpha
                       c_{\alpha\beta}^\lambda,
 \qquad
 q_\lambda^\beta=
 \frac{(f^\beta)^2m_\beta s_{\lambda\beta}}{D^2m_\lambda}.
 \label{eq:conjugation-scalar-coefficients}
\end{equation}
Here $\lambda\vdash_dN$ and $\beta\vdash_d\ell$.
Allocations $p_\lambda^\beta$ are defined only on supported pairs
$s_{\lambda\beta}>0$; all other entries are omitted or set to zero.
Every formula below containing $s_{\lambda\beta}^{-1}$ is restricted
to supported pairs. The scalar characterisation is
\begin{equation}
 \begin{aligned}
 F_{\mathrm{opt}}(d,k,\ell)
 &=\max_p\sum_\lambda
       \left(\sum_\beta\sqrt{q_\lambda^\beta p_\lambda^\beta}\right)^2,\\
 &p_\lambda^\beta\ge0,\qquad
   \sum_{\lambda:s_{\lambda\beta}>0}p_\lambda^\beta=1
       \quad(\beta).
 \end{aligned}
 \label{eq:conjugation-scalar-allocation}
\end{equation}
The source labels $a,\xi,K$ correspond respectively to
$\beta,\alpha,\lambda$, with representation dimensions
$d_a=m_\beta$, $d_\xi=m_\alpha$, and $d_K=m_\lambda$.
The full multiplicity space in its Eqs.~(35) and (40) has dimension
$f^\beta c_{\alpha\beta}^\lambda$: it includes the target
multiplicity as well as the irrep coupling. Substitution into its
coefficient therefore produces both factors of $f^\beta$ in
\eqref{eq:conjugation-scalar-coefficients}. Query multiplicities do not
give an additional factor, since their information may be stored in
the unrestricted memory~\cite[Appendix~A, Lemma~6]{Bisio2014Processing}.

For completeness, the two coefficient maps give a direct verification
of \eqref{eq:conjugation-scalar-allocation}. Given a supported
normalised allocation, choose the physical query multiplicity label
$u=1$ and set, for $j=(\alpha,u;\beta,a;r)$,
\begin{equation}
 \begin{aligned}
 g_j^\lambda
 &=\delta_{u1}\frac{m_\alpha}{m_\lambda}
             \sqrt{\frac{m_\beta p_\lambda^\beta}{s_{\lambda\beta}}},
 &G^\lambda&=|g^\lambda\rangle\langle g^\lambda|,\\
 A^\lambda_{jj}
 &=\delta_{u1}\frac{m_\alpha m_\beta p_\lambda^\beta}
                         {m_\lambda s_{\lambda\beta}},
 &A^\lambda_{jj'}&=0\quad(j\ne j').
 \end{aligned}
 \label{eq:conjugation-allocation-embedding}
\end{equation}
All $a=1,\ldots,f^\beta$ and
$r=1,\ldots,c_{\alpha\beta}^\lambda$ are retained.
The first coefficient inequalities hold because their nonzero entries
have $(m_\lambda/m_\alpha)|g_j^\lambda|^2=A^\lambda_{jj}$.
The second maps give
$\mathsf C_{\lambda,\beta}(A^\lambda)
=p_\lambda^\beta I_{f^\beta}$ and hence sum to the identity.
Finally,
\begin{equation}
 \frac{m_\lambda}{D^2}\left|\sum_jg_j^\lambda\right|^2
 =\left(\sum_\beta\sqrt{q_\lambda^\beta p_\lambda^\beta}\right)^2.
\end{equation}
This embeds the scalar family as feasible coherent points with its
stated objective.

This choice also gives the orthogonal supports in Result~\ref{res:coherent-circuit}. Put $B=\Tr_F R(G)$. In each $(\lambda,\alpha)$ block of $B$, only the diagonal entries with $u=v=1$ in Eq.~\eqref{eq:corr-S1} can be nonzero. On each of these entries $(m_\lambda/m_\alpha)|g_j^\lambda|^2=A^\lambda_{jj}$, so $B$ agrees with $A_{IP}\otimes I_O$ on its support. Thus $XB=0$ for the deficit $X=A_{IP}\otimes I_O-B$. The normalisation of the allocation gives $\Tr_I A_{IP}=I_P$ and $Y=0$. The completion in Eq.~\eqref{eq:corr-T7} then adds only $C=X\otimes I_F/D$, and
\begin{equation}
 \Tr[R(G)C]=\frac{1}{D}\Tr(BX)=0.
 \label{eq:orthogonal-allocation-completion}
\end{equation}
Both operators are positive, so their supports are orthogonal. For an optimal allocation, $R(G)$ carries the full channel fidelity by Eq.~\eqref{eq:optimal-zero-score-completion}.

Conversely, apply \eqref{eq:corr-K1} to any coherent feasible point,
retaining its auxiliary and score, and write
$G^\lambda=|g^\lambda\rangle\langle g^\lambda|$.
For fixed $\lambda,\alpha,\beta,a,r$, abbreviate
$j_u=(\alpha,u;\beta,a;r)$. Testing the first inequality on
$\sum_u e^{i\arg g_{j_u}^\lambda}|j_u,u\rangle$ gives
\begin{equation}
 \left(\sum_u|g_{j_u}^\lambda|\right)^2
 \le\frac{m_\alpha}{m_\lambda}\sum_u A^\lambda_{j_uj_u},
\end{equation}
where the phase of a zero amplitude may be chosen arbitrarily.
The identity on the second multiplicity factor removes all
off-diagonal entries of $A^\lambda$ in this expectation.
Define $p_\lambda^\beta=
\Tr[\mathsf C_{\lambda,\beta}(A^\lambda)]/f^\beta$.
These numbers are nonnegative and obey
$\sum_\lambda p_\lambda^\beta\le1$.
Cauchy--Schwarz over $\alpha,a,r$ then yields
\begin{equation}
 \sum_{\alpha,u,a,r}|g_{(\alpha,u;\beta,a;r)}^\lambda|
 \le\frac{f^\beta}{m_\lambda}
       \sqrt{m_\beta s_{\lambda\beta}p_\lambda^\beta}.
\end{equation}
The triangle inequality over $\beta$ bounds the coherent objective by
the scalar expression in \eqref{eq:conjugation-scalar-allocation}.
Every $\beta$ has at least one supported $\lambda$, so unused budget
can be assigned there; increasing a scalar allocation cannot decrease
that expression. This proves the reverse bound and equality of the
two optima.

The distinction between the constructions is useful. The source's
Eq.~(39) and Lemma~4 construct a deterministic comb for every supported
normalised allocation, with rank-one scored blocks and additional
positive normalisation terms. Lemma~5 associates to every deterministic
comb an allocation with at least its fidelity. That comparison may be
strict. For example, at $k=\ell=1$, the completely depolarising comb
$S=I_{IPOF}/d^2$ has fidelity $1/d^2$. The source's trace allocation
is $p_\lambda=m_\lambda/d^2$ for $\lambda=(2),(1,1)$; since
$q_\lambda=1/m_\lambda$, its reconstructed score is $2/d^2$.
In contrast, Section~\ref{subsec:coherent_extraction_from_full_covariant}
extracts a feasible coherent point with exactly the original Haar
score. Completing this point may increase the score away from the
unrestricted optimum, as explained in
Section~\ref{prop:ce_covariant_completion}. Neither equality of optimal
values nor the embedding above identifies the two feasible families
or their completion maps.

The scalar form also supplies short upper certificates. If positive
numbers $t_\beta$ satisfy the following row inequalities, then
Cauchy--Schwarz and the allocation budgets give
\begin{equation}
 \sum_\beta\frac{q_\lambda^\beta}{t_\beta}\le1
 \quad(\lambda)\qquad\Longrightarrow\qquad
 F_{\mathrm{opt}}(d,k,\ell)\le\sum_\beta t_\beta.
 \label{eq:conjugation-scalar-upper-bound}
\end{equation}
Indeed, each squared sum in
\eqref{eq:conjugation-scalar-allocation} is at most
$\sum_\beta t_\beta p_\lambda^\beta$; summing over $\lambda$ proves
the bound. This is a scalar certificate derived from the exact
allocation, rather than a displayed feasible point of the physical
dual in Appendix~\ref{app:physical-dual}.

One particular choice recovers the square-unitary specialisation of
the finite isometry-conjugation bound in
Ref.~\cite[Proposition~14]{YoshidaMurao2026}:
\begin{equation}
 F_{\mathrm{opt}}(d,k,\ell)
 \le\max_{\lambda\vdash_dN}
       \frac{\sum_\beta f^\beta s_{\lambda\beta}}{D m_\lambda}.
 \label{eq:article_isometry_upper_specialisation}
\end{equation}
To see this, take $t_\beta$ equal to $m_\beta f^\beta/D$ times
the right-hand side. The row inequalities in
\eqref{eq:conjugation-scalar-upper-bound} hold by the definition of
the maximum, and $\sum_\beta m_\beta f^\beta=D$ gives the stated
sum of the $t_\beta$. The source writes the numerator using the
equivalent skew-tableau identity
$f^{\lambda/\alpha}=\sum_\beta c_{\alpha\beta}^\lambda f^\beta$.
This is a feasible scalar upper certificate, not an assertion that
this particular choice is optimal.

We now complete the proof of Theorem~\ref{thm:simplex-reciprocal} from the scalar allocation~\eqref{eq:conjugation-scalar-allocation}.

\begin{proof}[Proof of Theorem~\ref{thm:simplex-reciprocal}]
We obtain the simplex formula by optimising one target-sector budget at a time, and then use its supporting hyperplane to construct a matching upper certificate and a sparse attaining allocation.

For brevity, write $\mathcal B=\operatorname{Par}_d(\ell)$ and $\Lambda=\operatorname{Par}_d(N)$. For a supported allocation $p$ in~\eqref{eq:conjugation-scalar-allocation}, the Euclidean-norm variational identity gives
\begin{equation}
 \left[\sum_{\lambda\in\Lambda}
       \left(\sum_{\beta\in\mathcal B}
                    \sqrt{q_\lambda^\beta p_\lambda^\beta}\right)^2\right]^{1/2}
 =\max_{\mu\in\Delta(\Lambda)}
       \sum_{\lambda,\beta}
                 \sqrt{\mu_\lambda q_\lambda^\beta p_\lambda^\beta}.
\end{equation}
Both feasible sets are compact, so we may interchange the two maxima. For fixed $\mu$, the budgets for different $\beta$ are independent. Cauchy--Schwarz in each column therefore yields
\begin{equation}
 \begin{aligned}
 \sqrt{\Fopt}
 &=\max_{\mu\in\Delta(\Lambda)}
     \sum_{\beta\in\mathcal B}
       \max_{\substack{p_\lambda^\beta\ge0\\
               \sum_{\lambda:s_{\lambda\beta}>0}p_\lambda^\beta=1}}
       \sum_\lambda\sqrt{\mu_\lambda q_\lambda^\beta p_\lambda^\beta}\\
 &=\max_{\mu\in\Delta(\Lambda)}
     \sum_{\beta\in\mathcal B}
       \sqrt{\sum_\lambda\mu_\lambda q_\lambda^\beta}.
 \end{aligned}
\end{equation}
If $\sum_\lambda\mu_\lambda q_\lambda^\beta>0$, equality in that column is attained by choosing $p_\lambda^\beta$ proportional to $\mu_\lambda q_\lambda^\beta$. If the sum vanishes, the column contributes zero and any normalised supported column attains its maximum. This proves~\eqref{eq:simplex-minimax} without dividing by an optimal coordinate.

Let $\bar q^*$ maximise $\Phi(\bar q)=\sum_\beta\sqrt{\bar q^\beta}$ over $\mathcal P=\operatorname{conv}\{q_\lambda:\lambda\in\Lambda\}$. Every $\beta$ has a supported $\lambda$, so averaging all the $q_\lambda$ produces a point $q^0\in\mathcal P$ with strictly positive coordinates. If $(\bar q^*)^\beta=0$ for some $\beta$, the point $(1-\varepsilon)\bar q^*+\varepsilon q^0$ would increase at least one square-root term by order $\sqrt\varepsilon$. The possible decreases in the already positive coordinates are only of order $\varepsilon$. This contradicts optimality for sufficiently small $\varepsilon>0$. Hence every coordinate of $\bar q^*$ is positive.

We can now differentiate $\Phi$ at $\bar q^*$. Its first-order optimality condition reads
\begin{equation}
 \sum_\beta\frac{q_\lambda^\beta}{\sqrt{(\bar q^*)^\beta}}
 \le\Phi(\bar q^*)\qquad(\lambda\in\Lambda).
\end{equation}
Consequently,
\begin{equation}
 t_\beta^*=\Phi(\bar q^*)\sqrt{(\bar q^*)^\beta}
\end{equation}
is feasible in~\eqref{eq:conjugation-reciprocal-t}, with
$\sum_\beta t_\beta^*=\Phi(\bar q^*)^2=\Fopt$. Conversely, every feasible $t$ is an upper certificate by~\eqref{eq:conjugation-scalar-upper-bound}. This proves the reciprocal equality. Substitution of $t_\beta=m_\beta(f^\beta)^2/(D^2u_\beta)$ gives~\eqref{eq:conjugation-reciprocal-u}; its objective is strictly convex because all coefficients $m_\beta(f^\beta)^2$ are positive.

Finally, the supporting hyperplane with normal $\nabla\Phi(\bar q^*)>0$ contains an exposed face of $\mathcal P$ of dimension at most $|\mathcal B|-1$. Carath\'eodory's theorem on this face expresses $\bar q^*$ as a convex combination of at most $|\mathcal B|$ of the vectors $q_\lambda$. Choose such weights $\mu_\lambda^*$ and put
\begin{equation}
 p_\lambda^\beta=
 \frac{\mu_\lambda^*q_\lambda^\beta}{(\bar q^*)^\beta}.
\end{equation}
The positive denominator has already been established, and each column sums to one. Every used $q_\lambda$ lies in the supporting hyperplane, so the first-order inequality is an equality on the support of $\mu^*$. Thus the allocation score is
\begin{equation}
 \sum_\lambda\left(\sum_\beta
                  \sqrt{q_\lambda^\beta p_\lambda^\beta}\right)^2
 =\sum_\lambda\mu_\lambda^*
       \left(\sum_\beta\frac{q_\lambda^\beta}
                                {\sqrt{(\bar q^*)^\beta}}\right)^2
 =\Phi(\bar q^*)^2.
\end{equation}
Embedding this allocation by~\eqref{eq:conjugation-allocation-embedding} gives an optimal coherent point with the same sector support, proving~\eqref{eq:caratheodory-bound}.
\end{proof}

\subsection{Antisymmetric encoder, decoder, and fidelity}
\label{app:column-check}

When $N=k+\ell\le d$, write $a_n=\binom dn$ and let $\Pi_n^-$ be the
antisymmetric projector on $n$ systems. The column sector has
$f^{(1^N)}=1$ and $m_{(1^N)}=a_N$. Its coherent operator is
$R=\gamma\Pi_N^-{}_{IP}\otimes\Pi_N^-{}_{OF}$, with $\gamma\ge0$.
The split trace identities reduce to
\begin{equation}
 \Tr_F\Pi_N^-{}_{OF}=\frac{a_N}{a_k}\Pi_k^-{}_{O},
 \qquad
 \Tr_I\Pi_N^-{}_{IP}=\frac{a_N}{a_\ell}\Pi_\ell^-{}_{P}.
\end{equation}
Evaluating the first causal inequality on an $O$-vector in the
antisymmetric subspace forces
$A_{IP}\succeq\gamma(a_N/a_k)\Pi_N^-{}_{IP}$. The second inequality
then requires $\gamma\le a_ka_\ell/a_N^2$. This value is attained by
$A_{IP}=(a_\ell/a_N)\Pi_N^-{}_{IP}$, so the exact restricted score is
\begin{equation}
 F_\wedge=\frac{a_ka_\ell}{D^2a_N}.
 \label{eq:article-column-score}
\end{equation}
For its completion \eqref{eq:corr-T7}, the first deficit is
$X=A_{IP}\otimes(I_O-\Pi_k^-)$, and its filler has zero overlap with
$\Omega$: the paired column sector is supported on $\Pi_k^-$ on $O$.
The second deficit is $Y=I_P-\Pi_\ell^-$. Since
$\Tr_{OF}\Omega=D^{-2}I_{IP}$, its filler contributes
$(D-a_\ell)/D^3$. Thus
\begin{equation}
 F(S_{\mathrm{comp}})=\frac{a_ka_\ell}{D^2a_N}
 +\frac{D-a_\ell}{D^3}.
 \label{eq:article-column-completion}
\end{equation}
This completion also gives a direct encoder--decoder construction
with one classical bit. The encoder applies the two-outcome
instrument whose Choi operators, in the displayed subsystem order,
are
\begin{equation}
 \frac{a_\ell}{a_N}\Pi_N^-{}_{IP},\qquad
 \tau_I\otimes(I_P-\Pi_\ell^-{}_{P}),
\end{equation}
and records the outcome. Their traces over $I$ are
$\Pi_\ell^-{}_{P}$ and $I_P-\Pi_\ell^-{}_{P}$, so together they
define a trace-preserving encoder. On the first outcome, the decoder
has Choi operator
\begin{equation}
 \frac{a_k}{a_N}\Pi_N^-{}_{OF}
 +(I_O-\Pi_k^-{}_{O})\otimes\tau_F;
\end{equation}
its trace over $F$ is $I_O$. On the second outcome, the decoder
discards the query outputs and prepares $\tau_F$. Summing the two
branches gives exactly the completion in \eqref{eq:corr-T7}, whose
fidelity is \eqref{eq:article-column-completion}. Thus this
construction requires only the classical record of the encoder
outcome. For $\ell=1$ the second outcome is absent and the record
can be omitted.

At $(4,2,2)$ the restricted score $F_\wedge$ and the completed
fidelity are $9/64$ and $293/2048$, respectively. At $\ell=1$ the
filler contribution vanishes and the column score reduces to
$(k+1)/[d(d-k)]$, consistent with the known unrestricted optimum.

\section{Encoder and decoder for the sector-complement circuit}
\label{app:sector_complement_circuit}

We give the channel realisation used in
Section~\ref{subsec:schur_sector_complement_protocol}. Suppose first
that $\mathcal B_s$ is nonempty, so $q=ds-\ell\ge0$. Choose fixed
Schur transforms $\mathsf Q_n$ satisfying
\begin{equation}
\mathsf Q_nU^{\otimes n}\mathsf Q_n^\dagger
=\bigoplus_{\gamma\vdash_dn}U_\gamma(U)\otimes I_{\mathcal S_\gamma}.
\label{eq:article_schur_transforms}
\end{equation}
The target coordinates are obtained with
$\overline{\mathsf Q_\ell}$, where the bar is entrywise conjugation
in the fixed physical and coordinate bases. Thus
\begin{equation}
\overline{\mathsf Q_\ell}T_U\overline{\mathsf Q_\ell}^{\dagger}
=\bigoplus_{\beta\vdash_d\ell}\overline{U_\beta(U)}
\otimes I_{\mathcal S_\beta}.
\label{eq:second-R2-1}
\end{equation}
In these coordinates, let
$\widehat\Pi_s=\bigoplus_{\beta\in\mathcal B_s}
I_{\overline{\mathcal U_\beta^{(d)}}}\otimes I_{\mathcal S_\beta}$,
extended by zero on excluded sectors. Its physical projector is
$\Pi_s=\overline{\mathsf Q_\ell}^{\dagger}
\widehat\Pi_s\overline{\mathsf Q_\ell}$.

The coordinate isometry $\widehat E_s$ is defined by
\eqref{eq:second-R2-7}. With the common memory of \eqref{eq:article_complement_memory}
and the multiplicity isometries $V_\beta$, its physical form is
\begin{equation}
E_s=(\mathsf Q_q^\dagger\otimes I_{\mathcal M_s})
\widehat E_s\overline{\mathsf Q_\ell}:
\Pi_s\mathcal H_\ell\longrightarrow\mathcal H_q\otimes\mathcal M_s.
\label{eq:ssc_preprocessing_domain_codomain}
\end{equation}
Each $J_{\beta,s}$ is unitary and each $V_\beta$ is an isometry.
Different complements occupy orthogonal query representation sectors,
so their memory images need not be orthogonal. Hence $E_s$ is an
isometry on its domain. Extend it by zero on the forbidden target
subspace, and write
\begin{equation}
E_s^\dagger E_s=\Pi_s,
\qquad P_{\mathcal C_s}=E_sE_s^\dagger,
\qquad\mathcal C_s=\operatorname{ran}E_s.
\label{eq:article_code_projections}
\end{equation}
The queries act on the representation factor of each encoded summand
and leave both its query multiplicity and its memory unchanged.
Equation~\eqref{eq:second-R2-3} therefore gives the operator identity
\begin{equation}
(U^{\otimes q}\otimes I_{\mathcal M_s})E_s=E_sT_U\Pi_s.
\label{eq:article_encoded_intertwining}
\end{equation}
In particular, the code is invariant, including cross terms between
distinct allowed sectors, and $D_s=E_s^\dagger$ decodes the exact
target action.

If $p_s<1$, add an orthogonal failure flag,
$\mathcal M_s^+=\mathcal M_s\oplus\mathbb C|\mathrm{fail}\rangle$,
and regard $E_s$ as taking values in this larger space. When $p_s=1$,
no flag is needed and $\mathcal M_s^+=\mathcal M_s$; the failure
term in the encoder below is then omitted. Extend
$D_s$ by zero outside the code. For any query state $\omega_q$ and
target state $\sigma_0$, define
\begin{align}
\mathcal E_s(\rho)
&=E_s\rho E_s^\dagger
+\operatorname{Tr}[(I-\Pi_s)\rho]\,
\omega_q\otimes|\mathrm{fail}\rangle\langle\mathrm{fail}|,
\label{eq:second-R2-9}\\
\mathcal D_s(\xi)
&=D_s\xi D_s^\dagger
+\operatorname{Tr}[(I-P_{\mathcal C_s})\xi]\,\sigma_0.
\label{eq:second-R2-10}
\end{align}
Both maps are completely positive: their first terms have a single
Kraus operator and their second terms measure a positive operator
and prepare a fixed state. Their traces equal the input trace because
$E_s^\dagger E_s=\Pi_s$ and
$D_s^\dagger D_s=P_{\mathcal C_s}$. They are therefore channels.
The query preserves both the code and the failure flag, so their
composition is
\begin{equation}
\mathcal D_s\circ(\mathcal U^{\otimes q}\otimes\mathrm{id})
\circ\mathcal E_s(\rho)
=T_U\Pi_s\rho\Pi_sT_U^\dagger
+\operatorname{Tr}[(I-\Pi_s)\rho]\sigma_0.
\label{eq:article_general_sector_channel}
\end{equation}
For $p_s<1$, choose $\sigma_0=Q_s/\operatorname{Tr}Q_s$, where
$Q_s=I-\Pi_s$, to obtain \eqref{eq:second-R2-11}. If $p_s=1$, the
replacement branch is absent. The decoder may use any fixed target
state to complete its action on inputs outside the invariant code;
these inputs are never reached from the encoder.

For completeness, the replacement term has Choi
operator $Q_s^T\otimes\sigma_0$, and the vectorisation identity
\begin{equation}
\langle\!\langle T|A^T\otimes B|T\rangle\!\rangle
=\operatorname{Tr}(BTAT^\dagger)
\label{eq:article_replacement_overlap}
\end{equation}
gives the full fidelity
\begin{equation}
F_{\mathrm{ch}}
=p_s^2+\frac{\operatorname{Tr}(\sigma_0T_UQ_sT_U^\dagger)}{D^2}
=p_s^2+\frac{\operatorname{Tr}(\sigma_0Q_s)}{D^2}.
\label{eq:second-R3-2}
\end{equation}
The final equality uses $[Q_s,T_U]=0$. Since $Q_s$ is a projector
and $\sigma_0$ is a density operator, its replacement contribution
is at most $D^{-2}$. When $Q_s\ne0$, our choice attains this bound:
$\operatorname{Tr}(\sigma_0Q_s)=1$.
This gives \eqref{eq:second-R3-3}, including the empty retained set,
where $Q_s=I$ and the fidelity is $D^{-2}$. A maximally mixed
replacement instead has
$\operatorname{Tr}(Q_s/D)=(1-p_s)$ and gives
$p_s^2+(1-p_s)/D^2$.

When $q=0$, set $\mathcal H_0=\mathbb C$,
$\mathsf Q_0=1$ and $U^{\otimes0}=1$. Since $\ell=ds$, the only
allowed diagram is $(s,\ldots,s)$, its complement is empty with $f^{\varnothing}=1$, and its
representation is one-dimensional and trivial on $SU(d)$. The
formulas above then describe storage and recovery through the memory.
When $\mathcal B_s$ is empty, no active-query space is needed: the
replacement channel alone gives the same fidelity formula with
$\Pi_s=0$ and $p_s=0$. All ignored calls can be added by preparing
fixed inputs and tracing their outputs.

\section{Concentration and asymptotic fidelity bounds}
\label{app:schur_sector_concentration}

We prove the first-row concentration bounds used in Section~\ref{subsec:sector_complement_scaling} and then establish the converse in Proposition~\ref{prop:article_quadratic_converse}.

\subsection{A dimension-independent moment bound and an exponential tail}

Let $W=(W_1,\ldots,W_\ell)$ have independent letters uniformly distributed in $[d]=\{1,\ldots,d\}$. Under the Robinson--Schensted--Knuth correspondence~\cite{Stanley1999}, each word maps bijectively to a pair of tableaux of common shape $\beta\vdash_d\ell$ with $f^\beta$ recording fillings and $m_\beta^{(d)}$ semistandard insertion fillings, so $\beta\sim\mathbb P_{\ell,d}^{\mathrm{SW}}$ as defined in~\eqref{eq:ssc_schur_weyl_measure}, and its first row $\beta_1$ equals the length $L=L(W)$ of the longest weakly increasing subsequence of $W$. Since $\beta$ has at most $d$ rows, $L\ge\ell/d$. Combining this with Ref.~\cite[Theorem~5.2]{ODonnellWright2016} gives
\begin{equation}
0\le\mathbb E L-\frac\ell d\le2\sqrt\ell.
\label{eq:article_first_row_mean}
\end{equation}
To control the variance, reveal the letters one at a time and set
$Z_j=\mathbb E[L\mid W_1,\ldots,W_j]$, with $Z_0=\mathbb E L$.
Changing one letter changes $L$ by at most one: deleting that
position from any increasing subsequence loses at most one letter,
and exchanging the two words proves the bound in both directions.
For a fixed prefix $W_1,\ldots,W_{j-1}$, couple all choices of
$W_j$ to the same remaining letters. The possible values of $Z_j$
then lie in an interval of length at most one. Therefore the
conditional variance of $Z_j-Z_{j-1}$ is at most $1/4$. These
martingale increments have conditional mean zero and are pairwise
orthogonal in $L^2$~\cite[Theorem~4.4.7]{Durrett2019}, so
\begin{equation}
\operatorname{Var}L
=\sum_{j=1}^\ell\mathbb E[(Z_j-Z_{j-1})^2]
\le\frac\ell4.
\label{eq:article_first_row_variance}
\end{equation}
Combining \eqref{eq:article_first_row_mean} and
\eqref{eq:article_first_row_variance} proves the moment bound used
in the main text:
\begin{equation}
\mathbb E\left[\left(L-\frac\ell d\right)^2\right]
=\operatorname{Var}L+\left(\mathbb E L-\frac\ell d\right)^2
\le\frac{17}{4}\ell.
\label{eq:article_first_row_moment_proof}
\end{equation}

The same conditional interval bound gives an exponential estimate.
For a conditionally centred variable in an interval of length one,
Hoeffding's elementary exponential bound is
$\mathbb E[e^{\theta(Z_j-Z_{j-1})}\mid W_1,\ldots,W_{j-1}]
\le e^{\theta^2/8}$.
Iterating this inequality and applying Markov's inequality gives
\begin{equation}
\Pr\{L-\mathbb E L\ge u\}
\le\inf_{\theta\ge0}
\exp(-\theta u+\ell\theta^2/8)
=\exp(-2u^2/\ell),\qquad u\ge0.
\label{eq:article_first_row_exponential}
\end{equation}
In particular, with $t=s+1-\ell/d$, the integer cutoff and
\eqref{eq:article_first_row_mean} imply
\begin{equation}
1-p_s(d,\ell)\le
\begin{cases}
\exp[-2(t-2\sqrt\ell)^2/\ell],&t>2\sqrt\ell,\\
1,&t\le2\sqrt\ell.
\end{cases}
\label{eq:article_discarded_exponential}
\end{equation}
These estimates hold for $\ell\ge1$. For $\ell=0$ there is no target
transformation to simulate, and $p_s=F_{\mathrm{ch}}=1$.

\subsection{A finite clock bound and the converse}
\label{subsec:article_clock_converse}

We prove Proposition~\ref{prop:article_quadratic_converse} by
reducing gate replication to probabilistic replication of a family
of pure states with equally spaced phases. The gate-to-state step
is the postselected teleportation argument of
Ref.~\cite{ChiribellaYangHuang2015}; the resulting finite support
bound is the clock-state argument of
Ref.~\cite[Supplementary Note~1, Eq.~(S6) and Lemma~1]{ChiribellaYangYao2013}.
We give the details for every $d$ and finite query counts,
which also permits asymptotic sequences without a fixed power law.

First consider a deterministic parallel circuit $\mathcal C_U$
that uses $N$ calls of $U$ to approximate $U^{\otimes M}$.
Write $f(U)$ for its normalised global channel fidelity and
$\bar f=\int dU\,f(U)$. We may make this fidelity independent of
$U$ without changing its average. For known $W\in SU(d)$, follow
each query by $W$ and the circuit's target output by
$W^{\dagger\otimes M}$. Averaging gives
\begin{equation}
\widetilde{\mathcal C}_U
=\int dW\,
\operatorname{Ad}_{W^{\dagger\otimes M}}\circ\mathcal C_{WU},
\qquad \operatorname{Ad}_V(X)=VXV^\dagger.
\label{eq:article_cloning_haar_twirl}
\end{equation}
The fidelity of the integrand at $U$ is $f(WU)$. Haar invariance
therefore makes the fidelity of the averaged circuit equal to
$\bar f$ for every $U$. All $N$ unknown calls remain parallel.
The average is a positive, normalised comb in a finite-dimensional
operator space and hence admits a finite-memory realisation
\cite{Chiribella2009}. Equivalently, its compact convex hull admits
a finite convex decomposition, implementable with a finite classical
flag. No infinite memory is introduced by the group average.

Let $|\phi_d\rangle=d^{-1/2}\sum_{i=1}^d|ii\rangle$ and
$|u_U\rangle=(I\otimes U)|\phi_d\rangle$.
For an integer $1\le j\le d-1$, consider the one-parameter subgroup
\begin{equation}
U_\theta=\operatorname{diag}
\bigl(e^{-i(d-j)\theta}I_j,e^{ij\theta}I_{d-j}\bigr)
\in SU(d).
\label{eq:article_clock_subgroup}
\end{equation}
Its normalised Choi vector, up to a global phase, is
\begin{equation}
|\psi_t\rangle
=\sqrt p\,e^{-it}|a\rangle+\sqrt{1-p}\,|b\rangle,
\quad p=\frac jd,\quad t=d\theta,
\label{eq:article_clock_orbit}
\end{equation}
where
\begin{equation}
|a\rangle=\frac1{\sqrt j}\sum_{i=1}^j|ii\rangle,
\qquad
|b\rangle=\frac1{\sqrt{d-j}}\sum_{i=j+1}^d|ii\rangle
\end{equation}
are real orthonormal vectors.
The substitution $t=d\theta$ only relabels this periodic family of
state density operators. The unitaries in
\eqref{eq:article_clock_subgroup} themselves form a genuine
periodic subgroup of $SU(d)$.

One program state $|u_U\rangle_{RB}$ simulates a query to $U$ on
register $A$ by projecting $AR$ onto $|\phi_d\rangle$:
\begin{equation}
(\langle\phi_d|_{AR}\otimes I_B)
(|\varphi\rangle_A\otimes|u_U\rangle_{RB})
=\frac1dU|\varphi\rangle_B.
\label{eq:article_postselected_query}
\end{equation}
The identity holds with arbitrary reference systems and therefore
also when the query inputs are mutually entangled. Its successful
map is $d^{-2}\operatorname{Ad}_U$, with success probability
$d^{-2}$ independent of the input and $U$. Replace all $N$ queries
of \eqref{eq:article_cloning_haar_twirl} in this way and feed
$|\phi_{d^M}\rangle$ to its external input. We obtain a successful
completely positive map from $N$ program states to $M$ target Choi
pairs. Its success probability is $r=d^{-2N}$, and its conditional
fidelity with $|\psi_t\rangle^{\otimes M}$ is $\bar f$ for every
$t$. This is precisely the original global channel fidelity:
the normalised input Choi vector and normalised target overlap
supply the factor $d^{-2M}$ in the channel definition. The small
success probability does not weaken the following bound.

For $0<p<1$ define the binomial probabilities and their largest
mass in a window of $N+1$ consecutive integers by
\begin{align}
P_{L,p}(n)&=\binom Ln p^n(1-p)^{L-n},\\
B_p(N,M)&=\max_{h\in\mathbb Z}
\sum_{m\in[h,h+N]\cap\{0,\ldots,M\}}P_{M,p}(m).
\label{eq:article_binomial_window}
\end{align}
The $L$-copy orbit has the expansion
\begin{equation}
|\psi_t\rangle^{\otimes L}
=\sum_{n=0}^L\sqrt{P_{L,p}(n)}e^{-int}|L,n\rangle,
\label{eq:article_clock_energy_expansion}
\end{equation}
where $|L,n\rangle$ is the normalised symmetric state with $n$
copies of $|a\rangle$ and $L-n$ copies of $|b\rangle$.
These states form an orthonormal basis for the span of the orbit.

Restrict the successful map to the input orbit span and project
its output onto the target orbit span. The latter projection leaves
the fidelity numerator unchanged because the target lies in that
span; it can only decrease the output trace. Average the projected
map over the phase actions in \eqref{eq:article_clock_energy_expansion}.
Its target overlap remains $r\bar f$, and its output trace at phase
zero is some $r'\le r$. The averaged map is covariant under these
phase actions. In its Choi matrix, the basis vector
$|N,n\rangle\otimes|M,m\rangle$ has phase index $m-n$ up to a
common sign. Covariance makes different indices orthogonal blocks
of that positive matrix. Spectrally decomposing each block and
reshaping its eigenvectors into Kraus operators gives
\begin{equation}
K_{h,a}|N,n\rangle\in
\operatorname{span}\{|M,n+h\rangle\},
\label{eq:article_clock_kraus_shift}
\end{equation}
with zero output for indices outside $0,\ldots,M$.
This is the fixed-energy-shift decomposition used in
Ref.~\cite[Supplementary Note~1, Eq.~(S6) and Lemma~1]{ChiribellaYangYao2013}.
The orbit spectra are nondegenerate; all physical output components
outside the orbit have already been handled by the projection.

Each vector $|v_{h,a}\rangle=K_{h,a}|\psi_0\rangle^{\otimes N}$
therefore occupies at most the $N+1$ consecutive target indices
$h,\ldots,h+N$. Let $\Pi_h$ project onto these indices within the
target orbit span. Cauchy--Schwarz gives
\begin{align}
|\langle\psi_0|^{\otimes M}v_{h,a}\rangle|^2
&\le\|\Pi_h|\psi_0\rangle^{\otimes M}\|^2
\|v_{h,a}\|^2\\
&\le B_p(N,M)\|v_{h,a}\|^2.
\label{eq:article_clock_window_overlap}
\end{align}
Summing over Kraus operators yields
$r\bar f\le B_p(N,M)r'\le B_p(N,M)r$. Since $r>0$,
\begin{equation}
\bar f\le B_p(N,M).
\label{eq:article_clock_support_bound}
\end{equation}
Thus this estimate covers all finite memories and arbitrary
postselection probabilities. In particular, for the optimal
parallel cloning fidelity,
\begin{equation}
F_{\mathrm{cl}}(d,N,M)\le B_{j/d}(N,M)
\qquad(1\le j\le d-1).
\label{eq:article_cloning_window_bound}
\end{equation}

The same window bound applies directly to conjugation. Let
$\mathcal C_U$ be a $k$-query conjugation circuit with $\ell$
targets and Haar-averaged fidelity $\bar f$. Replace the twirl
in \eqref{eq:article_cloning_haar_twirl} by
\begin{equation}
\widetilde{\mathcal C}_U
=\int dW\,
\operatorname{Ad}_{(\overline W^\dagger)^{\otimes\ell}}
\circ\mathcal C_{WU}.
\end{equation}
Since $\overline{WU}^{\otimes\ell}
=\overline W^{\otimes\ell}\overline U^{\otimes\ell}$,
this again makes the fidelity equal to $\bar f$ for every $U$,
using only $k$ parallel queries and finite memory.
Postselected simulation on the subgroup
\eqref{eq:article_clock_subgroup} now has input orbit
$|\psi_t\rangle^{\otimes k}$ and target orbit
$|\psi_{-t}\rangle^{\otimes\ell}$. Their phase actions on the
orbit bases are respectively $e^{-int}$ and $e^{+imt}$.
After the same orbit projections and phase average, the Choi
blocks therefore have fixed $n+m=h$, and their Kraus operators obey
\begin{equation}
K_{h,a}|k,n\rangle\in
\operatorname{span}\{|\ell,h-n\rangle\}.
\end{equation}
Each output vector is supported on at most the $k+1$ consecutive
target indices $h-k,\ldots,h$. The argument in
\eqref{eq:article_clock_window_overlap} consequently gives
$r\bar f\le B_{j/d}(k,\ell)r'\le B_{j/d}(k,\ell)r$,
where $r=d^{-2k}>0$. This holds for each integer $1\le j\le d-1$.
Optimising over conjugation circuits therefore yields
\begin{equation}
F_{\mathrm{opt}}(d,k,\ell)\le\min_{1\le j\le d-1}B_{j/d}(k,\ell).
\label{eq:article_conjugation_window_bound}
\end{equation}

For the explicit estimates below, we choose $j=\lfloor d/2\rfloor$
to maximise $p(1-p)=j(d-j)/d^2$. This optimises the variance factor
in those estimates; it need not minimise the exact finite window.
Fourier inversion gives, for $M\ge1$ and $|t|\le\pi$,
\begin{align}
|1-p+pe^{it}|^M
&=\bigl(1-4p(1-p)\sin^2(t/2)\bigr)^{M/2}\\
&\le\exp[-2Mp(1-p)t^2/\pi^2],
\end{align}
where we used $1-x\le e^{-x}$ and
$\sin(|t|/2)\ge|t|/\pi$. Hence
\begin{align}
P_{M,p}(m)
&\le\frac1{2\pi}\int_{-\pi}^{\pi}|1-p+pe^{it}|^M\,dt\\
&\le\frac1{2\pi}\int_{\mathbb R}
 e^{-2Mp(1-p)t^2/\pi^2}\,dt
=\sqrt{\frac\pi8}\frac1{\sqrt{Mp(1-p)}}.
\label{eq:article_binomial_point_bound}
\end{align}
There are at most $N+1$ terms in a window. Multiplying this bound
by $N+1$ and using $p=\lfloor d/2\rfloor/d$, $N=k$, and $M=\ell$
in \eqref{eq:article_conjugation_window_bound} proves
\eqref{eq:article_finite_clock_converse}, since
$p(1-p)=\lfloor d^2/4\rfloor/d^2$.
For even $d$ this variance factor is $1/4$, and for odd $d$ it is
$(d^2-1)/(4d^2)\ge2/9$. Hence \eqref{eq:article_uniform_clock_converse}
holds for every $d\ge2$. Its right-hand side tends to zero when
$\ell/k^2\to\infty$, since $k+1\le2k$, even if $d$ varies.

For the quadratic regime, keep the full window probability. Let
$X_M$ have distribution $P_{M,p}$ with fixed $p\in(0,1)$, mean
$\mu=Mp$ and standard deviation $\sigma=\sqrt{Mp(1-p)}$.
The central limit theorem gives uniform convergence of its
standardised distribution function $G_M$ to the continuous normal
distribution function $\Phi$; put
$\epsilon_M=\sup_x|G_M(x)-\Phi(x)|\to0$.
For any integer $h$,
\begin{equation}
\Pr\{h\le X_M\le h+N\}
=G_M\!\left(\frac{h+N-\mu}{\sigma}\right)
-G_M\!\left(\frac{h-1-\mu}{\sigma}\right).
\label{eq:article_window_cdf}
\end{equation}
The two endpoints differ by $L_M=(N+1)/\sigma$.
Among real intervals of a fixed length, the centred interval
maximises normal probability: differentiating
$\Phi(x+L)-\Phi(x)$ places its maximum at $x=-L/2$.
Uniform convergence therefore bounds all integer windows at once:
\begin{equation}
B_p(N,M)\le2\Phi(L_M/2)-1+2\epsilon_M.
\label{eq:article_normal_window_upper}
\end{equation}
Conversely, choose $h$ nearest to $\mu-(N-1)/2$. The midpoint of
the standardised endpoints is within $1/(2\sigma)$ of zero.
Since the normal density is at most $1/\sqrt{2\pi}$,
\begin{equation}
B_p(N,M)\ge2\Phi(L_M/2)-1
-2\epsilon_M-\frac1{\sigma\sqrt{2\pi}}.
\label{eq:article_normal_window_lower}
\end{equation}
Consequently, if $M\to\infty$ and $N/\sqrt M\to a\in[0,\infty)$,
\begin{equation}
B_p(N,M)\longrightarrow
2\Phi\!\left(\frac{a}{2\sqrt{p(1-p)}}\right)-1.
\label{eq:article_normal_window_limit}
\end{equation}
With $p=\lfloor d/2\rfloor/d$, $N=k$, and $\ell/k^2\to c>0$,
this proves \eqref{eq:article_critical_gap}.

Finally, suppose $k\to\infty$ at fixed $d$ but $\ell/k^2$ does
not tend to zero. Along some subsequence $\ell/k^2\ge\varepsilon>0$,
so $\ell\to\infty$ and
\begin{equation}
\frac{k+1}{\sqrt{\ell p(1-p)}}
\le\frac{1+1/k}{\sqrt{\varepsilon p(1-p)}}.
\end{equation}
Equations~\eqref{eq:article_conjugation_window_bound} and
\eqref{eq:article_normal_window_upper} imply on that subsequence
\begin{equation}
\limsup F_{\mathrm{opt}}(d,k,\ell)
\le2\Phi\!\left(\frac{d}{2\sqrt{\varepsilon\lfloor d^2/4\rfloor}}\right)-1<1.
\end{equation}
Optimal fidelity therefore cannot tend to one. The converse
necessity holds without assuming that $\ell/k^2$ has a limit;
sufficiency is Proposition~\ref{prop:ssc_high_fidelity_scaling}.
This completes the proof of \eqref{eq:article_optimal_little_o}.
The normal-window limit evaluates our upper bound and does not
determine the exact critical fidelity of gate conjugation.

\section{Physical dual and optimality certificates}
\label{sec:dual_approach}
\label{app:physical-dual}

We use the unnormalised trace pairing on $IPOF$. For Hermitian multipliers $Y_{IPO},Z_P$ associated with the two equalities in~\eqref{eq:primal-full}, the adjoint of each partial trace inserts the identity on the traced register. The Lagrangian is
\begin{equation}
\mathcal L(S,A;Y,Z)
=\Tr Z_P+\Tr\!\left[(\Omega-Y_{IPO}\otimes I_F)S\right]
+\Tr\!\left[(\Tr_OY_{IPO}-I_I\otimes Z_P)A_{IP}\right].
\label{eq:dual_full_lagrangian_expanded}
\end{equation}
Its supremum over $S,A_{IP}\succeq0$ is finite if and only if both operator coefficients are negative semidefinite. In that case the supremum is $\Tr Z_P$, giving the dual programme
\begin{equation}
\min_{Y_{IPO}=Y_{IPO}^\dagger,\;Z_P=Z_P^\dagger}\ \Tr Z_P
\quad\text{subject to}\quad
Y_{IPO}\otimes I_F\succeq\Omega,\qquad
I_I\otimes Z_P\succeq\Tr_OY_{IPO}.
\label{eq:dual_full_sdp}
\end{equation}
Since $\Omega\succeq0$, these inequalities automatically imply $Y_{IPO}\succeq0$ and $Z_P\succeq0$. For any feasible primal pair $(S,A_{IP})$ and dual pair $(Y_{IPO},Z_P)$,
\begin{equation}
\Tr Z_P-\Tr(\Omega S)
=\Tr\!\left[(Y_{IPO}\otimes I_F-\Omega)S\right]
+\Tr\!\left[(I_I\otimes Z_P-\Tr_OY_{IPO})A_{IP}\right]\ge0.
\label{eq:physical-primal-dual-gap}
\end{equation}
Each term is the trace of a product of positive semidefinite operators. The fixed traces $\Tr A_{IP}=d^\ell$ and $\Tr S=d^{k+\ell}$ make the closed primal feasible set compact, so the maximum is attained. The point $A_{IP}^{(0)}=I_{IP}/d^k$, $S^{(0)}=A_{IP}^{(0)}\otimes I_O\otimes I_F/d^\ell$ is strictly feasible. Slater's condition~\cite[Sec.~5.9.1]{BoydVandenberghe2004} gives strong duality and dual attainment. Thus, by Theorem~\ref{thm:ce_coherent_lossless},
\begin{equation}
F_{\mathrm{opt}}(d,k,\ell)=F_{\mathrm{coh}}(d,k,\ell)
=\min_{\substack{Y_{IPO}\otimes I_F\succeq\Omega\\
I_I\otimes Z_P\succeq\Tr_OY_{IPO}}}\Tr Z_P.
\label{eq:dual_full_strong_duality}
\end{equation}

\section{Numerical implementation and benchmark certificates}
\label{app:previous_comparisons}

We computed dimensions and Littlewood--Richardson multiplicities exactly and solved the SDPs in CVXPY~\cite{DiamondBoyd2016} with CLARABEL~\cite{GoulartChen2026} and SCS. The file \path{reports/accepted_results.json} in \href{https://github.com/rashiadhikari/multicopy-conjugation-numerics/releases/tag/v1.0.0}{GitHub release \texttt{v1.0.0}} lists 31 accepted results for the ten cases in Table~\ref{tab:wrapped_single_block_numerics}. The ten wrapped scores agree with $\Fwrap$ and the 21 unrestricted objectives with $\Fopt$ to within $2.3\times10^{-8}$. Comparing the physical dual~\eqref{eq:dual_full_sdp} with the coherent primal~\eqref{eq:corr-S3} in eight cases and the full covariant primal~\eqref{eq:full-ansatz} in five gives a maximum absolute difference below $2.4\times10^{-8}$. The largest stored constraint violation is below $1.2\times10^{-8}$.

\subsection{Exact certificates for the ten benchmarks}
\label{app:exact-numerical-benchmarks}

For each case in Table~\ref{tab:wrapped_single_block_numerics}, we give a primal allocation or simplex mixture and a matching reciprocal certificate~\eqref{eq:conjugation-reciprocal-t}.

\emph{1. Two-sector benchmark $(4,2,2)$.} Here $m_{(2)}=10$, $m_{(1,1)}=6$, and $f^{(2)}=f^{(1,1)}=1$. The exact sector weights and dual ratios are
\begin{equation}
\begin{array}{c|cc|c}
\lambda&q_\lambda^{(2)}&q_\lambda^{(1,1)}
&\displaystyle\sum_\beta q_\lambda^\beta/t_\beta^*\\ \hline
(4)&5/448&0&19/35\\
(3,1)&1/72&1/192&481/675\\
(2,2)&5/256&9/1280&1\\
(2,1,1)&1/64&1/40&211/225\\
(1,1,1,1)&0&9/64&1
\end{array},\qquad
 t_{(2)}^*=\frac{25}{1216},\quad t_{(1,1)}^*=\frac9{64},
\label{eq:benchmark-422-upper-data}
\end{equation}
certifying $\Fopt(4,2,2)\le t_{(2)}^*+t_{(1,1)}^*=49/304$. Equality is attained by $p_{(2,2)}^{(2)}=1$, $p_{(2,2)}^{(1,1)}=25/3249$, $p_{(1^4)}^{(1,1)}=3224/3249$, with physical coherent matrices (ordered on $((2),(2)),((1,1),(1,1))$ in $\lambda=(2,2)$):
\begin{equation}
 G^{(2,2)}=\begin{pmatrix}1/4&1/76\\1/76&1/1444\end{pmatrix},\quad
 A^{(2,2)}=\diag\!\left(\frac12,\frac5{2166}\right),\quad
 G^{(1^4)}=\frac{12896}{361},\quad
 A^{(1^4)}=\frac{6448}{1083}.
\label{eq:benchmark-422-coherent-witness}
\end{equation}

\emph{2. Eight rational and quadratic-radical benchmarks.}
For each row of Table~\ref{tab:exact_benchmark_certificates}, set $\bar q=\sum_i\mu_i q_{\lambda_i}$ and $T=\sum_\beta t_\beta^*$. Substitution in~\eqref{eq:main-q-lambda-beta} gives $(t_\beta^*)^2=T\bar q^\beta$ for every $\beta$. Since $t_\beta^*>0$, we obtain $(\sum_\beta\sqrt{\bar q^\beta})^2=T$. In each case the reciprocal inequalities~\eqref{eq:conjugation-reciprocal-t} hold with equality on the listed sectors and strictly on all others. Thus the mixture attains the upper bound $T$. In the four single-sector cases this is the wrapped certificate of Proposition~\ref{prop:one-sector-criterion}(2).

\begin{table}[htbp]
\renewcommand{\tablename}{Table}
\centering\small
\setlength{\tabcolsep}{5pt}
\begin{tabular}{@{}c l l l@{}}
\toprule
$(d,k,\ell)$ & Active sectors $\lambda_i$ & Simplex weights $\mu_i$ & Dual certificate $t_\beta^*$ (ordered by target $\beta$)\\
\midrule
$(4,3,2)$ & $(2,1^3)$ & $1$ & $\bigl(\tfrac{5+3\sqrt{10}}{128},\,\tfrac{18+3\sqrt{10}}{128}\bigr)$\\[3pt]
$(4,4,2)$ & $(2,2,1,1)$ & $1$ & $\bigl(\tfrac{55}{256},\,\tfrac{33}{128}\bigr)$\\[3pt]
$(4,5,2)$ & $(2,2,2,1)$ & $1$ & $\bigl(\tfrac{25+15\sqrt2}{128},\,\tfrac{18+15\sqrt2}{128}\bigr)$\\[3pt]
$(5,4,2)$ & $(2,1^4)$ & $1$ & $\bigl(\tfrac{3+2\sqrt{15}}{125},\,\tfrac{20+2\sqrt{15}}{125}\bigr)$\\[3pt]
$(5,3,2)$ & $(2,2,1),\,(1^5)$ & $\tfrac{45}{532},\,\tfrac{487}{532}$ & $\bigl(\tfrac{12}{875},\,\tfrac{4}{25}\bigr)$\\[3pt]
$(4,1,3)$ & $(3,1),\,(2,1,1),\,(1^4)$ & $(11025,68400,42529)/121954$ & $\bigl(\tfrac{5}{7936},\,\tfrac{5}{896},\,\tfrac{1}{256}\bigr)$\\[3pt]
$(4,3,3)$ & $(3,1^3),\,(2,2,1,1)$ & $\tfrac{5}{34},\,\tfrac{29}{34}$ & $\bigl(\tfrac{85+2\sqrt{85}}{17408},\,\tfrac{85+2\sqrt{85}}{1088},\,\tfrac{2+\sqrt{85}}{512}\bigr)$\\[3pt]
$(4,5,3)$ & $(3,3,1,1),\,(2^4)$ & $\tfrac{90}{2023},\,\tfrac{1933}{2023}$ & $\bigl(\tfrac{9(85+\sqrt{70})}{60928},\,\tfrac{5(85+\sqrt{70})}{1088},\,\tfrac{17\sqrt{70}+14}{3584}\bigr)$\\
\bottomrule
\end{tabular}
\caption{\normalfont \upshape Exact simplex weights and reciprocal certificates for eight cases in Table~\ref{tab:wrapped_single_block_numerics}. The target order is $((2),(1,1))$ for $\ell=2$ and $((3),(2,1),(1^3))$ for $\ell=3$.}
\label{tab:exact_benchmark_certificates}
\end{table}

\emph{3. Algebraic benchmark $(4,2,3)$.} An optimal mixture combines $\lambda_1=(3,1,1)$ and $\lambda_2=(2,1^3)$, with target-sector weights $q_{\lambda_1}=(15,160,5)/18432$ and $q_{\lambda_2}=(0,540,72)/18432$. On this edge the square root of the fidelity in~\eqref{eq:simplex-minimax} is strictly concave in the weight $w=\mu_{\lambda_1}=1-\mu_{\lambda_2}$. Differentiating with respect to $w$ and writing $u=w/(1-w)$ gives
\begin{equation}
\begin{aligned}
 \sqrt{\frac{15}{u}}-\frac{380}{\sqrt{160u+540}}-\frac{67}{\sqrt{5u+72}}&=0,\\
 \Fopt(4,2,3)=\frac{\bigl(\sqrt{15u}+\sqrt{160u+540}+\sqrt{5u+72}\bigr)^2}{18432(1+u)}
 &\simeq0.055663101690030914.
\end{aligned}
 \label{eq:cert-423-opt}
\end{equation}
Squaring twice gives $21504764u^4+535645512u^3-35296751241u^2+9190911240u-212576400=0$. The polynomial changes sign from negative to positive on $(25655/10^6,25656/10^6)$. Throughout this interval the numerator of $15/u-380^2/(160u+540)-67^2/(5u+72)$ is $583200-12607560u-1428240u^2>0$, so both squarings are reversible. Strict concavity in $w$ gives a unique stationary point, with $u\simeq0.02565582638725979$ and $w\simeq0.02501406975635202$.

Put $\bar q=(uq_{\lambda_1}+q_{\lambda_2})/(1+u)$ and $t_\beta=(\sum_\gamma\sqrt{\bar q^\gamma})\sqrt{\bar q^\beta}$. Stationarity makes the two active ratios $\sum_\beta q_{\lambda_i}^\beta/t_\beta$ equal, and their weighted mean is one. The first coordinate of $\bar q$ increases with $u$ and the other two decrease. Comparing squares at the respective endpoints gives $\sqrt{\bar q}>(451,16965,6176)/10^5$ componentwise, hence $t>(1/1000,1/25,7/500)$. For $(5),(4,1),(3,2),(2,2,1)$ the ratios are therefore below $3125/3584$, $10625/10752$, $725/768$ and $1475/3584$, respectively. All four bounds are below one, proving~\eqref{eq:cert-423-opt}.

\section{Analytical details for one-query cloning}
\label{app:cloning-details}

\subsection{Physical reduction and the scalar programme}
\label{app:cloning-scalar}

Throughout this appendix $k=1$ and $D=d^\ell$. We use the Choi convention~\eqref{eq:second-choi-convention} and the comb constraints~\eqref{eq:primal-full}. In the fixed leg order $IPOF$, with $\ket\Gamma=\sum_{i,p}\ket{i,p}_{IP}\ket{i,p}_{OF}$ and $V_U=\overline U\otimes U^{\otimes\ell}$, the cloning performance operator is
\begin{equation}
\Omega_{\mathrm{cl}}
=\frac1{D^2}\int_{\SU(d)}(J_{\mathcal U}^{IO})^T\otimes J_{\mathcal U^{\otimes\ell}}^{PF}\,dU
=\frac1{D^2}\int_{\SU(d)}(\Id_{IP}\otimes V_U)\ket\Gamma\bra\Gamma(\Id_{IP}\otimes V_U^\dagger)\,dU.
\label{eq:cloning-mixed-twirl}
\end{equation}
Set $\mathcal M_{d,\ell}=\bigcup_{\beta\vdash_d\ell}\mathcal R_d(\beta)$ and $\mathcal J_\mu^{\mathrm{cl}}=\{(\beta,a):\mu\in\mathcal R_d(\beta),\ 1\le a\le f^\beta\}$. Choosing a real orthonormal coupling basis (constructed in Appendix~\ref{app:cloning-real-basis}) gives real physical matrix units
\begin{equation}
E^{\mu,\mathrm{cl}}_{jj'}=\Id_{\mathcal U_\mu}\otimes\ket j\bra{j'},
\qquad
\Omega_{\mathrm{cl}}=\frac1{D^2}\sum_{\mu\in\mathcal M_{d,\ell}}\frac1{m_\mu}\sum_{j,j'\in\mathcal J_\mu^{\mathrm{cl}}}(E^{\mu,\mathrm{cl}}_{jj'})_{IP}\otimes(E^{\mu,\mathrm{cl}}_{jj'})_{OF},
\label{eq:cloning-matrix-units}
\end{equation}
where the same real matrices act on $IP$ and $OF$, which carry conjugate representations. As in Section~\ref{sec:performance_operator}, the multiplicity factor is $\ket{\Phi_\mu}\bra{\Phi_\mu}$ with $\ket{\Phi_\mu}=\sum_{j\in\mathcal J_\mu^{\mathrm{cl}}}\ket{j,j}$.

\begin{lemma}[Mixed-representation partial traces]
\label{lem:cloning-partial-traces}
For $j=(\beta,a)$ and $j'=(\beta',b)$ in $\mathcal J_\mu^{\mathrm{cl}}$,
\begin{equation}
\Tr_F(E^{\mu,\mathrm{cl}}_{jj'})_{OF}=\frac{m_\mu}{d}\delta_{jj'}\Id_O,
\qquad
\Tr_I(E^{\mu,\mathrm{cl}}_{(\beta,a),(\beta',b)})_{IP}=\delta_{\beta\beta'}\frac{m_\mu}{m_\beta}(E^\beta_{ab})_P.
\label{eq:cloning-trace-query}
\end{equation}
\end{lemma}
\begin{proof}
Tracing $F$ leaves an operator commuting with the irreducible dual defining representation on $O$. Its trace $m_\mu\delta_{jj'}$ fixes it to $(m_\mu/d)\delta_{jj'}\Id_O$. Tracing $I$ leaves an intertwiner between the conjugate representations labelled by $\beta'$ and $\beta$, tensored with $\ket a\bra b$. By Schur's lemma it vanishes for $\beta\ne\beta'$. For $\beta=\beta'$ we use the same coupling isometry for all $a,b$, as in Section~\ref{sec:branching_partial_traces}. After factoring out $\ket a\bra b$, the coupled projector has trace $m_\mu$. Its partial trace is therefore $(m_\mu/m_\beta)I_{\mathcal U_\beta}$, proving the second identity.
\end{proof}

We first prove the allocation formula below and construct a deterministic comb for each feasible allocation.
\begin{equation}
F_{\mathrm{cl}}(d,1,\ell)
=\frac d{D^2}\max_{\substack{x_{\mu\beta}\ge0\\ \sum_{\mu\in\mathcal R_d(\beta)}x_{\mu\beta}=1}}
\sum_{\mu\in\mathcal M_{d,\ell}}\frac1{m_\mu}
\left(\sum_{\beta:\,\mu\in\mathcal R_d(\beta)}
f^\beta\sqrt{m_\beta x_{\mu\beta}}\right)^2.
\label{eq:cloning-allocation}
\end{equation}

\begin{proof}[Proof of Theorem~\ref{thm:one-query-cloning}]
\emph{Upper bound.} Average any feasible comb $(S,A_{IP})$ over the independent actions $W_{IP}(g)=U_g\otimes\overline U_g^{\otimes\ell}=\overline{V_g}$ and $W_{OF}(h)=\overline U_h\otimes U_h^{\otimes\ell}=V_h$, which preserve the comb constraints and leave~\eqref{eq:cloning-mixed-twirl} invariant by Haar invariance. Writing $X^{\mu\nu}\succeq0$ for the resulting multiplicity blocks, we have
\begin{equation}
S=\sum_{\mu,\nu}\sum_{j,j'\in\mathcal J_\mu^{\mathrm{cl}}}\sum_{h,h'\in\mathcal J_\nu^{\mathrm{cl}}}
X^{\mu\nu}_{(j,h),(j',h')}(E^{\mu,\mathrm{cl}}_{jj'})_{IP}\otimes(E^{\nu,\mathrm{cl}}_{hh'})_{OF},
\qquad
\Tr(\Omega_{\mathrm{cl}}S)=\frac1{D^2}\sum_\mu m_\mu\langle\Phi_\mu|X^{\mu\mu}|\Phi_\mu\rangle.
\label{eq:cloning-full-block-expansion}
\end{equation}
Set $G^\mu_{jj'}=X^{\mu\mu}_{(j,j),(j',j')}$; positivity of $2\times2$ minors gives $\sum_{j,j'}G^\mu_{jj'}\le(\sum_j\sqrt{G^\mu_{jj}})^2$. Expanding $A_{IP}=\sum_{\mu,j,j'}A^\mu_{jj'}E^{\mu,\mathrm{cl}}_{jj'}$ and applying Lemma~\ref{lem:cloning-partial-traces} to $\Tr_FS=A_{IP}\otimes\Id_O$ and $\Tr_IA_{IP}=\Id_P$ gives $A^\mu_{jj'}=\sum_\nu(m_\nu/d)\sum_h X^{\mu\nu}_{(j,h),(j',h)}$ and, on each diagonal target label $(\beta,a)$,
\begin{equation}
\sum_{\mu\in\mathcal R_d(\beta)}\sum_\nu\frac{m_\mu m_\nu}{d\,m_\beta}\sum_{h\in\mathcal J_\nu^{\mathrm{cl}}}X^{\mu\nu}_{((\beta,a),h),((\beta,a),h)}=1.
\label{eq:cloning-full-diagonal-budget}
\end{equation}
Keep only the terms with $\nu=\mu$ and $h=(\beta,a)$. All other diagonal terms are nonnegative, so $x_{\mu\beta a}:=m_\mu^2G^\mu_{(\beta,a),(\beta,a)}/(d m_\beta)$ satisfies $\sum_{\mu\in\mathcal R_d(\beta)}x_{\mu\beta a}\le1$. For $x_{\mu\beta}=(f^\beta)^{-1}\sum_a x_{\mu\beta a}$ we have $\sum_\mu x_{\mu\beta}\le1$ and $\sum_a\sqrt{x_{\mu\beta a}}\le f^\beta\sqrt{x_{\mu\beta}}$ by Cauchy--Schwarz. Substitution in~\eqref{eq:cloning-full-block-expansion} gives the upper bound in~\eqref{eq:cloning-allocation}, since assigning unused budget to an incident $\mu$ cannot decrease the objective.

\emph{Attaining deterministic comb.} For any feasible allocation $x_{\mu\beta}$ in~\eqref{eq:cloning-allocation}, set $g^\mu_{(\beta,a)}=\sqrt{dm_\beta x_{\mu\beta}}/m_\mu$, $\ket{\Gamma_\mu}=\sum_{j\in\mathcal J_\mu^{\mathrm{cl}}}g^\mu_j\ket{j,j}$, and choose $X^{\mu\mu}=\ket{\Gamma_\mu}\bra{\Gamma_\mu}$ with $X^{\mu\nu}=0$ ($\mu\ne\nu$) in~\eqref{eq:cloning-full-block-expansion}. Lemma~\ref{lem:cloning-partial-traces} immediately gives $\Tr_FS=A_{IP}\otimes\Id_O$ with diagonal $A^\mu_{jj}=(m_\beta/m_\mu)x_{\mu\beta}$ ($j=(\beta,a)$), and $\Tr_IA_{IP}=\bigoplus_{\beta\vdash_d\ell}(\sum_{\mu\in\mathcal R_d(\beta)}x_{\mu\beta})\Id_{\mathcal U_\beta}\otimes\Id_{f^\beta}=\Id_P$. Thus $S$ is already deterministic (realisable with finite memory~\cite{Chiribella2008,Chiribella2009}) and saturates every inequality above, attaining~\eqref{eq:cloning-allocation}.

\emph{The reciprocal-variable formulation and KKT recovery.}
For any feasible allocation $x_{\mu\beta}\ge0$ in~\eqref{eq:cloning-allocation} and any positive vector $t=(t_\beta)_{\beta\vdash_d\ell}$ obeying $\sum_{\beta:\,\mu\in\mathcal R_d(\beta)}t_\beta\le m_\mu$, Cauchy--Schwarz yields
\begin{equation}
\sum_{\mu\in\mathcal M_{d,\ell}}\frac1{m_\mu}
\left(\sum_{\beta\sim\mu}f^\beta\sqrt{m_\beta x_{\mu\beta}}\right)^2
\le\sum_\mu\frac1{m_\mu}\left(\sum_{\beta\sim\mu}t_\beta\right)
\left(\sum_{\beta\sim\mu}\frac{m_\beta(f^\beta)^2x_{\mu\beta}}{t_\beta}\right)
\le\sum_{\beta\vdash_d\ell}\frac{m_\beta(f^\beta)^2}{t_\beta},
\end{equation}
where $\beta\sim\mu$ abbreviates $\mu\in\mathcal R_d(\beta)$. Multiplying by $d/D^2=d^{1-2\ell}$ gives $F_{\mathrm{cl}}(d,1,\ell)\le d^{1-2\ell}\min_t\sum_\beta m_\beta(f^\beta)^2/t_\beta$.

Every $\beta$ has a neighbour, so $t_\beta\le\min_{\mu\in\mathcal R_d(\beta)}m_\mu$. Small positive $t_\beta$ satisfy all row inequalities strictly. Since each summand $m_\beta(f^\beta)^2/t_\beta$ diverges as $t_\beta\downarrow0$ and has positive second derivative $2m_\beta(f^\beta)^2/t_\beta^3$, every nonempty sublevel set is compact and the strictly convex objective attains a unique global minimiser $t^*$. By Slater's condition~\cite[Sec.~5.5.3]{BoydVandenberghe2004}, there exist Lagrange multipliers $\eta_\mu\ge0$ satisfying the Karush--Kuhn--Tucker conditions
\begin{equation}
\frac{m_\beta(f^\beta)^2}{(t_\beta^*)^2}
=\sum_{\mu\in\mathcal R_d(\beta)}\eta_\mu,
\qquad
\eta_\mu\left(\sum_{\beta:\,\mu\in\mathcal R_d(\beta)}t_\beta^*-m_\mu\right)=0.
\label{eq:cloning-recovery-kkt}
\end{equation}
Setting $x_{\mu\beta}=\eta_\mu(t_\beta^*)^2/[m_\beta(f^\beta)^2]$ for $\mu\in\mathcal R_d(\beta)$ defines a nonnegative allocation with $\sum_{\mu\in\mathcal R_d(\beta)}x_{\mu\beta}=1$. Whenever $\eta_\mu>0$, the $\mu$-row is tight and $f^\beta\sqrt{m_\beta x_{\mu\beta}}=\sqrt{\eta_\mu}\,t_\beta^*$, so this allocation attains
\begin{equation}
\frac d{D^2}\sum_\mu\eta_\mu m_\mu
=\frac d{D^2}\sum_\beta t_\beta^*\sum_{\mu\in\mathcal R_d(\beta)}\eta_\mu
=d^{1-2\ell}\sum_\beta\frac{m_\beta(f^\beta)^2}{t_\beta^*},
\end{equation}
which matches the upper bound. Substituting $y_\beta=d\,m_\beta(f^\beta)^2/t_\beta$ and $b_{\mu\beta}=d\,m_\beta(f^\beta)^2/m_\mu$ writes~\eqref{eq:cloning-convex-program} in the reciprocal form
\begin{equation}
D^2F_{\mathrm{cl}}(d,1,\ell)=\min_{y_\beta>0}\sum_\beta y_\beta
\quad\text{subject to}\quad
\sum_{\beta:\,\mu\in\mathcal R_d(\beta)}\frac{b_{\mu\beta}}{y_\beta}\le1\quad(\forall\mu).
\label{eq:cloning-reciprocal-program}
\end{equation}
\end{proof}

\subsection{A common real basis for the mixed representation}
\label{app:cloning-real-basis}

We obtain the mixed matrix units in~\eqref{eq:cloning-matrix-units} by embedding the mixed representation into a tensor power. This change of coordinates leaves the circuit's query count unchanged.

Let $\ket{\widehat i}$ be the normalised antisymmetric tensor of all standard basis vectors except $\ket i$ (in increasing order). The real isometry $J:\C^d\to\bigwedge^{d-1}\C^d$, $J\ket i=(-1)^{i-1}\ket{\widehat i}$, satisfies $U^{\otimes(d-1)}J=(\det U)J\overline U$ by the cofactor identity $\det U_{\widehat r,\widehat i}=(-1)^{r+i}(\det U)\overline{U_{ri}}$. Setting $K=J\otimes\Id_{(\C^d)^{\otimes\ell}}$ gives $U^{\otimes(d-1+\ell)}K=(\det U)KV_U$, mapping each mixed weight $\mu$ to the polynomial Young diagram $\tau=\mu+(1,\ldots,1)\vdash_d(d-1+\ell)$ obtained by adding a vertical $(d-1)$-strip to $\beta$ (i.e., tensoring $\beta$ with $\alpha_0=(1^{d-1})$, which is multiplicity free with $f^{\alpha_0}=1$ and $m_\tau=m_\mu$). Compressing the real split units~\eqref{eq:ipof-real-matrix-units} on $(\C^d)^{\otimes(d-1+\ell)}$ with query label $\alpha_0$ defines real physical matrix units
\begin{equation}
E^{\mu,\mathrm{cl}}_{(\beta,a),(\beta',b)}
=K^\dagger E^{\tau}_{(\alpha_0,1;\beta,a;1),(\alpha_0,1;\beta',b;1)}K,
\qquad \tau=\mu+(1,\ldots,1),
\label{eq:cloning-real-compression}
\end{equation}
where the retained units act on $\operatorname{Ran}K$ and vanish on its orthogonal complement. Thus the intermediate $KK^\dagger$ acts as the identity in products of retained units. The compressed units inherit the matrix-unit relations $E^{\mu,\mathrm{cl}}_{jj'}E^{\nu,\mathrm{cl}}_{hh'}=\delta_{\mu\nu}\delta_{j'h}E^{\mu,\mathrm{cl}}_{jh'}$, $\Tr E^{\mu,\mathrm{cl}}_{jj'}=m_\mu\delta_{jj'}$, and completeness on the mixed space. Because they are real in the computational basis, copying them identically to $IP$ and $OF$ removes the complex conjugation bar in~\eqref{eq:cloning-matrix-units}.

\subsection{Two and three target copies}
\label{subsec:cloning-two-three}

For one output, the sole target $(1)$ has dimension $d$. The trivial and adjoint neighbours have dimensions $1$ and $d^2-1$, so $t_{(1)}\le1$ and~\eqref{eq:cloning-convex-program} gives
\begin{equation}
F_{\mathrm{cl}}(d,1,1)=d^{-1}\min_{0<t\le1}\frac d t=1.
\label{eq:cloning-one-output}
\end{equation}
Thus we can simply send the input through the query. For two outputs, one shared constraint suffices to recover the optimal fidelity of Ref.~\cite[Theorem~1]{Chiribella2008UnitaryCloning}.

\begin{corollary}[Two outputs]
\label{cor:cloning-two-outputs}
For every \(d\ge2\),
\begin{equation}
F_{\mathrm{cl}}(d,1,2)=\frac{d+\sqrt{d^2-1}}{d^3}.
\label{eq:cloning-two-output-fidelity}
\end{equation}
\end{corollary}

\begin{proof}[Proof of Corollary~\ref{cor:cloning-two-outputs}]
The symmetric and antisymmetric target sectors have $f^\pm=1$ and dimensions $m_\pm=d(d\pm1)/2$. They share the defining mixed representation of dimension $d$, giving $t_++t_-\le d$, while the remaining mixed sectors have dimensions $d(m_\pm-1)\ge d$ on their existence ranges ($d\ge2$ and $d\ge3$) and are therefore redundant. By Cauchy--Schwarz,
\begin{equation}
F_{\mathrm{cl}}(d,1,2)
=d^{-3}\min_{\substack{t_+,t_->0\\t_++t_-\le d}}\left(\frac{m_+}{t_+}+\frac{m_-}{t_-}\right)
=\frac{(\sqrt{m_+}+\sqrt{m_-})^2}{d^4}
=\frac{d+\sqrt{d^2-1}}{d^3},
\label{eq:cloning-two-output-program}
\end{equation}
attained at $t_\pm=d\sqrt{m_\pm}/(\sqrt{m_+}+\sqrt{m_-})$.
\end{proof}

For three outputs and $d\ge3$, two mixed sectors couple different targets. We can
eliminate two reciprocal variables and express the remaining minimisation
through a unique root of a quartic polynomial.

\begin{corollary}[Three target copies]
\label{cor:cloning-three-outputs}
For \(d\ge3\), let \(x_d\) be the unique real root in \((1,\infty)\)
of
\begin{equation}
4x^4-(d^2+6)x^2+2dx+6-d^2=0.
\label{eq:cloning-three-output-quartic}
\end{equation}
Then
\begin{equation}
F_{\mathrm{cl}}(d,1,3)
=\frac{2(d+x_d)(4x_d^2+dx_d-6)}{3d^5(x_d^2-1)}.
\label{eq:cloning-three-output-fidelity}
\end{equation}
For qubits, the value is instead
\begin{equation}
F_{\mathrm{cl}}(2,1,3)=\frac5{16}.
\label{eq:cloning-three-qubit-fidelity}
\end{equation}
\end{corollary}

\begin{proof}
For $d\ge3$, the target sectors $(3),(2,1),(1,1,1)$ have $(f^\beta,m_\beta)$ equal to $(1,d(d+1)(d+2)/6)$, $(2,d(d^2-1)/3)$, and $(1,d(d-1)(d-2)/6)$, respectively. The polynomial mixed sectors $(2)$ and $(1,1)$ have dimensions $m_{(2)}=d(d+1)/2$ and $m_{(1,1)}=d(d-1)/2$, yielding $t_{(3)}+t_{(2,1)}\le m_{(2)}$ and $t_{(2,1)}+t_{(1,1,1)}\le m_{(1,1)}$. The signed mixed neighbours, when present, have dimensions $r_{(3)}=dm_{(3)}-m_{(2)}\ge m_{(2)}$ ($d\ge2$), $r_{(2,1)}=d^2(d^2-4)/3\ge m_{(1,1)}$ ($d\ge3$), and $r_{(1,1,1)}=d(d-1)(d-3)(d+1)/6\ge m_{(1,1)}$ ($d\ge4$), so the signed rows are redundant.

In the reciprocal variables $(y_3,y_{21},y_{111})$ of~\eqref{eq:cloning-reciprocal-program}, the two active rows are $a_3/y_3+b_3/y_{21}\le1$ and $c_3/y_{21}+e_3/y_{111}\le1$, with $a_3=d(d+2)/3$, $b_3=8d(d-1)/3$, $c_3=8d(d+1)/3$, and $e_3=d(d-2)/3$. Setting $T=y_{21}>c_3>b_3$ and saturating both constraints ($y_3=a_3T/(T-b_3)$, $y_{111}=e_3T/(T-c_3)$) yields
\begin{equation}
F_{\mathrm{cl}}(d,1,3)=d^{-6}\min_{T>c_3}\phi_d(T),
\qquad
\phi_d(T)=T+\frac{a_3T}{T-b_3}+\frac{e_3T}{T-c_3},
\label{eq:cloning-three-one-variable}
\end{equation}
whose derivative $\phi_d'(T)=1-a_3b_3/(T-b_3)^2-c_3e_3/(T-c_3)^2$ increases strictly from $-\infty$ to $1$. Substituting $T=\frac{8d}{3}(d+x)$ ($x>1$) converts $\phi_d'(T)=0$ into $1-\frac{(d+2)(d-1)}{8(x+1)^2}-\frac{(d+1)(d-2)}{8(x-1)^2}=0$, whose numerator is~\eqref{eq:cloning-three-output-quartic}, and evaluating~\eqref{eq:cloning-three-one-variable} gives~\eqref{eq:cloning-three-output-fidelity}.

For $d=2$, target $(1,1,1)$ is absent and the constraints reduce to $(8/3)/y_3+(16/3)/y_{21}\le1$ and $y_{21}\ge16$. For $T=y_{21}\ge16$, $T+(8/3)T/(T-16/3)$ has derivative $1-(128/9)/(T-16/3)^2\ge7/8>0$, so the minimum is attained at $(y_{21},y_3)=(16,4)$, giving $F_{\mathrm{cl}}(2,1,3)=(16+4)/64=5/16$.
\end{proof}

\subsection{Qubit cloning: odd and even output numbers}
\label{subsec:cloning-qubit-parity}
\label{app:cloning-odd-certificate}

For qubits, the mixed sectors form a path of neighbouring spins. We use this structure to prove optimality for odd and even output numbers in the problem considered in Ref.~\cite[Sec.~4.3, Eq.~(52)]{Bisio2014Processing}.

\begin{proof}[Proof of Theorem~\ref{thm:cloning-odd-qubits}]
Write $\ell=2n+1$. The target diagrams $(n+a+1,n-a)$ ($0\le a\le n$) have spin $a+\tfrac12$, dimension $m_a=2a+2$, and multiplicity $f_a=\frac{2a+2}{n+a+2}\binom{2n+1}{n-a}$. Coupling with spin $1/2$ produces mixed integer spins $0,\ldots,n+1$, reducing~\eqref{eq:cloning-convex-program} to
\begin{equation}
F_{\mathrm{cl}}(2,1,2n+1)=\frac2{4^{2n+1}}\min_t\Psi_n(t),\qquad
\Psi_n(t)=\sum_{a=0}^n\frac{(2a+2)f_a^2}{t_a},
\label{eq:cloning-odd-qubit-objective}
\end{equation}
subject to $t_a>0$, $t_0\le1$, $t_{a-1}+t_a\le2a+1$ ($1\le a\le n$), and $t_n\le2n+3$. The candidate $t_a^*=a+1=m_a/2$ saturates every row except $t_n\le2n+3$ and gives $\Psi_n(t^*)=2\sum_{a=0}^n f_a^2$.

We set binomial coefficients outside their ordinary range to zero.
At $t^*$, the negative gradient entries are $h_a=-\partial_{t_a}\Psi_n(t^*)=2f_a^2/(a+1)$. Setting $\eta_{n+1}=0$ and $\eta_a=\sum_{b=a}^n(-1)^{b-a}h_b$ ($0\le a\le n$) yields $h_a=\eta_a+\eta_{a+1}$. Put $N=2n+1$, $B(z)=\sum_{r=0}^N\binom Nr^2z^r$, and $Q(z)=B(z)/(1+z)=\sum_{r=0}^{2n}q_rz^r$ (a polynomial since $B(-1)=0$), with $q_{-1}=0$. Using $\binom{N}{n-a-1}/\binom{N}{n-a}=(n-a)/(n+a+2)$ gives
\begin{equation}
h_a=\frac2{n+1}\left[\binom{N}{n-a}^2-\binom{N}{n-a-1}^2\right],
\qquad
\eta_a=\frac2{n+1}(q_{n-a}-q_{n-a-1}),
\label{eq:cloning-odd-coefficient-multipliers}
\end{equation}
where the second identity telescopes via $\binom Nr^2=q_r+q_{r-1}$. Applying the Leibniz rule to Rodrigues' formula $P_N(x)=\frac1{2^NN!}\frac{d^N}{dx^N}[(x-1)^N(x+1)^N]$ gives
\begin{equation}
P_N(x)=2^{-N}\sum_{r=0}^N\binom Nr^2(x-1)^{N-r}(x+1)^r,
\qquad
B(z)=(1-z)^NP_N\!\left(\frac{1+z}{1-z}\right),
\label{eq:cloning-odd-rodrigues-expansion}
\end{equation}
upon setting $x=(1+z)/(1-z)$ and using $\binom Nr=\binom N{N-r}$. The map $z=(x-1)/(x+1)$ sends the $N$ simple zeros of $P_N$ in $(-1,1)$ to the $N$ negative zeros of $B$. The zero $x=0$ gives the factor $1+z$. Thus $Q$ is monic with all its zeros negative, so $q_r>0$ for $0\le r\le2n$.

For $n\ge1$, Newton's inequalities give $q_r^2\ge q_{r-1}q_{r+1}$ for $1\le r<2n$. Hence the ratios $R_r=q_r/q_{r-1}$ are nonincreasing. Symmetry gives $R_{2n-r+1}=R_r^{-1}$, so $R_r\ge1$ for $1\le r\le n$. Together with $q_{-1}=0$, this proves $\eta_a\ge0$ by~\eqref{eq:cloning-odd-coefficient-multipliers}. For $n=0$, $Q=1$ and $\eta_0=2$.

Writing $L_0(t)=t_0$, $L_a(t)=t_{a-1}+t_a$ ($1\le a\le n$), and $L_{n+1}(t)=t_n$, convexity of $\Psi_n$ gives, for every feasible $t$,
\begin{equation}
\Psi_n(t)-\Psi_n(t^*)\ge-\sum_{a=0}^nh_a(t_a-t_a^*)=-\sum_{a=0}^{n+1}\eta_a\bigl[L_a(t)-L_a(t^*)\bigr]\ge0,
\end{equation}
certifying optimality of $t^*$.

Finally, for any $\ell\ge1$, $f^{(\ell-r,r)}=\binom\ell r-\binom\ell{r-1}$ ($0\le r\le\lfloor\ell/2\rfloor$). By Vandermonde's identity, $\sum_{r=0}^{\ell+1}\bigl[\binom\ell r-\binom\ell{r-1}\bigr]^2=2\bigl[\binom{2\ell}{\ell}-\binom{2\ell}{\ell-1}\bigr]=2\operatorname{Cat}_\ell$, and reflection $r\mapsto\ell+1-r$ pairs terms with equal squares (any central term vanishes), yielding
\begin{equation}
\sum_{\beta\vdash_2\ell}(f^\beta)^2=\operatorname{Cat}_{\ell}.
\label{eq:cloning-catalan-dimensions}
\end{equation}
For $\ell=2n+1$, $\Psi_n(t^*)=2\operatorname{Cat}_{2n+1}$, so~\eqref{eq:cloning-odd-qubit-objective} proves~\eqref{eq:cloning-odd-qubit-fidelity}.
\end{proof}

For an even output number \(\ell=2n\), \(n\ge1\), the target diagrams
\((n+j,n-j)\) have integer spin \(j=0,\ldots,n\), with
\begin{equation}
m_j=2j+1,\qquad
f_j=\binom{2n}{n-j}-\binom{2n}{n-j-1}.
\label{eq:cloning-even-qubit-data}
\end{equation}
The mixed spins are now half-integers, and the exact scalar programme is
\begin{equation}
F_{\mathrm{cl}}(2,1,2n)
=\frac2{4^{2n}}
\min_{\substack{t_j>0\ (0\le j\le n)\\
t_j+t_{j+1}\le2j+2\ (0\le j<n)\\
t_n\le2n+2}}
\sum_{j=0}^n\frac{(2j+1)f_j^2}{t_j}.
\label{eq:cloning-even-qubits}
\end{equation}
There is no mixed spin-zero sector, and hence no endpoint constraint
\(t_0\le1\). This changes the optimisation relative to the odd case.
For example, \eqref{eq:cloning-two-output-fidelity} gives
\begin{equation}
F_{\mathrm{cl}}(2,1,2)=\frac{2+\sqrt3}{8},
\end{equation}
which differs from \(4\operatorname{Cat}_2/4^2=1/2\).
The Catalan formula therefore does not extend unchanged to even outputs.
The next even case can also be evaluated algebraically.

\begin{corollary}[Four qubit outputs]
\label{cor:cloning-four-qubits}
Let \(x_4\) be the unique root in \((0,2)\) of
\begin{equation}
9x^4+64x^3+60x^2-32=0.
\label{eq:cloning-four-qubit-quartic}
\end{equation}
Then
\begin{equation}
F_{\mathrm{cl}}(2,1,4)
=\frac1{128}\left(\frac4{x_4}
+\frac{27}{2-x_4}+\frac5{2+x_4}\right).
\label{eq:cloning-four-qubit-fidelity}
\end{equation}
\end{corollary}

\begin{proof}
For $\ell=4$ ($n=2$), the multiplicities in~\eqref{eq:cloning-even-qubit-data} are $(f_0,f_1,f_2)=(2,3,1)$. By Theorem~\ref{thm:cloning-even-qubits} (proved independently below), the unique minimiser has $(t_0,t_1,t_2)=(x,2-x,2+x)$ with $x\in(0,2)$, minimising $\psi_2(x)=4/x+27/(2-x)+5/(2+x)$. Clearing the positive denominator in $\psi_2'(x)=-4/x^2+27/(2-x)^2-5/(2+x)^2=0$ gives twice the quartic~\eqref{eq:cloning-four-qubit-quartic}, proving~\eqref{eq:cloning-four-qubit-fidelity}.
\end{proof}

We now prove that all adjacent constraints in~\eqref{eq:cloning-even-qubits} are tight at the minimum for every $n\ge1$.
As in Theorem~\ref{thm:one-query-cloning}, uniqueness
of the scalar minimiser does not imply uniqueness of the allocation
or the physical circuit.

\begin{proof}[Proof of Theorem~\ref{thm:cloning-even-qubits}]
(1) For $x\in(0,2)$ and $0\le j\le n$, write $t_j(x)=2\lfloor(j+1)/2\rfloor+(-1)^jx$, so that $t_{2m}(x)=2m+x>0$ and $t_{2m+1}(x)=2m+2-x>0$. For even $j=2m$, $t_{2m}(x)+t_{2m+1}(x)=(2m+x)+(2m+2-x)=4m+2=2j+2$; for odd $j=2m+1$, $t_{2m+1}(x)+t_{2m+2}(x)=(2m+2-x)+(2m+2+x)=4m+4=2j+2$. Moreover, $t_n(x)\le n+1+x<n+3\le2n+2$ for all $n\ge1$. Thus $t(x)$ is feasible for~\eqref{eq:cloning-even-qubits}, with positive coordinates and a strict endpoint inequality, and $\psi_n(x)=\sum_{j=0}^n(2j+1)f_j^2/t_j(x)$ satisfies $\psi_n''(x)=2\sum_{j=0}^n(2j+1)f_j^2/t_j(x)^3>0$ on $(0,2)$, with $\psi_n(x)\to+\infty$ as $x\to0^+$ and $x\to2^-$.

(2) At $x=1/2$, we have $t_{2m}(1/2)=2m+1/2=(2(2m)+1)/2$ and $t_{2m+1}(1/2)=2m+3/2=(2(2m+1)+1)/2$, so $t_j(1/2)=(2j+1)/2=m_j/2$ for all $0\le j\le n$. Substituting into $\psi_n(1/2)$ and using~\eqref{eq:cloning-catalan-dimensions} gives $\frac{2}{4^{2n}}\psi_n(1/2)=4^{1-2n}\sum_{j=0}^n f_j^2=4^{1-2n}\operatorname{Cat}_{2n}$. Differentiating $\psi_n(x)$ at $x=1/2$ gives
\begin{equation}
 -\psi_n'\!\left(\frac12\right)
 =\sum_{j=0}^n(-1)^j\frac{(2j+1)f_j^2}{t_j(1/2)^2}
 =\sum_{j=0}^n(-1)^j\frac{4f_j^2}{2j+1}.
\end{equation}
Using $f_j=\binom{2n}{n-j}-\binom{2n}{n-j-1}=\frac{2j+1}{n+j+1}\binom{2n}{n-j}$ and $\binom{2n}{n-j-1}/\binom{2n}{n-j}=\frac{n-j}{n+j+1}$, we obtain the exact difference identity
\begin{equation}
 \frac{4f_j^2}{2j+1}
 =\frac{4}{2n+1}\left[\binom{2n}{n-j}^2-\binom{2n}{n-j-1}^2\right].
 \label{eq:even-cloning-binomial-diff}
\end{equation}
Summing~\eqref{eq:even-cloning-binomial-diff} with $(-1)^j$ and setting $r=n-j$ yields
\begin{equation}
 \sum_{j=0}^n(-1)^j\frac{4f_j^2}{2j+1}
 =\frac{4}{2n+1}(-1)^n\sum_{r=0}^{2n}(-1)^r\binom{2n}{r}^2.
\end{equation}
By the Legendre polynomial identity~\eqref{eq:cloning-odd-rodrigues-expansion} at $x=0$ ($z=-1$) for even degree $N=2n$, $\sum_{r=0}^{2n}(-1)^r\binom{2n}{r}^2=2^{2n}P_{2n}(0)=(-1)^n\binom{2n}{n}$, which proves~\eqref{eq:even-cloning-legendre-slope}: $-\psi_n'(1/2)=\frac{4}{2n+1}\binom{2n}{n}>0$. Because $\psi_n'$ is strictly increasing on $(0,2)$ and $\psi_n'(1/2)<0$, its unique root $x_n^*$ satisfies $x_n^*\in(1/2,2)$, and $\psi_n(x_n^*)<\psi_n(1/2)$.

For $n\ge2$, $f_0=\binom{2n}{n}/(n+1)=\operatorname{Cat}_n\ge2$.
Equation~\eqref{eq:even-cloning-legendre-slope} then gives
$-\psi_n'(1/2)/f_0^2=4(n+1)/[(2n+1)f_0]\le6/5$.
The $j=0$ term of $\psi_n''(x)$ gives $\psi_n''(x)\ge2f_0^2/x^3$.
Integrating from $1/2$ to $2/3$ yields
$\psi_n'(2/3)-\psi_n'(1/2)\ge7f_0^2/4$. Hence $\psi_n'(2/3)>0$,
so $1/2<x_n^*<2/3$.

(3) Set $h_j=(2j+1)f_j^2/t_j(x_n^*)^2$. The stationarity equation $\psi_n'(x_n^*)=-\sum_{j=0}^n(-1)^jh_j=0$ implies that
\begin{equation}
 \eta_j=\sum_{r=j+1}^n(-1)^{r-j-1}h_r\quad(0\le j<n),
 \qquad \eta_{-1}=\eta_n=0,
\end{equation}
satisfy $\eta_{j-1}+\eta_j=h_j$ for $0\le j\le n$.
For $n=1$, the only multiplier is $\eta_0=h_0=h_1>0$.
Suppose $n\ge2$. To compare successive $h_j$, put $s=j+1/2$ and
$b=(-1)^j(x_n^*-1/2)$, so $|b|<1/6$. The binomial formula
for $f_j$ in Eq.~\eqref{eq:cloning-even-qubit-data} gives
\begin{equation}
 \frac{h_{j+1}}{h_j}
 =\left(\frac{n-j}{n+j+2}\right)^2 R_b(s),\qquad
 R_b(s)=\left(\frac{s+1}{s}\right)^3
        \left(\frac{s+b}{s+1-b}\right)^2
 \qquad(0\le j<n).
\end{equation}
The first factor decreases with $j$. For a fixed parity of $j$,
$b$ is constant, and
\begin{equation}
 -\frac{d}{ds}\log R_b(s)
 =\frac{(1+4b)s(s+1)+3b(1-b)}
 {s(s+1)(s+b)(s+1-b)}.
\end{equation}
The numerator is positive for $b\ge0$.
If $b<0$, then $j$ is odd and $s\ge3/2$, so the numerator is at least
$(1/3)(15/4)-7/12=2/3$. Thus the ratios $h_{j+1}/h_j$ decrease along
each parity of $j$.

Now $\eta_j-\eta_{j-2}=h_j-h_{j-1}$ for $1\le j\le n$.
Along each parity, these differences can change sign only from positive
to negative, so the minimum multiplier occurs at an endpoint of that
subsequence. The two left endpoints are $\eta_{-1}=0$ and $\eta_0=h_0$.
The two right endpoints are $\eta_{n-1}=h_n$ and $\eta_n=0$.
Hence every multiplier is nonnegative.

By convexity of the full objective $\Psi(t)=\sum_j(2j+1)f_j^2/t_j$,
every feasible $t$ satisfies
\begin{equation}
 \begin{aligned}
 \Psi(t)-\Psi(t(x_n^*))
 &\ge-\sum_{j=0}^{n-1}\eta_j
       \bigl[(t_j+t_{j+1})-(2j+2)\bigr]\ge0.
 \end{aligned}
\end{equation}

This proves global optimality, and strict convexity makes $t(x_n^*)$
the unique minimiser. Substitution into Eq.~\eqref{eq:cloning-even-qubits}
gives Eq.~\eqref{eq:even-cloning-1d-objective}.

For $\ell=6$ ($n=3$), $(f_0,f_1,f_2,f_3)=(5,9,5,1)$, and
\begin{equation}
 \psi_3(x)=\frac{25}{x}+\frac{243}{2-x}
              +\frac{125}{2+x}+\frac7{4-x}.
\end{equation}
Clearing the positive denominator in $\psi_3'(x)=0$ gives four times the sextic in~\eqref{eq:cloning-six-qubit-sextic}.

By strict convexity and part~(2), its unique root in $(0,2)$ lies
in $(1/2,2/3)$. Evaluating $\psi_3$ there gives Eq.~\eqref{eq:cloning-six-qubit-fidelity}.
\end{proof}

\subsection{Moment bounds and fixed-dimension asymptotics}
\label{app:cloning-moments}

Bounds valid for all output numbers follow from the normalised Haar
moments
\begin{equation}
L_{d,n}:=\int_{SU(d)}\left|\frac{\Tr U}{d}\right|^{2n}dU
=d^{-2n}\sum_{\beta\vdash_d n}(f^\beta)^2.
\label{eq:cloning-moments}
\end{equation}

To establish \eqref{eq:cloning-moments}, take the character of the Schur--Weyl
decomposition,
\begin{equation}
(\Tr U)^n=\sum_{\beta\vdash_d n}f^\beta\chi_\beta(U),
\end{equation}
and use character orthogonality. The restrictions of these representations
to \(\SU(d)\) remain inequivalent: two highest weights can have the same
restriction only if they differ by a determinant shift, whereas their
common size \(n\) rules out a nonzero shift.

\begin{corollary}[Moment bounds]
\label{prop:cloning-moment-bounds}
For every \(d\ge2\) and \(\ell\ge1\),
\begin{equation}
d^2L_{d,\ell+1}\le F_{\mathrm{cl}}(d,1,\ell)
\le d^2L_{d,\ell}.
\label{eq:cloning-moment-sandwich}
\end{equation}
The lower value is attained by estimating \(U\) from one maximally
entangled query and applying the estimated gate to all target systems.
\end{corollary}

\begin{proof}[Proof of Corollary~\ref{prop:cloning-moment-bounds}]
For the upper bound, we construct a feasible point of
\eqref{eq:cloning-convex-program}. Tensor-product reciprocity gives
\begin{equation}
\dim\operatorname{Hom}\!\left(\mathcal U_\mu,
\mathcal U_\beta\otimes\overline{\mathbb C^d}\right)
=\dim\operatorname{Hom}\!\left(\mathcal U_\beta,
\mathcal U_\mu\otimes\mathbb C^d\right).
\end{equation}
Thus every incident target representation \(\mathcal U_\beta\), with
\(\mu\in\mathcal R_d(\beta)\), occurs in
\(\mathcal U_\mu\otimes\mathbb C^d\). Comparing dimensions yields
\begin{equation}
\sum_{\beta:\,\mu\in\mathcal R_d(\beta)}m_\beta
\le d\,m_\mu.
\label{eq:cloning-neighbour-dimension-bound}
\end{equation}
For a polynomial \(\mu\), this is the dimension identity for adding one
box. A signed \(\mu\) can have further nonpolynomial summands, which are
not among the target diagrams; the inequality still holds.
Consequently \(t_\beta=m_\beta/d\) is feasible, and substitution into
\eqref{eq:cloning-convex-program} gives
\begin{equation}
F_{\mathrm{cl}}(d,1,\ell)
\le d^{2-2\ell}\sum_{\beta\vdash_d\ell}(f^\beta)^2
=d^2L_{d,\ell}.
\end{equation}
This bound is at most one, since \(L_{d,1}=d^{-2}\) and the integrand
base in \eqref{eq:cloning-moments} lies in \([0,1]\).

For the lower bound, store the target input in memory and apply the
unknown gate to half of a normalised maximally entangled state. Measure
the resulting state \(|U\rangle\!\rangle/\sqrt d\) with the covariant
POVM
\begin{equation}
M(dV)=d\,|V\rangle\!\rangle\langle\!\langle V|\,dV,
\qquad V\in\SU(d).
\label{eq:cloning-estimation-povm}
\end{equation}
Schur orthogonality gives
\(\int|V\rangle\!\rangle\langle\!\langle V|\,dV=I_{d^2}/d\),
so the POVM is normalised. Its outcome density for the unknown gate
\(U\) is
\begin{equation}
p(V\mid U)=|\Tr(V^\dagger U)|^2.
\end{equation}
On obtaining \(V\), apply the known gate \(V^{\otimes\ell}\) to the
stored input. The global channel fidelity of this operation with
\(U^{\otimes\ell}\) is
\(d^{-2\ell}|\Tr(V^\dagger U)|^{2\ell}\). Averaging over the measurement
outcome and using Haar invariance therefore gives, for every \(U\),
\begin{equation}
F_{\mathrm{est}}(d,\ell)
=d^{-2\ell}\int_{\SU(d)}|\Tr W|^{2\ell+2}\,dW
=d^2L_{d,\ell+1}.
\label{eq:cloning-estimation-fidelity}
\end{equation}
This is a deterministic circuit. Its integrated Choi operator is
finite dimensional, positive, and satisfies the deterministic comb
equalities. The realisation theorem for quantum combs consequently
provides a circuit with finite quantum memory~\cite{Chiribella2009};
the continuous outcome notation in \eqref{eq:cloning-estimation-povm}
does not enlarge the admissible class. This proves the lower bound.
\end{proof}

\begin{corollary}[Asymptotic regimes]
\label{cor:cloning-fixed-dimension}
\label{cor:cloning-large-dimension}
For each fixed \(d\ge2\), there is a Haar-moment constant
\(C_d>0\) given explicitly in Eq.~\eqref{eq:cloning-moment-asymptotic} such that
\begin{equation}
F_{\mathrm{cl}}(d,1,\ell)
\sim d^2L_{d,\ell}
\sim d^2C_d\ell^{-(d^2-1)/2}
\quad(\ell\to\infty).
\label{eq:cloning-fixed-dimension}
\end{equation}
In particular, both qubit parities obey
\begin{equation}
F_{\mathrm{cl}}(2,1,\ell)
\sim\frac4{\sqrt\pi\,\ell^{3/2}}.
\label{eq:cloning-qubit-asymptotic}
\end{equation}
For each fixed \(\ell\ge1\),
\begin{equation}
F_{\mathrm{cl}}(d,1,\ell)
\sim\ell!\,d^{2-2\ell}\quad(d\to\infty).
\label{eq:cloning-large-dimension}
\end{equation}
\end{corollary}

Since \(f^\beta\) counts the standard Young tableaux of shape \(\beta\),
the sum in Eq.~\eqref{eq:cloning-moments} is Regev's \(S_d^{(2)}(n)\) over
shapes with at most \(d\) rows. Dividing his fixed-\(d\) asymptotic
formula~\cite{Regev1981StripSums} by \(d^{2n}\) gives, as \(n\to\infty\),
\begin{equation}
L_{d,n}\sim C_d n^{-(d^2-1)/2},\qquad
 C_d=\frac{d^{d^2/2}}{2^{(d^2-1)/2}(2\pi)^{(d-1)/2}}
             \prod_{j=1}^{d-1}j!.
\label{eq:cloning-moment-asymptotic}
\end{equation}

\begin{proof}[Fixed-dimension part of Corollary~\ref{cor:cloning-fixed-dimension}]
By Regev's formula~\eqref{eq:cloning-moment-asymptotic}, $L_{d,\ell+1}/L_{d,\ell}\to1$ as $\ell\to\infty$ at fixed $d\ge2$. Dividing the sandwich~\eqref{eq:cloning-moment-sandwich} by $d^2L_{d,\ell}$ directly yields~\eqref{eq:cloning-fixed-dimension} and confirms the relative asymptotic optimality of the estimation protocol~\eqref{eq:cloning-estimation-fidelity}. For qubits, the Catalan dimension identity~\eqref{eq:cloning-catalan-dimensions} and Stirling's formula give $L_{2,n}=\operatorname{Cat}_n/4^n\sim(\sqrt\pi\,n^{3/2})^{-1}$, proving~\eqref{eq:cloning-qubit-asymptotic} for both parities.
\end{proof}

\subsection{The large-dimension trial allocation}
\label{app:cloning-large-dimension}

We prove Corollary~\ref{cor:cloning-large-dimension}. The case
\(\ell=1\) is realised by using the available gate directly. Fix
\(\ell\ge2\) and take \(d\ge\ell\), so that every partition of
\(\ell\) and of \(\ell-1\) is allowed. In the allocation programme
\eqref{eq:cloning-allocation}, set
\begin{equation}
x_{\mu\beta}=
\begin{cases}
f^\mu/f^\beta,&\mu\vdash(\ell-1),\quad\mu\nearrow\beta,\\
0,&\text{otherwise}.
\end{cases}
\label{eq:cloning-large-d-allocation}
\end{equation}
The restriction branching rule for symmetric-group representations
gives \(\sum_{\mu:\,\mu\nearrow\beta}f^\mu=f^\beta\). Hence every
allocation budget is satisfied with equality:
\begin{equation}
\sum_{\mu\in\mathcal R_d(\beta)}x_{\mu\beta}=1.
\end{equation}
The construction in the proof of Theorem~\ref{thm:one-query-cloning}
therefore supplies a deterministic circuit for this allocation.
Setting its signed-sector amplitudes
to zero specifies a trial strategy; the signed constraints remain
part of the upper-bound programme.

Substitution into \eqref{eq:cloning-allocation} gives its fidelity as
\begin{equation}
F_{\mathrm{trial}}
=d^{1-2\ell}
\sum_{\mu\vdash(\ell-1)}\frac{f^\mu}{m_\mu}
\left(\sum_{\beta:\,\mu\nearrow\beta}
\sqrt{m_\beta f^\beta}\right)^2.
\label{eq:cloning-large-d-trial-fidelity}
\end{equation}
For any fixed partition \(\lambda\vdash r\), the hook-content formula
and \(f^\lambda=r!/\prod_{b\in\lambda}h_b\) give
\begin{equation}
m_\lambda
=\frac{f^\lambda}{r!}
\prod_{(i,j)\in\lambda}(d+j-i)
=\frac{f^\lambda}{r!}d^r
\bigl(1+O_r(d^{-1})\bigr).
\end{equation}
There are finitely many diagrams at each fixed size, so these
estimates are uniform over all diagrams appearing in
\eqref{eq:cloning-large-d-trial-fidelity}. In particular,
\begin{align}
m_\beta
&=\frac{f^\beta}{\ell!}d^\ell
\bigl(1+O_\ell(d^{-1})\bigr),\\
m_\mu
&=\frac{f^\mu}{(\ell-1)!}d^{\ell-1}
\bigl(1+O_\ell(d^{-1})\bigr).
\label{eq:cloning-hook-content-asymptotic}
\end{align}
The induction branching rule gives
\(\sum_{\beta:\,\mu\nearrow\beta}f^\beta=\ell f^\mu\).
It follows that
\begin{align}
\sum_{\beta:\,\mu\nearrow\beta}\sqrt{m_\beta f^\beta}
&=\frac{d^{\ell/2}}{\sqrt{\ell!}}
\sum_{\beta:\,\mu\nearrow\beta}f^\beta
\bigl(1+O_\ell(d^{-1})\bigr)\\
&=\frac{\ell f^\mu d^{\ell/2}}{\sqrt{\ell!}}
\bigl(1+O_\ell(d^{-1})\bigr),
\end{align}
and consequently
\begin{equation}
\frac{f^\mu}{m_\mu}
\left(\sum_{\beta:\,\mu\nearrow\beta}
\sqrt{m_\beta f^\beta}\right)^2
=\ell d(f^\mu)^2
\bigl(1+O_\ell(d^{-1})\bigr).
\end{equation}
Finally, the regular representation of the symmetric group gives
\(\sum_{\mu\vdash(\ell-1)}(f^\mu)^2=(\ell-1)!\). Thus
\begin{equation}
F_{\mathrm{trial}}
=\ell!\,d^{2-2\ell}
\bigl(1+O_\ell(d^{-1})\bigr).
\label{eq:cloning-large-d-trial-asymptotic}
\end{equation}
Since \(d\ge\ell\), every partition of \(\ell\) is allowed and
\(\sum_{\beta\vdash\ell}(f^\beta)^2=\ell!\). The moment upper
bound therefore gives
\(F_{\mathrm{cl}}(d,1,\ell)\le\ell!d^{2-2\ell}\).
Together with the trial fidelity, this proves
\eqref{eq:cloning-large-dimension}.

\section{Exact memory-constrained constructions and upper bounds}
\label{app:bounded-memory-proof}

To prove Theorem~\ref{thm:bounded-memory-exact}, we retain the encoder and decoder normalisations and memory dimension. We justify branchwise symmetry reduction, solve the one-query cases, and treat memoryless and classically assisted circuits at $(4,2,2)$.

\subsection{Symmetry reduction with a fixed quantum memory}
\label{app:memory-symmetry}

An encoder instrument with classical outcome $x$ has positive Choi operators $A_{IPM}^{(x)}$, and the conditional decoder has Choi operator $B_{OFM}^{(x)}$. Their normalisations are
\begin{equation}
 \sum_x\Tr_{IM}A_{IPM}^{(x)}=I_P,
 \qquad
 \Tr_FB_{OFM}^{(x)}=I_O\otimes I_M.
 \label{eq:memory-branch-normalisation}
\end{equation}
The resulting comb is
\begin{equation}
 S=\sum_x\Tr_M\!\left[
 A_{IPM}^{(x)}(B_{OFM}^{(x)})^{T_M}\right],
\end{equation}
with identity factors on unused registers understood. The quantum system $M$ has dimension $r$; the number of values of $x$ does not enter this dimension.

The group actions $W_{IP}(V)$ and $W_{OF}(W)$ factor on the respective physical input and output registers. We may therefore average each $A^{(x)}$ and $B^{(x)}$ independently over these actions, leaving $M$ unchanged. Equation~\eqref{eq:memory-branch-normalisation} is preserved, and the separate invariances of $\Omega$ in~\eqref{eq:corr-P5} preserve the score. After averaging, each branch belongs to the corresponding covariant algebra, with operators on $M$ as coefficients.

For a strictly memoryless circuit, these independent group averages
preserve the product form $\overline A_{IP}\otimes\overline B_{OF}$.
The multiplicity matrices in both memory models retain their
off-diagonal entries.

\subsection{An exact rank-constrained programme for one query}
\label{app:memory-one-query}

Suppose $k=1$. After the independent group averages, write
\begin{equation}
 A^{(x)}=\bigoplus_\lambda I_{\mathcal U_\lambda}\otimes a^{\lambda,x},
 \qquad
 B^{(x)}=\bigoplus_\lambda I_{\mathcal U_\lambda}\otimes b^{\lambda,x},
\end{equation}
where the multiplicity operators act on $\mathcal S_\lambda\otimes\Hil_M$. We can refine the encoder's classical outcome by recording its sector $\lambda$ and a term in a spectral decomposition of $a^{\lambda,x}$. Keeping the previous decoder for each refined outcome preserves the score; optimising the conditional decoder can only improve it. It therefore suffices to consider encoder branches
\begin{equation}
 A^{(\lambda,x)}
 =I_{\mathcal U_\lambda}\otimes|a_{\lambda,x}\rangle
     \langle a_{\lambda,x}|,
 \qquad
 H^{\lambda,x}=\Tr_M|a_{\lambda,x}\rangle\langle a_{\lambda,x}|.
 \label{eq:memory-pure-encoder-branch}
\end{equation}
The vectors need not be normalised. Their multiplicity marginals satisfy $H^{\lambda,x}\succeq0$ and $\rank H^{\lambda,x}\le r$.

For one query, $\alpha=(1)$ and the one-box branching rule is multiplicity-free. Thus the labels in $\mathcal J_\lambda$ are the target multiplicity labels in those $\beta$ with $\beta\nearrow\lambda$. The encoder condition in~\eqref{eq:memory-branch-normalisation}, evaluated using~\eqref{eq:corr-P6}, is precisely
\begin{equation}
 \sum_{\lambda,x:\,\beta\nearrow\lambda}
 \frac{m_\lambda}{m_\beta}
 H^{\lambda,x}[\beta,\beta]
 =I_{\mathcal S_\beta}
 \qquad(\beta\vdash_d\ell).
 \label{eq:memory-H-budgets}
\end{equation}
Here $H[\beta,\beta]$ denotes the principal block on $\mathcal S_\beta$; this is a matrix equality, including all target multiplicity entries.

We next optimise the decoder of one such branch. Suppress $\lambda,x$ and write $|a\rangle=\sum_j|j\rangle|a_j\rangle$. For a decoder supported on $\lambda$, Eq.~\eqref{eq:corr-P7} gives
\begin{equation}
 \Tr_{\mathcal S_\lambda}b=\frac{d}{m_\lambda}I_M.
 \label{eq:memory-decoder-marginal}
\end{equation}
The score follows directly from~\eqref{eq:corr-P5} and the link product:
\begin{align}
 \frac{m_\lambda}{D^2}
 \sum_{j,j'}\Tr_M\!\left[
 |a_j\rangle\langle a_{j'}|(b_{jj'})^{T_M}\right]
 &=\frac{m_\lambda}{D^2}\langle\overline a|b|\overline a\rangle.
 \label{eq:memory-branch-score}
\end{align}
The bar on $a$ conjugates both its multiplicity and memory coordinates in the fixed bases. This conjugation is required by the input-first Choi convention.

Let $|a\rangle=\sum_{s=1}^q\sqrt{h_s}|u_s\rangle|v_s\rangle$ be a Schmidt decomposition, with $q\le r$. Positivity bounds the matrix elements of $b$ between the conjugated Schmidt vectors by the geometric mean of the corresponding diagonal elements. Each diagonal element is at most $d/m_\lambda$ by~\eqref{eq:memory-decoder-marginal}. Consequently,
\begin{equation}
 \langle\overline a|b|\overline a\rangle
 \le\frac{d}{m_\lambda}
       \left(\sum_{s=1}^q\sqrt{h_s}\right)^2.
 \label{eq:memory-decoder-upper}
\end{equation}
If a decoder has additional sectors, its $\lambda$ block has a marginal bounded above by $(d/m_\lambda)I_M$, and the same argument applies.

The bound is attained by a normalised decoder. Put
\begin{equation}
 |\eta\rangle=\sum_{s=1}^q|\overline u_s\rangle|\overline v_s\rangle,
 \qquad
 P_M=\sum_{s=1}^q|\overline v_s\rangle\langle\overline v_s|,
\end{equation}
and choose any unit vector $|w\rangle\in\mathcal S_\lambda$. The operator
\begin{equation}
 b=\frac{d}{m_\lambda}
 \left[|\eta\rangle\langle\eta|
       +|w\rangle\langle w|\otimes(I_M-P_M)\right]
 \label{eq:memory-explicit-decoder}
\end{equation}
has the marginal~\eqref{eq:memory-decoder-marginal}. Its second term completes the unused memory subspace and has zero overlap with $|\overline a\rangle$. Hence the exact optimum for a given encoder branch is $(d/D^2)(\Tr\sqrt H)^2$.

Conversely, every $H\succeq0$ of rank at most $r$ has a purification in $\mathcal S_\lambda\otimes\Hil_M$. Applying~\eqref{eq:memory-pure-encoder-branch} and~\eqref{eq:memory-explicit-decoder} to any collection satisfying~\eqref{eq:memory-H-budgets} gives a physical circuit with the required memory. We have therefore proved the exact characterisation
\begin{equation}
 \begin{aligned}
 F_r^{\mathrm{quant}}(d,1,\ell)
 =\max\;&\frac{d}{D^2}\sum_{\lambda,x}
                (\Tr\sqrt{H^{\lambda,x}})^2,\\
 &H^{\lambda,x}\succeq0,\quad\rank H^{\lambda,x}\le r,\quad
 \text{\eqref{eq:memory-H-budgets}}.
 \end{aligned}
 \label{eq:memory-rank-programme}
\end{equation}
The number of classical branches is unrestricted. Finite branches suffice: normalise each nonzero branch by $m_\lambda\Tr H$, and record its contributions to the finitely many real entries of~\eqref{eq:memory-H-budgets} and to the score. The total normalising weight is $D$. These normalised data form a compact set, so Carath\'eodory's theorem replaces any integral or convex combination of branches by a finite one with the same budgets and score.

For use in the upper bounds, let $T\succ0$ and let $P$ project onto the support of $H$. Hilbert--Schmidt Cauchy--Schwarz gives
\begin{equation}
 (\Tr\sqrt H)^2
 \le\Tr(TH)\Tr(PT^{-1})
 \le\Tr(TH)\sum_{i=1}^{\min\{r,\dim T\}}
                  \lambda_i^\downarrow(T^{-1}),
 \label{eq:memory-rank-sensitive-cs}
\end{equation}
where $\lambda_i^\downarrow$ denotes the eigenvalues in decreasing order. The last inequality uses $\rank P\le r$ and follows by expanding $P$ in an eigenbasis of $T^{-1}$.

Choose positive $t_\beta$ and take $T_\lambda$ diagonal on $\mathcal J_\lambda$, with value
\begin{equation}
 (T_\lambda)_{jj}=\frac{m_\lambda t_\beta}{m_\beta f^\beta}
 \quad\text{for }j\in\mathcal S_\beta.
 \label{eq:memory-dual-T}
\end{equation}
If
\begin{equation}
 \frac{d}{D^2}\sum_{i=1}^{\min\{r,f^\lambda\}}
       \lambda_i^\downarrow(T_\lambda^{-1})\le1
 \quad\text{for every }\lambda,
 \label{eq:memory-dual-constraint}
\end{equation}
then~\eqref{eq:memory-rank-sensitive-cs} and the trace of~\eqref{eq:memory-H-budgets} imply
\begin{equation}
 F_r^{\mathrm{quant}}(d,1,\ell)
 \le\sum_{\lambda,x}\Tr(T_\lambda H^{\lambda,x})
 =\sum_\beta t_\beta.
\end{equation}
This upper bound retains the rank restriction that represents the quantum memory dimension.

\subsection{The three memory values for one-to-three qubit conjugation}
\label{app:memory-213}

For $(d,k,\ell)=(2,1,3)$, we have $d/D^2=1/32$. The target data are
\begin{equation}
 (m_{(3)},f^{(3)})=(4,1),\qquad
 (m_{(2,1)},f^{(2,1)})=(2,2).
\end{equation}
The coupled sectors $\lambda=(2,2),(3,1),(4)$ have dimensions $1,3,5$, respectively. We order the multiplicity labels as follows: $\lambda=(2,2)$ contains the two $\beta=(2,1)$ labels; $\lambda=(3,1)$ contains first the $\beta=(3)$ label and then the two $\beta=(2,1)$ labels; $\lambda=(4)$ contains only $\beta=(3)$.

Since $m_\beta f^\beta=4$ for both target sectors, Eq.~\eqref{eq:memory-dual-T} has diagonal entries $m_\lambda t_\beta/4$. The following choices give upper bounds in~\eqref{eq:memory-dual-constraint}:
\begin{equation}
\begin{array}{c|cc|ccc}
 r&t_{(3)}&t_{(2,1)}
 &\lambda=(2,2)&\lambda=(3,1)&\lambda=(4)\\ \hline
 1&1/24&1/8&1&1&3/5\\
 2&1/20&1/4&1&1&1/2\\
 3&1/16&1/4&1&1&2/5
\end{array}
\end{equation}
The last three columns give the left-hand side of~\eqref{eq:memory-dual-constraint}. Summing the two $t$ entries yields $1/6$, $3/10$, and $5/16$, respectively. For $r\ge3$, all sector multiplicities are already exhausted, so the third upper bound also holds without a memory restriction.

We now give the matching physical constructions through the matrices $H^{\lambda,x}$. All unspecified branches vanish. For $r=1$, use
\begin{equation}
 \begin{aligned}
 H^{(3,1),1}&=\operatorname{diag}(4/3,0,0),\\
 H^{(2,2),2}&=\operatorname{diag}(2,0),\\
 H^{(2,2),3}&=\operatorname{diag}(0,2).
 \end{aligned}
 \label{eq:memory-r1-witness}
\end{equation}
Each matrix has rank one. The $\beta=(3)$ budget is $(3/4)(4/3)=1$, and each $\beta=(2,1)$ budget is $(1/2)2=1$. The score is
\begin{equation}
 \frac1{32}\left(\frac43+2+2\right)=\frac16.
\end{equation}
In particular, the dimension bound $1/4$ from Proposition~\ref{prop:memory-fidelity-bound} is not tight for classical memory.

For $r=2$, use
\begin{equation}
 \begin{aligned}
 H^{(2,2),1}&=\operatorname{diag}(48/25,48/25),\\
 H^{(3,1),2}&=\operatorname{diag}(2/3,2/75,0),\\
 H^{(3,1),3}&=\operatorname{diag}(2/3,0,2/75).
 \end{aligned}
 \label{eq:memory-r2-witness}
\end{equation}
The two normalisation checks are
\begin{equation}
 \frac34\left(\frac23+\frac23\right)=1,
 \qquad
 \frac12\frac{48}{25}+\frac32\frac2{75}=1.
\end{equation}
The three values of $(\Tr\sqrt H)^2$ are $192/25$, $24/25$, and $24/25$, so their total score is $3/10$.

For $r=3$, two outcomes suffice:
\begin{equation}
 H^{(2,2),1}=\operatorname{diag}(7/4,7/4),\qquad
 H^{(3,1),2}=\operatorname{diag}(4/3,1/12,1/12).
 \label{eq:memory-r3-witness}
\end{equation}
Here $(3/4)(4/3)=1$ and
\begin{equation}
 \frac12\frac74+\frac32\frac1{12}=1.
\end{equation}
The two values of $(\Tr\sqrt H)^2$ are $7$ and $3$, giving $5/16$. In every construction, purify each diagonal $H$ by assigning orthogonal memory vectors to its nonzero diagonal entries. Equations~\eqref{eq:memory-pure-encoder-branch} and~\eqref{eq:memory-explicit-decoder} then specify the encoder and decoder Choi operators. The first qutrit branch occupies only two memory dimensions; the second term in~\eqref{eq:memory-explicit-decoder} normalises its unused memory coordinate. Thus the constructions use exactly the stated available quantum dimensions and classical outcomes.

\subsection{The memoryless optimum at \texorpdfstring{$(4,2,2)$}{(4,2,2)}}
\label{app:memoryless-422}

A strictly memoryless comb is $S=A_{IP}\otimes B_{OF}$. After independent group averaging, both factors decompose into multiplicity matrices $A^\lambda$ and $B^\lambda$. Write $s=(2)$ and $a=(1,1)$, with $m_s=10$ and $m_a=6$. Since both multiplicities are one, each split label is a pair $(\alpha,\beta)$. The complete list is
\begin{equation}
\begin{array}{c|c|l}
 \lambda&m_\lambda&\text{available }(\alpha,\beta)\\ \hline
 (4)&35&ss\\
 (3,1)&45&ss,sa,as\\
 (2,2)&20&ss,aa\\
 (2,1,1)&15&sa,as,aa\\
 (1^4)&1&aa
\end{array}
\end{equation}
The score and the two channel normalisations are
\begin{align}
 F&=\frac1{256}\sum_\lambda m_\lambda
              \Tr[A^\lambda(B^\lambda)^T],
 \label{eq:memoryless-422-score}\\
 \sum_{\lambda,\alpha}\frac{m_\lambda}{m_\beta}
 A^\lambda_{\alpha\beta,\alpha\beta}&=1
 \quad(\beta=s,a),
 \label{eq:memoryless-422-A}\\
 \sum_{\lambda,\beta}\frac{m_\lambda}{m_\alpha}
 B^\lambda_{\alpha\beta,\alpha\beta}&=1
 \quad(\alpha=s,a).
 \label{eq:memoryless-422-B}
\end{align}
The transpose in~\eqref{eq:memoryless-422-score} follows from the real matrix-unit convention; positivity and the normalisations are unchanged by it.

To obtain an upper bound that includes every sector, introduce the positive diagonal matrices
\begin{equation}
 (Q_\lambda)_{\alpha\beta,\alpha\beta}
   =\left(\frac{m_\alpha}{m_\beta}\right)^{1/4},
 \qquad
 G(A)=\sum_\lambda m_\lambda
             \Tr[(Q_\lambda A^\lambda Q_\lambda)^2].
\end{equation}
Exchanging the two physical blocks of $B^T$ gives matrices $\widetilde B^\lambda$ satisfying the encoder normalisation~\eqref{eq:memoryless-422-A}. The exchange interchanges $\alpha$ and $\beta$, and hence sends $Q_\lambda$ to $Q_\lambda^{-1}$. Applying Hilbert--Schmidt Cauchy--Schwarz to all sectors together gives
\begin{equation}
 \sum_\lambda m_\lambda\Tr[A^\lambda(B^\lambda)^T]
 \le\sqrt{G(A)G(\widetilde B)}.
 \label{eq:memoryless-weighted-cs}
\end{equation}
Indeed, the two factors inside the inner product are $Q_\lambda A^\lambda Q_\lambda$ and $Q_\lambda^{-1}(B^\lambda)^TQ_\lambda^{-1}$; exchanging blocks turns the squared norm of the second into $G(\widetilde B)$. Possible signs in the real exchange of multiplicity bases do not affect these norms or the diagonal budgets.

Set $x_{\lambda,\alpha\beta}=(m_\lambda/m_\beta)A^\lambda_{\alpha\beta,\alpha\beta}$. These variables are nonnegative and sum to one for each fixed $\beta$. For a positive matrix $C$, $\Tr C^2\le(\Tr C)^2$, so
\begin{equation}
 G(A)\le\sum_\lambda\frac1{m_\lambda}
 \left(\sum_{\alpha,\beta}\sqrt{m_\alpha m_\beta}\,
                        x_{\lambda,\alpha\beta}\right)^2.
 \label{eq:memoryless-convex-bound}
\end{equation}
The right-hand side is convex in $x$. Its maximum over the two probability simplexes is therefore attained by assigning each of $\beta=s,a$ wholly to one available label. If the assignments occupy distinct sectors, the largest separate contributions are $100/20=5$ for $\beta=s$ and $36/1=36$ for $\beta=a$, with sum $41$. If they occupy the same sector, the largest possible values are
\begin{equation}
 \frac{(10+\sqrt{60})^2}{45},\qquad
 \frac{(10+6)^2}{20}=\frac{64}{5},\qquad
 \frac{(\sqrt{60}+\sqrt{60})^2}{15}=16,
\end{equation}
for $\lambda=(3,1),(2,2),(2,1,1)$, respectively. Each is below $41$, and the remaining sectors do not contain both target labels. Thus $G(A)\le41$ and $G(\widetilde B)\le41$. Equations~\eqref{eq:memoryless-422-score} and~\eqref{eq:memoryless-weighted-cs} prove $F\le41/256$.

Equality is attained by the two memoryless channels
\begin{equation}
 A=B=\frac12 E^{(2,2)}_{ss,ss}+6E^{(1^4)}_{aa,aa}.
 \label{eq:memoryless-422-witness}
\end{equation}
Their trace budgets are $(20/10)(1/2)=1$ and $(1/6)6=1$, and the score is
\begin{equation}
 \frac1{256}\left[20\left(\frac12\right)^2+6^2\right]
 =\frac{41}{256}.
\end{equation}

\subsection{A one-bit circuit attaining \texorpdfstring{$49/304$}{49/304}}
\label{app:classical-bit-422}

Put $p=25/3249$. The encoder has outcomes $x=1,2$. On the labels $ss,aa$ of $\lambda=(2,2)$, define
\begin{equation}
 |a\rangle=(\sqrt{1/2},\sqrt{3p/10})^T,
 \qquad
 |b\rangle=(\sqrt{1/2},\sqrt{3/10})^T.
\end{equation}
Take
\begin{align}
 A^{(1)}&=I_{20}\otimes|a\rangle\langle a|,
 &A^{(2)}&=6(1-p)E^{(1^4)}_{aa,aa},\\
 B^{(1)}&=I_{20}\otimes|b\rangle\langle b|,
 &B^{(2)}&=\frac12E^{(2,2)}_{ss,ss}+6E^{(1^4)}_{aa,aa}.
 \label{eq:classical-bit-422-witness}
\end{align}
The first encoder branch has target trace budgets $1,p$; the second has budgets $0,1-p$. Thus their sum is trace preserving. The first decoder has budgets $(20/10)(1/2)=1$ and $(20/6)(3/10)=1$. The second decoder is the normalised channel in~\eqref{eq:memoryless-422-witness}; its first term supplies the symmetric-query budget and contributes zero score in outcome $2$. The encoder instrument and each conditional decoder are therefore normalised, and only the bit $x$ crosses from encoder to decoder.

The total score is
\begin{align}
 F&=\frac1{256}\left[
 20\left(\frac12+\frac3{10}\sqrt p\right)^2+36(1-p)\right]\\
 &=\frac1{256}\left[41+6\sqrt p-\frac{171}{5}p\right]
 =\frac{49}{304},
\end{align}
where $\sqrt p=5/57$. This matches the unrestricted optimum and completes the proof of Theorem~\ref{thm:bounded-memory-exact}.

\section*{Acknowledgment}
The authors used OpenAI's ChatGPT to assist with drafting and editing
the manuscript and OpenAI's Codex to assist with writing and testing
the accompanying numerical code. The authors take responsibility for
the final manuscript, code, and results. The numerical code and archived solver results accompanying this work
are available in \href{https://github.com/rashiadhikari/multicopy-conjugation-numerics/releases/tag/v1.0.0}
{GitHub release \texttt{v1.0.0}}.

\bibliographystyle{IEEEtran}
\bibliography{draft13}

@preamble{"\providecommand{\bibArXiv}[1]{\href{https://arxiv.org/abs/#1}{arXiv:#1}}"}

@article{Bisio2014Processing,
  author = {A. Bisio and G. M. D'Ariano and P. Perinotti and M. Sedl{\'a}k},
  title = {Optimal processing of reversible quantum channels},
  journal = {Physics Letters A},
  volume = {378},
  pages = {1797--1808},
  year = {2014},
  doi = {10.1016/j.physleta.2014.04.042},
  eprint = {1308.3254},
  archivePrefix = {arXiv},
  note = {\bibArXiv{1308.3254}},
  url = {https://doi.org/10.1016/j.physleta.2014.04.042}
}

@article{BisioEtAl2010Learning,
  author = {A. Bisio and G. Chiribella and G. M. D'Ariano and S. Facchini and P. Perinotti},
  title = {Optimal quantum learning of a unitary transformation},
  journal = {Physical Review A},
  volume = {81},
  eid = {032324},
  year = {2010},
  doi = {10.1103/PhysRevA.81.032324},
  eprint = {0903.0543},
  archivePrefix = {arXiv},
  note = {{A}rt.~no.~032324. \bibArXiv{0903.0543}},
  url = {https://doi.org/10.1103/PhysRevA.81.032324}
}

@article{BisioEtAl2012Memory,
  author = {A. Bisio and G. M. D'Ariano and P. Perinotti and M. Sedl{\'a}k},
  title = {Memory cost of quantum protocols},
  journal = {Physical Review A},
  volume = {85},
  eid = {032333},
  year = {2012},
  doi = {10.1103/PhysRevA.85.032333},
  eprint = {1112.3853},
  archivePrefix = {arXiv},
  note = {{A}rt.~no.~032333. \bibArXiv{1112.3853}},
  url = {https://doi.org/10.1103/PhysRevA.85.032333}
}

@book{BoydVandenberghe2004,
  author = {S. Boyd and L. Vandenberghe},
  title = {Convex Optimization},
  publisher = {Cambridge University Press},
  address = {Cambridge, UK},
  year = {2004},
  doi = {10.1017/CBO9780511804441},
  url = {https://doi.org/10.1017/CBO9780511804441}
}

@misc{BrzicEtAl2026StateTransposition,
  author = {V. Brzi{\'c} and D. Grinko and M. Studzi{\'n}ski and M. T. Quintino},
  title = {Optimal physical approximations of pure-state cloning and transposition are complementary channels},
  year = {2026},
  doi = {10.48550/arXiv.2603.23628},
  eprint = {2603.23628},
  archivePrefix = {arXiv},
  howpublished = {\bibArXiv{2603.23628}},
  url = {https://doi.org/10.48550/arXiv.2603.23628}
}

@inproceedings{ChenYuZhang2026,
  author = {K. Chen and N. Yu and Z. Zhang},
  title = {Approximation does not help in quantum unitary time-reversal},
  booktitle = {Proceedings of the 58th Annual ACM Symposium on Theory of Computing},
  pages = {1376--1387},
  year = {2026},
  doi = {10.1145/3798129.3800847},
  eprint = {2507.05736},
  archivePrefix = {arXiv},
  note = {\bibArXiv{2507.05736}},
  url = {https://doi.org/10.1145/3798129.3800847}
}

@article{Chiribella2008,
  author = {G. Chiribella and G. M. D'Ariano and P. Perinotti},
  title = {Transforming quantum operations: quantum supermaps},
  journal = {EPL},
  volume = {83},
  number = {3},
  eid = {30004},
  year = {2008},
  doi = {10.1209/0295-5075/83/30004},
  eprint = {0804.0180},
  archivePrefix = {arXiv},
  note = {{A}rt.~no.~30004. \bibArXiv{0804.0180}},
  url = {https://doi.org/10.1209/0295-5075/83/30004}
}

@article{Chiribella2008UnitaryCloning,
  author = {G. Chiribella and G. M. D'Ariano and P. Perinotti},
  title = {Optimal cloning of unitary transformation},
  journal = {Physical Review Letters},
  volume = {101},
  eid = {180504},
  year = {2008},
  doi = {10.1103/PhysRevLett.101.180504},
  eprint = {0804.0129},
  archivePrefix = {arXiv},
  note = {{A}rt.~no.~180504. \bibArXiv{0804.0129}},
  url = {https://doi.org/10.1103/PhysRevLett.101.180504}
}

@article{Chiribella2009,
  author = {G. Chiribella and G. M. D'Ariano and P. Perinotti},
  title = {Theoretical framework for quantum networks},
  journal = {Physical Review A},
  volume = {80},
  eid = {022339},
  year = {2009},
  doi = {10.1103/PhysRevA.80.022339},
  eprint = {0904.4483},
  archivePrefix = {arXiv},
  note = {{A}rt.~no.~022339. \bibArXiv{0904.4483}},
  url = {https://doi.org/10.1103/PhysRevA.80.022339}
}

@article{ChiribellaEbler2016,
  author = {G. Chiribella and D. Ebler},
  title = {Optimal quantum networks and one-shot entropies},
  journal = {New Journal of Physics},
  volume = {18},
  eid = {093053},
  year = {2016},
  doi = {10.1088/1367-2630/18/9/093053},
  eprint = {1606.02394},
  archivePrefix = {arXiv},
  note = {{A}rt.~no.~093053. \bibArXiv{1606.02394}},
  url = {https://doi.org/10.1088/1367-2630/18/9/093053}
}

@article{ChiribellaYang2016Superreplication,
  author = {G. Chiribella and Y. Yang},
  title = {Quantum superreplication of states and gates},
  journal = {Frontiers of Physics},
  volume = {11},
  eid = {110304},
  year = {2016},
  doi = {10.1007/s11467-016-0556-7},
  eprint = {1512.05839},
  archivePrefix = {arXiv},
  note = {{A}rt.~no.~110304. \bibArXiv{1512.05839}},
  url = {https://doi.org/10.1007/s11467-016-0556-7}
}

@article{ChiribellaYangHuang2015,
  author = {G. Chiribella and Y. Yang and C. Huang},
  title = {Universal superreplication of unitary gates},
  journal = {Physical Review Letters},
  volume = {114},
  eid = {120504},
  year = {2015},
  doi = {10.1103/PhysRevLett.114.120504},
  eprint = {1412.1349},
  archivePrefix = {arXiv},
  note = {{A}rt.~no.~120504. \bibArXiv{1412.1349}},
  url = {https://doi.org/10.1103/PhysRevLett.114.120504}
}

@article{ChiribellaYangYao2013,
  author = {G. Chiribella and Y. Yang and A. C.-C. Yao},
  title = {Quantum replication at the {Heisenberg} limit},
  journal = {Nature Communications},
  volume = {4},
  eid = {2915},
  year = {2013},
  doi = {10.1038/ncomms3915},
  eprint = {1304.2910},
  archivePrefix = {arXiv},
  note = {{A}rt.~no.~2915. \bibArXiv{1304.2910}},
  url = {https://doi.org/10.1038/ncomms3915}
}

@article{Choi1975,
  author = {M.-D. Choi},
  title = {Completely positive linear maps on complex matrices},
  journal = {Linear Algebra and its Applications},
  volume = {10},
  number = {3},
  pages = {285--290},
  year = {1975},
  doi = {10.1016/0024-3795(75)90075-0},
  url = {https://doi.org/10.1016/0024-3795(75)90075-0}
}

@article{DiamondBoyd2016,
  author = {S. Diamond and S. Boyd},
  title = {{CVXPY}: A {Python}-Embedded Modeling Language for Convex Optimization},
  journal = {Journal of Machine Learning Research},
  volume = {17},
  number = {83},
  pages = {1--5},
  year = {2016},
  eprint = {1603.00943},
  archivePrefix = {arXiv},
  note = {\bibArXiv{1603.00943}},
  url = {https://www.jmlr.org/papers/v17/15-408.html}
}

@book{Durrett2019,
  author = {R. Durrett},
  title = {Probability: Theory and Examples},
  edition = {5th},
  series = {Cambridge Series in Statistical and Probabilistic Mathematics},
  volume = {49},
  publisher = {Cambridge University Press},
  address = {Cambridge, UK},
  year = {2019},
  doi = {10.1017/9781108591034},
  url = {https://doi.org/10.1017/9781108591034}
}

@article{EblerEtAlComplexConjugation,
  author = {D. Ebler and M. Horodecki and M. Marciniak and T. M{\l}ynik and M. T. Quintino and M. Studzi{\'n}ski},
  title = {Optimal universal quantum circuits for unitary complex conjugation},
  journal = {IEEE Transactions on Information Theory},
  volume = {69},
  number = {8},
  pages = {5069--5082},
  year = {2023},
  doi = {10.1109/TIT.2023.3263771},
  eprint = {2206.00107},
  archivePrefix = {arXiv},
  note = {\bibArXiv{2206.00107}},
  url = {https://doi.org/10.1109/TIT.2023.3263771}
}

@book{FultonHarris1991,
  author = {W. Fulton and J. Harris},
  title = {Representation Theory: A First Course},
  series = {Graduate Texts in Mathematics},
  volume = {129},
  publisher = {Springer-Verlag},
  address = {New York, NY, USA},
  year = {1991},
  doi = {10.1007/978-1-4612-0979-9},
  url = {https://doi.org/10.1007/978-1-4612-0979-9}
}

@article{GilchristLangfordNielsen2005,
  author = {A. Gilchrist and N. K. Langford and M. A. Nielsen},
  title = {Distance measures to compare real and ideal quantum processes},
  journal = {Physical Review A},
  volume = {71},
  eid = {062310},
  year = {2005},
  doi = {10.1103/PhysRevA.71.062310},
  eprint = {quant-ph/0408063},
  archivePrefix = {arXiv},
  note = {{A}rt.~no.~062310. \bibArXiv{quant-ph/0408063}},
  url = {https://doi.org/10.1103/PhysRevA.71.062310}
}

@article{GoulartChen2026,
  author = {P. J. Goulart and Y. Chen},
  title = {Clarabel: An interior-point solver for conic programs with quadratic objectives},
  journal = {Mathematical Programming Computation},
  volume = {18},
  number = {4},
  pages = {1279--1361},
  year = {2026},
  doi = {10.1007/s12532-026-00320-7},
  eprint = {2405.12762},
  archivePrefix = {arXiv},
  note = {\bibArXiv{2405.12762}},
  url = {https://doi.org/10.1007/s12532-026-00320-7}
}

@article{HaugBhartiKoh2025,
  author = {T. Haug and K. Bharti and D. E. Koh},
  title = {Pseudorandom unitaries are neither real nor sparse nor noise-robust},
  journal = {Quantum},
  volume = {9},
  eid = {1759},
  year = {2025},
  doi = {10.22331/q-2025-06-04-1759},
  eprint = {2306.11677},
  archivePrefix = {arXiv},
  note = {{A}rt.~no.~1759. \bibArXiv{2306.11677}},
  url = {https://doi.org/10.22331/q-2025-06-04-1759}
}

@article{Kahn2007,
  author = {J. Kahn},
  title = {Fast rate estimation of a unitary operation in {$SU(d)$}},
  journal = {Physical Review A},
  volume = {75},
  eid = {022326},
  year = {2007},
  doi = {10.1103/PhysRevA.75.022326},
  eprint = {quant-ph/0603115},
  archivePrefix = {arXiv},
  note = {{A}rt.~no.~022326. \bibArXiv{quant-ph/0603115}},
  url = {https://doi.org/10.1103/PhysRevA.75.022326}
}

@article{MiyazakiSoedaMurao2019,
  author = {J. Miyazaki and A. Soeda and M. Murao},
  title = {Complex conjugation supermap of unitary quantum maps and its universal implementation protocol},
  journal = {Physical Review Research},
  volume = {1},
  eid = {013007},
  year = {2019},
  doi = {10.1103/PhysRevResearch.1.013007},
  eprint = {1706.03481},
  archivePrefix = {arXiv},
  note = {{A}rt.~no.~013007. \bibArXiv{1706.03481}},
  url = {https://doi.org/10.1103/PhysRevResearch.1.013007}
}

@article{MoEtAl2025Comb,
  author = {Y. Mo and L. Zhang and Y.-A. Chen and Y. Liu and T. Lin and X. Wang},
  title = {Parameterized quantum comb and simpler circuits for reversing unknown qubit-unitary operations},
  journal = {npj Quantum Information},
  volume = {11},
  eid = {32},
  year = {2025},
  doi = {10.1038/s41534-025-00979-1},
  eprint = {2403.03761},
  archivePrefix = {arXiv},
  note = {{A}rt.~no.~32. \bibArXiv{2403.03761}},
  url = {https://doi.org/10.1038/s41534-025-00979-1}
}

@article{Nielsen2002AverageFidelity,
  author = {M. A. Nielsen},
  title = {A simple formula for the average gate fidelity of a quantum dynamical operation},
  journal = {Physics Letters A},
  volume = {303},
  number = {4},
  pages = {249--252},
  year = {2002},
  doi = {10.1016/S0375-9601(02)01272-0},
  eprint = {quant-ph/0205035},
  archivePrefix = {arXiv},
  note = {\bibArXiv{quant-ph/0205035}},
  url = {https://doi.org/10.1016/S0375-9601(02)01272-0}
}

@article{OdakeYoshidaMurao2025,
  author = {T. Odake and S. Yoshida and M. Murao},
  title = {Analytical lower bound on query complexity for transformations of unknown unitary operations},
  journal = {Physical Review Letters},
  volume = {135},
  eid = {230603},
  year = {2025},
  doi = {10.1103/drp2-rzzw},
  eprint = {2405.07625},
  archivePrefix = {arXiv},
  note = {{A}rt.~no.~230603. \bibArXiv{2405.07625}},
  url = {https://doi.org/10.1103/drp2-rzzw}
}

@inproceedings{ODonnellWright2016,
  author = {R. O'Donnell and J. Wright},
  title = {Efficient quantum tomography},
  booktitle = {Proceedings of the 48th Annual ACM Symposium on Theory of Computing (STOC)},
  pages = {899--912},
  year = {2016},
  doi = {10.1145/2897518.2897544},
  eprint = {1508.01907},
  archivePrefix = {arXiv},
  note = {\bibArXiv{1508.01907}},
  url = {https://doi.org/10.1145/2897518.2897544}
}

@inproceedings{ODonnellWright2017,
  author = {R. O'Donnell and J. Wright},
  title = {Efficient quantum tomography {II}},
  booktitle = {Proceedings of the 49th Annual ACM SIGACT Symposium on Theory of Computing (STOC)},
  pages = {962--974},
  year = {2017},
  doi = {10.1145/3055399.3055454},
  eprint = {1612.00034},
  archivePrefix = {arXiv},
  note = {\bibArXiv{1612.00034}},
  url = {https://doi.org/10.1145/3055399.3055454}
}

@article{QuintinoEbler2022,
  author = {M. T. Quintino and D. Ebler},
  title = {Deterministic transformations between unitary operations: Exponential advantage with adaptive quantum circuits and the power of indefinite causality},
  journal = {Quantum},
  volume = {6},
  eid = {679},
  year = {2022},
  doi = {10.22331/q-2022-03-31-679},
  eprint = {2109.08202},
  archivePrefix = {arXiv},
  note = {{A}rt.~no.~679. \bibArXiv{2109.08202}},
  url = {https://doi.org/10.22331/q-2022-03-31-679}
}

@article{QuintinoEtAl2019,
  author = {M. T. Quintino and Q. Dong and A. Shimbo and A. Soeda and M. Murao},
  title = {Probabilistic exact universal quantum circuits for transforming unitary operations},
  journal = {Physical Review A},
  volume = {100},
  eid = {062339},
  year = {2019},
  doi = {10.1103/PhysRevA.100.062339},
  eprint = {1909.01366},
  archivePrefix = {arXiv},
  note = {{A}rt.~no.~062339. \bibArXiv{1909.01366}},
  url = {https://doi.org/10.1103/PhysRevA.100.062339}
}

@article{QuintinoEtAl2019Inversion,
  author = {M. T. Quintino and Q. Dong and A. Shimbo and A. Soeda and M. Murao},
  title = {Reversing unknown quantum transformations: Universal quantum circuit for inverting general unitary operations},
  journal = {Physical Review Letters},
  volume = {123},
  eid = {210502},
  year = {2019},
  doi = {10.1103/PhysRevLett.123.210502},
  eprint = {1810.06944},
  archivePrefix = {arXiv},
  note = {{A}rt.~no.~210502. \bibArXiv{1810.06944}},
  url = {https://doi.org/10.1103/PhysRevLett.123.210502}
}

@article{Raginsky2001ChannelFidelity,
  author = {M. Raginsky},
  title = {A fidelity measure for quantum channels},
  journal = {Physics Letters A},
  volume = {290},
  number = {1--2},
  pages = {11--18},
  year = {2001},
  doi = {10.1016/S0375-9601(01)00640-5},
  eprint = {quant-ph/0107108},
  archivePrefix = {arXiv},
  note = {\bibArXiv{quant-ph/0107108}},
  url = {https://doi.org/10.1016/S0375-9601(01)00640-5}
}

@article{Regev1981StripSums,
  author = {A. Regev},
  title = {Asymptotic values for degrees associated with strips of {Young} diagrams},
  journal = {Advances in Mathematics},
  volume = {41},
  number = {2},
  pages = {115--136},
  year = {1981},
  doi = {10.1016/0001-8708(81)90012-8},
  note = {See also the author's later note, ``Asymptotics of {Young} tableaux in the strip, the $d$-sums,'' \bibArXiv{1004.4476} (2010), Sec.~3.1.4},
  url = {https://doi.org/10.1016/0001-8708(81)90012-8}
}

@article{RosenthalEtAl2026ChannelTesting,
  author = {G. Rosenthal and H. Aaronson and S. Subramanian and A. Datta and T. Gur},
  title = {Quantum channel testing in average-case distance},
  journal = {Quantum},
  volume = {10},
  eid = {2276},
  year = {2026},
  doi = {10.22331/q-2026-11-18-2276},
  eprint = {2409.12566},
  archivePrefix = {arXiv},
  note = {{A}rt.~no.~2276. \bibArXiv{2409.12566}},
  url = {https://doi.org/10.22331/q-2026-11-18-2276}
}

@article{SedlakBisioZiman2019,
  author = {M. Sedl{\'a}k and A. Bisio and M. Ziman},
  title = {Optimal probabilistic storage and retrieval of unitary channels},
  journal = {Physical Review Letters},
  volume = {122},
  eid = {170502},
  year = {2019},
  doi = {10.1103/PhysRevLett.122.170502},
  eprint = {1809.04552},
  archivePrefix = {arXiv},
  note = {{A}rt.~no.~170502. \bibArXiv{1809.04552}},
  url = {https://doi.org/10.1103/PhysRevLett.122.170502}
}

@misc{SekatskiEtAl2025Cloning,
  author = {P. Sekatski and Y. Guryanova and N. B. T. Kothakonda and M. Skotiniotis},
  title = {Cloning quantum channels},
  year = {2025},
  doi = {10.48550/arXiv.2509.08059},
  eprint = {2509.08059},
  archivePrefix = {arXiv},
  howpublished = {\bibArXiv{2509.08059}},
  url = {https://doi.org/10.48550/arXiv.2509.08059}
}

@article{SommaEtAl2025,
  author = {R. D. Somma and R. King and R. Kothari and T. E. O'Brien and R. Babbush},
  title = {Shadow {Hamiltonian} simulation},
  journal = {Nature Communications},
  volume = {16},
  eid = {2690},
  year = {2025},
  doi = {10.1038/s41467-025-57451-z},
  eprint = {2407.21775},
  archivePrefix = {arXiv},
  note = {{A}rt.~no.~2690. \bibArXiv{2407.21775}},
  url = {https://doi.org/10.1038/s41467-025-57451-z}
}

@book{Stanley1999,
  author = {R. P. Stanley},
  title = {Enumerative Combinatorics, Volume~2},
  series = {Cambridge Studies in Advanced Mathematics},
  volume = {62},
  publisher = {Cambridge University Press},
  address = {Cambridge, UK},
  year = {1999},
  doi = {10.1017/CBO9780511609589},
  url = {https://doi.org/10.1017/CBO9780511609589}
}

@article{StudzinskiEtAlMultiPBT2022,
  author = {M. Studzi{\'n}ski and M. Mozrzymas and P. Kopszak and M. Horodecki},
  title = {Efficient multi port-based teleportation schemes},
  journal = {IEEE Transactions on Information Theory},
  volume = {68},
  number = {12},
  pages = {7892--7912},
  year = {2022},
  doi = {10.1109/TIT.2022.3187852},
  eprint = {2008.00984},
  archivePrefix = {arXiv},
  note = {\bibArXiv{2008.00984}},
  url = {https://doi.org/10.1109/TIT.2022.3187852}
}

@misc{TangWrightZhandry2025,
  author = {E. Tang and J. Wright and M. Zhandry},
  title = {Conjugate queries can help},
  year = {2025},
  eprint = {2510.07622},
  archivePrefix = {arXiv},
  howpublished = {\bibArXiv{2510.07622}},
  note = {Included in the merged {FOCS} 2026 paper \emph{Quantum oracles, weak and strong}},
  url = {https://focs.computer.org/2026/main-program/}
}

@article{TarantoEtAl2025Review,
  author = {P. Taranto and S. Milz and M. Murao and M. T. Quintino and K. Modi},
  title = {A Guide to Higher-Order Quantum Operations},
  journal = {PRX Quantum},
  volume = {7},
  number = {4},
  eid = {042001},
  year = {2026},
  doi = {10.1103/92c4-g7qs},
  eprint = {2503.09693},
  archivePrefix = {arXiv},
  note = {{A}rt.~no.~042001. \bibArXiv{2503.09693}},
  url = {https://doi.org/10.1103/92c4-g7qs}
}

@article{TerhalHorodecki2000Schmidt,
  author = {B. M. Terhal and P. Horodecki},
  title = {Schmidt number for density matrices},
  journal = {Physical Review A},
  volume = {61},
  eid = {040301(R)},
  year = {2000},
  doi = {10.1103/PhysRevA.61.040301},
  eprint = {quant-ph/9911117},
  archivePrefix = {arXiv},
  note = {{A}rt.~no.~040301(R). \bibArXiv{quant-ph/9911117}},
  url = {https://doi.org/10.1103/PhysRevA.61.040301}
}

@book{Watrous2018,
  author = {J. Watrous},
  title = {The Theory of Quantum Information},
  publisher = {Cambridge University Press},
  address = {Cambridge, UK},
  year = {2018},
  doi = {10.1017/9781316848142},
  url = {https://doi.org/10.1017/9781316848142}
}

@article{YoshidaEtAl2026UnitaryEstimation,
  author = {S. Yoshida and Y. Koizumi and M. Studzi{\'n}ski and M. T. Quintino and M. Murao},
  title = {One-to-one correspondence between deterministic port-based teleportation and unitary estimation},
  journal = {IEEE Transactions on Information Theory},
  volume = {72},
  number = {4},
  pages = {2358--2377},
  year = {2026},
  doi = {10.1109/TIT.2026.3658543},
  eprint = {2408.11902},
  archivePrefix = {arXiv},
  note = {\bibArXiv{2408.11902}},
  url = {https://doi.org/10.1109/TIT.2026.3658543}
}

@misc{YoshidaMurao2026,
  author = {S. Yoshida and M. Murao},
  title = {Optimal complex conjugation of unknown isometry channels},
  year = {2026},
  doi = {10.48550/arXiv.2607.29054},
  eprint = {2607.29054},
  archivePrefix = {arXiv},
  howpublished = {\bibArXiv{2607.29054}},
  url = {https://doi.org/10.48550/arXiv.2607.29054}
}

@article{YoshidaSoedaMurao2023,
  author = {S. Yoshida and A. Soeda and M. Murao},
  title = {Reversing unknown qubit-unitary operation, deterministically and exactly},
  journal = {Physical Review Letters},
  volume = {131},
  eid = {120602},
  year = {2023},
  doi = {10.1103/PhysRevLett.131.120602},
  eprint = {2209.02907},
  archivePrefix = {arXiv},
  note = {{A}rt.~no.~120602. \bibArXiv{2209.02907}},
  url = {https://doi.org/10.1103/PhysRevLett.131.120602}
}

@article{YoshidaSoedaMurao2025Isometries,
  author = {S. Yoshida and A. Soeda and M. Murao},
  title = {Universal adjointation of isometry operations using conversion of quantum supermaps},
  journal = {Quantum},
  volume = {9},
  eid = {1750},
  year = {2025},
  doi = {10.22331/q-2025-05-20-1750},
  eprint = {2401.10137},
  archivePrefix = {arXiv},
  note = {{A}rt.~no.~1750. \bibArXiv{2401.10137}},
  url = {https://doi.org/10.22331/q-2025-05-20-1750}
}

\end{document}